\documentclass[a4paper]{article}
\usepackage[left=3.5cm,right=3.5cm,top=2cm,bottom=2.5cm]{geometry}
\usepackage{times}
\usepackage{graphicx}
\usepackage{amsmath, amssymb}
\usepackage{amsthm}
\usepackage{amsfonts}
\usepackage{enumitem} 
\usepackage{subcaption} 
\usepackage[dash,dot]{dashundergaps}
\usepackage{thmtools, thm-restate} 

\usepackage{makecell}
\usepackage{booktabs}
\usepackage{color}
\usepackage[usenames,dvipsnames]{xcolor}
\usepackage[round]{natbib}

\usepackage{algorithm}%
\usepackage{algpseudocode}%

\usepackage[]{graphicx}
\chardef\bslash=`\\ 

\numberwithin{equation}{section} 
\usepackage{hyperref} 
\usepackage{cleveref} 
\allowdisplaybreaks 

\begin{document}

\newtheorem{theorem}{Theorem}[section]
\newtheorem{lemma}[theorem]{Lemma}
\newtheorem{proposition}[theorem]{Proposition}
\newtheorem{corollary}[theorem]{Corollary}
\newtheorem{remark}[theorem]{Remark}
\newtheorem{definition}[theorem]{Definition}

\newenvironment{plainbox}{}{} 

\title{A Spectral View on Statistical Boosting with \\ Shrunk Optimal Step Lengths}

\author{Alexandra Daub\textsuperscript{1,*}, Benjamin S\"afken\textsuperscript{2}, and Elisabeth Bergherr\textsuperscript{1}}

\date{\small
\begin{tabular}{@{}r@{\hspace{0.3em}}l@{}}
  \textsuperscript{1} & Chair of Spatial Data Science and Statistical Learning, Georg-August-Universit\"at G\"ottingen,\\
                      & Platz der G\"ottinger Sieben 3, 37073 G\"ottingen, Germany\\[0.6ex]
  \textsuperscript{2} & Institute of Mathematics, Clausthal University of Technology,\\
                      & Erzstra\ss e 1, 38678 Clausthal-Zellerfeld, Germany\\[0.6ex]
  \textsuperscript{*} & Correspondence: alexandra.daub@uni-goettingen.de
\end{tabular}}

\maketitle

\begin{abstract}
\footnotesize{Component-wise gradient boosting algorithms are a popular alternative to classical estimation approaches for fitting statistical models.
Recently, shrunk optimal step lengths, i.e., step lengths that minimize the loss function in each update, scaled by a small shrinkage factor, have attracted attention, as they ensure balanced updates across the distribution parameters when considering generalized additive models for location, scale and shape (GAMLSS).
Although penalized base-learners are at the core of many boosting applications, there are no theoretical results on how they interact with shrunk optimal step lengths. 
Considering penalized least squares base-learners in $L_2$ boosting, we prove that under certain conditions the optimal step length increases linearly in the penalty parameter of the base-learner and derive a cone-shaped corridor that contains the optimal step length in the general case.
Our derivation is based on the generalized singular value decomposition of the base-learner's design and penalty matrices. 
Furthermore, we show that shrunk optimal step lengths and conventional fixed step lengths differ in how the stopping iteration and the weakness of boosting updates change with the penalty parameter, while they yield approximately the same model under certain conditions.
Based on simulated and real-world data, we illustrate these results empirically and discuss which effect types and base-learner specifications satisfy the theoretical conditions. 
Our results thus lay the theoretical groundwork for balanced boosting of GAMLSS with penalized base-learners and offer insights on whether shrunk optimal step lengths can also benefit models with a single distribution parameter.\\[-0.5em]

\noindent \textit{\textbf{Keywords}}: Gradient Boosting; Learning Rate; Step Length

}
\end{abstract}
\section{Introduction}

Statistical boosting algorithms have become an established estimation approach in statistical modeling \citep{Hastie2009, Hofner2014} as they can be applied to high-dimensional data and achieve a competitive predictive performance while retaining an interpretable model structure \citep{Buehlmann2007, Mayr2014}.
Bridging machine learning approaches for classification \citep{Freund1996} with statistical modeling, statistical boosting algorithms iteratively fit statistical models and combine them into an additive predictor \citep{Friedman2000, Buehlmann2003, Tutz2006}.
Boosting methods rely on weak learners \citep{Hastie2009, Buehlmann2007}, in the statistical boosting literature commonly referred to as ``base-learners'', where the degree of weakness reflects how small the fit of a single base-learner is relative to the vector it is fitted to.
When statistical models serve as learners, they are restricted to a low number of degrees of freedom, e.g., ordinary least squares regression or accordingly specified splines.
The complexity of the overall model then results from combining the base-learners into an ensemble.

Gradient boosting algorithms, which represent a main variant of statistical boosting, fit the base-learners in every iteration by minimizing the discrepancy between the learners' predictions and the negative gradient of the loss function, which is evaluated at the current additive predictor \citep{Friedman2001, Buehlmann2003}.
In component-wise gradient boosting, a separate base-learner is specified for each covariate effect, and in every iteration only the best base-learner fit is used to update the model, scaled by a small step length factor \citep{Buehlmann2003, Buehlmann2007}.
Beyond its predictive performance and applicability to high-dimensional data, component-wise gradient boosting allows an intrinsic variable selection when stopped before convergence, as the covariates corresponding to base-learners that have not been used for updating the additive predictor before stopping are not included in the model \citep{Mayr2014, Mayr2012a}.

The stopping iteration is considered the main tuning parameter in gradient boosting; the step length scheme is, in contrast, typically decided a priori. 
In the original formulation of gradient boosting, \cite{Friedman2001} uses shrunk optimal step lengths, i.e., step lengths minimizing the empirical risk along the direction of the fitted base-learners, multiplied by a small shrinkage factor.
Since then, applying the same small step length factors for all base-learners and in all iterations (fixed step lengths) has been established as common practice \citep{Hofner2014, Mayr2017}, as it is simple and does not reduce the predictive performance \citep{Buehlmann2007}.
Shrunk optimal step lengths have, however, recently regained attention in the context of gradient boosting algorithms for generalized additive models for location, scale and shape \citep{Mayr2012b, Thomas2018}, in which each distribution parameter is modeled by a separate additive predictor \citep{Rigby2005}.
As shrunk optimal step lengths balance the fitting procedure across additive predictors by compensating for differing gradient scales, they can improve variable selection and computational efficiency when boosting this model class \citep{Zhang2022, Daub2025}.
Shrunk optimal step lengths have, to the best of our knowledge, only been combined with unpenalized base-learners such as regression trees \citep{Friedman2001} or linear least squares base-learners \citep{Zhang2022, Daub2025} in statistical boosting.

While penalized base-learners are at the core of many applications, as they are required to fit, e.g., non-linear and spatial effects via splines and Markov random fields and allow a fair base-learner selection via equal degrees of freedom \citep{Hofner2011}, there are no theoretical results on how they interact with shrunk optimal step lengths.
In this work, we therefore investigate the behavior of penalized least squares base-learners combined with shrunk optimal step lengths in boosting with a squared error loss ($L_2$ boosting) and compare it with the fixed step length approach.
$L_2$ boosting admits a closed-form solution for the optimal step length and is the standard setting for theoretical analyses of boosting \citep{Buehlmann2003, Schmid2008}. 
Penalized least squares base-learners represent the main class of base-learners in component-wise gradient boosting (for a formal definition, see \Cref{daub:section_methods_PLS_BL}),
where most of the base-learners implemented in the R package \textit{mboost} \citep{Hofner2014} have this structure, inter alia, spline and Markov random field base-learners \citep{Kneib2009}.
Our analysis provides a theoretical basis for GAMLSS boosting algorithms with shrunk optimal step lengths and penalized base-learners, and for evaluating whether to use shrunk optimal step lengths in models with a single additive predictor.

Specifically, we analyze how the optimal step length, the weakness of a boosting update (for a formal definition, see \Cref{daub:def_weakness_update}) and the stopping iteration change with the degree of penalization of the base-learner.
The latter two are central characteristics of boosting algorithms: the weakness of an update drives the risk of overfitting the corresponding effect, while the stopping iteration drives the computational cost of the algorithm.
The penalty parameter of a base-learner is typically specified a priori such that the base-learners have equal degrees of freedom, in order to ensure a fair best base-learner selection.
Its effect on these quantities and the interaction with the step length, which is applied after the selection step, are therefore of direct practical relevance. 
We approach our analysis formally by deriving a representation of a penalized least squares base-learner's hat matrix based on a generalized singular value decomposition.
This decomposition is chosen as it can be applied to any penalized least squares base-learner  with only minor requirements that are always satisfied in practice. 

Based on this representation we establish the following results.
First, under certain conditions the optimal step length increases linearly in the penalty parameter of the base-learner; in the general case, we show that it always lies in a cone-shaped region and provide bounds for it.
Second, the weakness of a boosting update behaves differently under the two step length schemes: for fixed step lengths it always increases in the penalty parameter and converges to one for a positive definite penalty matrix as the penalty grows, whereas for shrunk optimal step lengths it may increase, be approximately constant or decrease in the penalty parameter, depending on the specific covariate data and base-learner specification, and does not converge to one.
Third, while the stopping iteration increases in the penalty parameter for fixed step lengths, it remains approximately constant for shrunk optimal step lengths under certain conditions, with both approaches yielding approximately the same model.

The rest of the paper is structured as follows.
In \Cref{daub:section_methods}, component-wise gradient boosting and penalized least squares base-learners are introduced.
Based on this, the theoretical results on the relationships between the properties of the boosting algorithm and the penalty parameter are derived and the results are compared across step length approaches.
In \Cref{daub:section_illustration}, these relationships are illustrated empirically, and \Cref{daub:section_conclusion} closes with a summary and discussion.

\section{Methods}
\label{daub:section_methods}

\subsection{Boosting with Penalized Least Squares Base-Learners}
\label{daub:section_methods_boosting_penalized_bl}

\subsubsection{Component-wise Gradient Boosting}

Consider the theoretical optimization problem
\begin{align*}
\eta^* (\cdot) = \mathrm{arg\,min}_{\eta \in \mathcal{F}}\, \mathbb{E}(\rho(Y, \eta(X))),
\end{align*}
where $Y$ is a real-valued response variable, $X=(X_1, \dots, X_k)^\top$ is a random vector of real-valued covariates, $\mathcal{F}$ is a class of potential additive predictor functions $\eta: \mathbb{R}^k \to \mathbb{R}$ and $\rho: \mathbb{R}^2 \to \mathbb{R}$ is a loss function that is differentiable and convex with respect to its second argument. 
Given independent and identically distributed realizations $(y_1, x_1), \dots, (y_n, x_n)$, $y_i \in \mathbb{R}, x_i \in \mathbb{R}^k,$ of $(Y, X)$, 
the function $\eta^*(\cdot)$ is estimated by minimizing the empirical risk
\begin{align*}
\mathcal{R}(\eta) := \sum_{i=1}^n \rho(y_i, \eta(x_i)).
\end{align*}

Gradient boosting algorithms approximate $\eta^*(\cdot)$ via functional gradient descent \citep{Friedman2001}, where so-called base-learners are fitted in each iteration $m$ to the negative gradient vector
\begin{align*}
u^{[m]}= \left( -\frac{\partial}{\partial \eta} \rho(y_i, \eta) \bigg\vert_{\eta = \hat{\eta}^{[m-1]}(x_i)}\right)_{i=1,\dots, n} \in \mathbb{R}^n
\end{align*}
evaluated at the current additive predictor.
The negative gradient vector thus takes the role of the response variable.
The notion of a base-learner will be introduced in more detail below; examples are linear regression models estimated by ordinary least squares (OLS) and P-splines with a low number of degrees of freedom.
In component-wise gradient boosting \citep{Buehlmann2003}, 
only the best base-learner fit $\hat{h}^{[m]}_{j^{*[m]}}(\cdot)$ with
\begin{align*}
j^{*[m]} = \mathrm{arg\,min}_{j \in \{1, \dots, J\}} \sum_{i=1}^n \left( u_i^{[m]} - \hat{h}_j^{[m]}\left( x_i^{(j)}\right)\right)^2
\end{align*}
is used to update the additive predictor $\hat{\eta}(\cdot)$ in each iteration, scaled by a step length $\nu^{[m]}$:
\begin{align*}
\hat{\eta}^{[m]}(\cdot) = \hat{\eta}^{[m-1]}(\cdot) + \nu^{[m]}\hat{h}^{[m]}_{j^{*[m]}}(\cdot)
\end{align*}
The component-wise gradient boosting procedure is displayed in \Cref{daub:algo_boosting}.

Most commonly, the step length is set to a small fixed value, e.g., $\nu^{[m]}=\bar{\nu}=0.1$ or $\nu^{[m]}=\bar{\nu}=0.01$.
In this work, we instead focus on a shrunk optimal step length approach,
which will be introduced in \Cref{daub:section_methods_penBL_opt_sl}.
To avoid overfitting, the iterative updates are typically stopped before convergence, which yields a regularization of the model and, in combination with the component-wise update, an intrinsic variable selection.
Since the step length scheme is typically decided beforehand, the number of iterations $m_\text{stop}$ is the main tuning parameter of a boosting algorithm and can for example be determined via cross-validation techniques or information criteria \citep{Hofner2014}.
Base-learner specific hyperparameters, in contrast, are usually not optimized but specified a priori, e.g., by assigning an equal number of degrees of freedom to all base-learners \citep{Hofner2011}.

The model resulting from a boosting algorithm is a linear combination of scaled simple building blocks $h_j:\mathbb{R}^{q_j} \to \mathbb{R}, j=1, \dots, J,$ which are specified and estimated by base-learners.
The $j$th base-learner uses the covariate realizations $x_1^{(j)}, \dots, x_n^{(j)} \in \mathbb{R}^{q_j}, q_j \leq k$, i.e., the subvectors of $x_1, \dots, x_n$ containing its covariates, together with the negative gradient vector $u=(u_i)_i \in \mathbb{R}^n$ to estimate $h_j(\cdot)$:
\begin{align*}
\left(u_1, x_1^{(j)} \right) , \dots, \left(u_n, x_n^{(j)}\right) \xrightarrow{\text{base-learner}_j} \hat{h}_j(\cdot)
\end{align*}
As we consider a general base-learner function $h_j(\cdot)$,
the iteration index $m$ is dropped here.
A base-learner can thus be characterized by the map
\begin{align*}
f_j: \mathbb{R}^n \to \mathbb{R}^n, \left(u_1, \dots, u_n\right)^\top \mapsto \left(\hat{h}_j(x_1^{(j)}), \dots, \hat{h}_j(x_n^{(j)})\right)^\top,
\end{align*}
which assigns to the response vector the corresponding vector of fitted values at the observed covariate realizations.
For the class of base-learners we consider in this work, $f_j$ is linear and can be written as
\begin{align*}
f_j: \mathbb{R}^n \to \mathbb{R}^n, \left(u_1, \dots, u_n\right)^\top \mapsto \mathcal{H}^{(j)} u,
\end{align*}
where $\mathcal{H}^{(j)} \in \mathbb{R}^{n \times n}$ denotes the hat matrix of the base-learner and $\left(\hat{h}_j\left(x_i^{(j)}\right)\right)_i = \mathcal{H}^{(j)} u$ holds.
$\mathcal{H}^{(j)}$ only depends on the covariate data and on the base-learner specification, but not on the negative gradient vector, and fully characterizes a base-learner; 
we will therefore use the hat matrix as representative of a base-learner throughout this work.
Many base-learners used in statistical boosting, including the examples mentioned above,  
belong to the class of penalized least squares base-learners, which we focus on in this work and introduce next.

\begin{algorithm}[tb]
\caption{Component-wise gradient boosting algorithm}\label{daub:algo_boosting}
\begin{algorithmic}[1]
\State Initialize the additive predictor $\hat{\eta}^{[0]}$ 
with an offset value.
\For{$m=1$ \text{\rm{to}} $m_\text{\rm{stop}}$}
\State Compute the negative gradient vector \\
\hspace*{3em} $u^{[m]}= \left( -\frac{\partial}{\partial \eta} \rho(y_i, \eta) \middle\vert_{\eta = \hat{\eta}^{[m-1]}(x_i)}\right)_{i=1,\dots, n} \in \mathbb{R}^n.$
\State Fit every base-learner to the negative gradient vector: \\
\hspace*{3em} $\left(u_1^{[m]}, x_1^{(j)} \right) , \dots, \left(u_n^{[m]}, x_n^{(j)}\right) \xrightarrow{\text{base-learner}_j} \hat{h}^{[m]}_j(\cdot), j = 1, \dots \, , J$
\State Select the best-fitting base-learner $\hat{h}^{[m]}_{j^{*[m]}}$, where \\
\hspace*{3em}  $j^{*[m]} = \mathrm{arg\,min}_{j \in \{1, \dots, J\}} \sum_{i=1}^n \left( u_i^{[m]} - \hat{h}_j^{[m]}\left( x_i^{(j)}\right)\right)^2$. \label{daub:algo_line_select_base-learner}
\State Choose the step length $\nu^{[m]}$.
\label{daub:algo_line_steplength}
\State Compute the update \\
\hspace*{3em} $\hat{\eta}^{[m]}(\cdot) = \hat{\eta}^{[m-1]}(\cdot) + \nu^{[m]}\hat{h}^{[m]}_{j^{*[m]}}(\cdot)$.
\EndFor
\end{algorithmic}
\end{algorithm}

\subsubsection{Penalized Least Squares Base-Learners}
\label{daub:section_methods_PLS_BL}

Consider a penalized least squares regression setting with design matrix $X \in \mathbb{R}^{n \times p}$, positive semi-definite penalty matrix $K \in \mathbb{R}^{p \times p}$ and penalty parameter $\lambda \in \mathbb{R}^+_0$, which are determined by the base-learner specification. 
We assume $X, K \neq 0$, $\lambda > 0$ if $\mathrm{rank}(X)<p$, $\mathrm{ker}(X) \cap \mathrm{ker}(K) = \{0\}$, and drop the index $j$ corresponding to the base-learner for notational convenience from here on.
For penalized least squares (PLS) base-learners, $\left(\hat{h}_j\left(x_i^{(j)}\right)\right)_i$ is given by $X \hat{\beta}$, where $\hat{\beta}$ solves the optimization problem
\begin{align}
\min_{\beta \in \mathbb{R}^p} \Vert u - X \beta \Vert_2^2 + \lambda \beta^\top K \beta.
\label{daub:eq_opt_problem_penalizedBL}
\end{align}
Here, $\Vert \cdot \Vert^2_2$ denotes the squared Euclidean norm and the negative gradient $u \in \mathbb{R}^n$ evaluated at the current model takes the role of the response variable.
The base-learner can thus be represented by the hat matrix $\mathcal{H}_\lambda$
\begin{align}\label{daub:eq_H_basic}
\mathcal{H}_\lambda = X (X^\top X + \lambda K)^{-1} X^\top,
\end{align}
which specifies how a prediction of the negative gradient is obtained based on the covariate data and the base-learner specification.

The optimization problem in \cref{daub:eq_opt_problem_penalizedBL} is a Tikhonov regularization problem in general form \citep{Tikhonov1963}, since for $K = L ^\top L$ it is equivalent to \citep{Hansen2010}
\begin{align*}
\min_{\beta \in \mathbb{R}^p} \Vert X\beta - u \Vert_2^2 + \lambda \Vert L \beta \Vert_2^2 \quad \Leftrightarrow \quad 
\min_{\beta \in \mathbb{R}^p} \left\Vert \begin{pmatrix} X \\ \sqrt{\lambda} L \end{pmatrix} \beta - \begin{pmatrix} u \\ 0 \end{pmatrix} \right\Vert_2^2 .
\end{align*}
Therefore, its solution can be characterized through a generalized singular value decomposition (GSVD) of $(X, L)$, which we utilize to derive a more informative representation of $\mathcal{H}_\lambda$.
For $X \in \mathbb{R}^{n\times p}, n>p,$ and $L \in \mathbb{R}^{p\times p}$ positive semi-definite with $\mathrm{ker}(X) \cap \mathrm{ker}(L) = \{0\}$, the GSVD of $(X, L)$
\begin{align*}
X = \tilde{U} \begin{pmatrix}\mathrm{diag}\left(\left(\zeta_j\right)_j\right) \\ 0\end{pmatrix} Z, \quad L = V \mathrm{diag}\left(\left(\psi_j\right)_j\right) Z
\end{align*}
exists \citep{vanLoan1976, Paige1981}, where $\tilde{U} \in \mathbb{R}^{n \times n}$ with $\tilde{U}^\top \tilde{U} = I_n$, $V \in \mathbb{R}^{p \times p}$ with $V^\top V = I_p$, $Z \in \mathbb{R}^{p \times p}$ non-singular and $\zeta_j, \psi_j \geq 0$ with $\zeta_j^2 + \psi_j^2 = 1$ for all $j=1, \dots, p$.
Here, $(\zeta_j, \psi_j), j= 1, \dots, p$, are called the generalized singular value pairs and $\frac{\zeta_j}{\psi_j} \in \mathbb{R}_0^+ \cup \{\infty\}, j=1, \dots, p$ with $\frac{\zeta_1}{\psi_1} \geq \frac{\zeta_2}{\psi_2} \geq \dots \geq \frac{\zeta_p}{\psi_p}$ are the corresponding generalized singular values.
As a GSVD jointly diagonalizes two matrices using a shared set of right singular vectors, it extends a singular value decomposition in a similar way as a generalized eigenvalue decomposition extends an eigenvalue decomposition.
The relationship between a GSVD of $(X, L)$ and a generalized eigenvalue decomposition of $(X^\top X, K), K=L^\top L,$ mirrors the relationship between their non-generalized counterparts. 
In particular, for a positive definite $K$ the squared generalized singular values $\frac{\zeta_j^2}{\psi_j^2}, j = 1, \dots, p,$ equal the generalized eigenvalues.
For notational convenience, we use the reduced GSVD of $(X, L)$ from here on
\begin{align}
X = U \mathrm{diag}\left(\left(\zeta_j\right)_j\right) Z, \quad L = V \mathrm{diag}\left(\left(\psi_j\right)_j\right) Z,
\label{daub:eq_GSVD_XL}
\end{align}
where $U = \tilde{U}_{(\cdot , (1, \dots, p))} \in \mathbb{R}^{n \times p}$ contains the left generalized singular vectors of $X$ without the basis of the null space of $X^\top$ completing it to an orthonormal basis of $\mathbb{R}^{n}$.
The remaining notation stays as specified above.

Using the GSVD of $(X, L)$ from \cref{daub:eq_GSVD_XL}, we obtain the following representation of $\mathcal{H}_\lambda$:

\begin{restatable}{proposition}{HLambda}\label{daub:theorem_H-lambda}
Consider a PLS base-learner with design matrix $X \in \mathbb{R}^{n \times p}$, positive semi-definite penalty matrix $K=L^\top L \in \mathbb{R}^{p \times p}$ and penalty parameter $\lambda \in \mathbb{R}^+_0$, where $\lambda > 0$ if $\mathrm{rank}(X) < p$.
Then the hat matrix $\mathcal{H}_\lambda = X (X^\top X + \lambda K)^{-1} X^\top$ of the base-learner can be written as
\begin{align}\label{daub:eq_H-lambda}
\mathcal{H}_\lambda = U \mathrm{diag}\left(\left(\frac{\zeta_j^2}{\zeta_j^2 + \lambda\psi_j^2}\right)_j\right) U^\top,
\end{align}
where $(\zeta_j,\psi_j)$, $j = 1, \dots, p$, are the generalized singular value pairs of $(X, L)$ and $U \in \mathbb{R}^{n \times p}$ is the corresponding matrix of left generalized singular vectors of $X$.
\end{restatable}

\noindent 
The proof is given in \Cref{appx_proof_theorem_H-lambda}.
\begin{restatable}{plainbox}{HLambdaEigenvals}
This representation implies that $\mathcal{H}_\lambda$ has the eigenvalues $\frac{\zeta_1^2}{\zeta_1^2 + \lambda\psi_1^2}, \dots, \frac{\zeta_p^2}{\zeta_p^2 + \lambda\psi_p^2}$, while the remaining $n-p$ eigenvalues are 0. 
The corresponding orthonormal eigenvectors are the columns of $(U, U_\perp)$, where $U_\perp \in \mathbb{R}^{n \times (n-p)}$ contains an orthonormal basis of the orthogonal complement of $U$ as columns.
\end{restatable}
For further details, see \Cref{appx_proof_comment_theorem_H-lambda}.
Under additional assumptions, the decomposition of $\mathcal{H}_\lambda$ simplifies, yielding representations more common in the statistics literature:

\begin{restatable}{remark}{HLambdaSpecialCases}\label{daub:remark_H-lambda_special_cases}
Consider a PLS base-learner with design matrix $X \in \mathbb{R}^{n \times p}$, positive semi-definite penalty matrix $K=L^\top L \in \mathbb{R}^{p \times p}$ and penalty parameter $\lambda \in \mathbb{R}^+_0$.
Let $(\zeta_j, \psi_j)$, $j=1, \dots, p$, denote the generalized singular value pairs of $(X,L)$ and $U \in \mathbb{R}^{n \times p}$ the corresponding matrix of left generalized singular vectors of $X$.
Then the representation in \Cref{daub:theorem_H-lambda} simplifies as follows:
\begin{enumerate}[label=(\roman*)]
\item If $\mathrm{rank}(X)=p$, then $\zeta_j > 0$ for all $j=1,\dots, p$, and the hat matrix can be written as
\begin{align*}
\mathcal{H}_\lambda = U \mathrm{diag}\left(\left(\frac{1}{1 + \lambda\tilde{\gamma}_j}\right)_j\right) U^\top,
\end{align*}
where $\tilde{\gamma}_j = \frac{\psi_j^2}{\zeta_j^2}$, $j=1,\dots, p$, are the generalized eigenvalues of $(K, X^\top X)$. 
\item If $\mathrm{rank}(X)=p$ and $\mathrm{rank}(K)=p$, then $\zeta_j, \psi_j > 0$ for all $j=1,\dots, p$, and the hat matrix can be written as
\begin{align*}
\mathcal{H}_\lambda = U \mathrm{diag}\left(\left(\frac{1}{1 + \frac{\lambda}{\gamma_j}}\right)_j\right) U^\top,
\end{align*}
where $\gamma_j = \frac{\zeta_j^2}{\psi_j^2}$, $j=1,\dots, p,$ are the generalized eigenvalues of $(X^\top X, K)$.
\item For a ridge penalty, i.e., $K=I_p$, and $\mathrm{rank}(X)=p$, 
the ordinary singular value decomposition 
\begin{align*}
X = \tilde{U} \begin{pmatrix}\mathrm{diag}\left(\left(\tilde{\zeta}_j\right)_j\right) \\ 0\end{pmatrix} \tilde{V}^\top
\end{align*}
with orthogonal matrices $\tilde{U} \in \mathbb{R}^{n \times n}$ and $\tilde{V} \in \mathbb{R}^{p \times p}$ suffices, and the hat matrix can be written as
\begin{align*}
\mathcal{H}_\lambda = U \mathrm{diag}\left( \left(\frac{1}{1 + \frac{\lambda}{\tilde{\zeta}_j^2}}\right)_j \right)U^\top,
\end{align*}
where $\tilde{\zeta}_j = \frac{\zeta_j}{\psi_j} > 0$, $j = 1, \dots, p$, are the singular values of $X$ and $U = \tilde{U}_{(\cdot , (1, \dots, p))} \in \mathbb{R}^{n \times p}$ contains the first $p$ left singular vectors of $X$. 
\end{enumerate}
\end{restatable}

\noindent The proof is given in \Cref{appx_proof_remark_H-lambda_special_cases}.
Hence, if all squared generalized singular values $\frac{\zeta_j^2}{\psi_j^2}, j=1, \dots, p,$ are finite and non-zero, they are equal to the generalized eigenvalues $\gamma_j$ of $(X^\top X, K)$ and to the reciprocals of the Demmler-Reinsch eigenvalues $\tilde{\gamma}_j$ from \Cref{daub:remark_H-lambda_special_cases} \textit{(i)}.
They can therefore be understood as signal-to-penalty ratios of the corresponding spectral directions $u_1, \dots, u_p$ of $\mathcal{H}_\lambda$. 

Since generalized eigenvalue decompositions are more familiar to most readers than GSVDs, 
we base our interpretations throughout the paper on the generalized eigenvalues of $(X^\top X, K)$ instead of on the squared generalized singular values of $(X, L)$.
In case of a singular $K$, the notion of generalized eigenvalues is extended to the $p-\mathrm{rank}(K)$ unpenalized spectral directions $u_j$ with $\psi_j=0$ by setting the corresponding generalized eigenvalues to infinity.
We nevertheless use a generalized singular value decomposition for the theoretical derivations, since it is more generally applicable than a generalized eigenvalue decomposition or a Demmler-Reinsch orthogonalization \citep{Demmler1975}: 
a generalized eigenvalue decomposition requires $K$ to be non-singular, which is, e.g., for uncentered spline or Markov random field base-learners not satisfied.
For a Demmler-Reinsch orthogonalization, which has its origins in the spline literature, the design matrix of the base-learner is required to have full column rank.
For example for categorical or discrete spatial data that contain categories or regions without observations, this is not the case.

Since boosting approaches build a model as an ensemble of weak learners, the weakness of the base-learners and of the corresponding boosting updates is an important characteristic of the algorithm.
It can be defined as follows:
\begin{definition}\label{daub:def_weakness_update}
For a base-learner with hat matrix $\mathcal{H} \in \mathbb{R}^{n \times n}$, the weakness of the base-learner is defined as
\begin{align*}
\mathcal{W}(\mathcal{H}) := \frac{1}{n} \Vert I_n - \mathcal{H} \Vert_F^2,
\end{align*}
where $\Vert A \Vert_F^2 := \mathrm{tr}(A^\top A)$ denotes the squared Frobenius norm of $A \in \mathbb{R}^{n \times n}$. 
Accordingly, the weakness of the corresponding boosting update with step length $\nu \in \mathbb{R}_0^+$ is
\begin{align*}
\mathcal{W}(\nu\mathcal{H}) = \frac{1}{n} \Vert I_n - \nu \mathcal{H} \Vert_F^2.
\end{align*}
\end{definition}

\noindent
Behind the construction of this measure lies the following rationale:
if the residual vector $u-\hat{u} = (I_n -\mathcal{H}) u$ from the base-learner fit is smaller than the response vector $u$, the base-learner has a `learning capacity', which is the case if $\frac{1}{n} \Vert I_n - \mathcal{H}_\lambda \Vert_F^2 < 1$ \citep{Buehlmann2007}.
Based on this concept, other appropriately scaled matrix norms could also be employed to define a measure for the weakness of an update \citep{Buehlmann2007}; in using the scaled squared Frobenius norm we follow \cite{Schmid2008}.
Applying \Cref{daub:theorem_H-lambda}, the weakness $\mathcal{W}$ of a PLS base-learner update can be expressed by
\begin{align}
\mathcal{W}(\nu\mathcal{H}_\lambda) = \frac{1}{n} \Vert I_n - \nu \mathcal{H}_\lambda \Vert_F^2 = 1 - \frac{2\nu}{n} \left( \sum_{j=1}^p \frac{\zeta_j^2}{\zeta_j^2 + \lambda\psi_j^2} \right) + \frac{\nu^2}{n} \left( \sum_{j=1}^p \frac{\zeta_j^4}{\left(\zeta_j^2 + \lambda\psi_j^2\right)^2} \right). \label{daub:eq_weakness_bl}
\end{align} 
Details on the derivation of \cref{daub:eq_weakness_bl} can be found in the proof of \Cref{daub:theorem_weakness_update_fixed_sl} (see \Cref{daub:appdx_proof_theorem_weakness_update_fixed_sl}).
Based on this representation, we derive the following results on the relationship between the weakness of a PLS base-learner update and the penalty parameter $\lambda$, which generalize Theorem 2 by \cite{Schmid2008}:

\begin{restatable}{theorem}{WeaknessNufixedLambdaProps}\label{daub:theorem_weakness_update_fixed_sl}
Consider a PLS base-learner with hat matrix $\mathcal{H}_\lambda = X (X^\top X + \lambda K)^{-1} X^\top$, where $X \in \mathbb{R}^{n \times p}$ is the design matrix, $K=L^\top L \in \mathbb{R}^{p \times p}$ the positive semi-definite penalty matrix and $\lambda \in \mathbb{R}^+_0$ the penalty parameter, with $\lambda > 0$ if $\mathrm{rank}(X) < p$.
Further, let $\bar{\nu} \in (0, 1)$ be a fixed step length and $\tilde{j}:= \mathrm{dim}(\mathrm{ker}(K))$.
Then the weakness $\mathcal{W}$ of the update satisfies:
\begin{enumerate}[label=(\roman*)]
\item If $\mathrm{rank}(X) + \mathrm{rank}(K) > p$, then $\frac{\partial}{\partial \lambda} \mathcal{W}(\bar{\nu}\mathcal{H}_\lambda) > 0$.
\item If $K$ is positive definite, then 
$\lim_{\lambda \to \infty} \mathcal{W}(\bar{\nu}\mathcal{H}_\lambda) = 1$.
\item If $K$ is singular, then
$\lim_{\lambda \to \infty} \mathcal{W}(\bar{\nu}\mathcal{H}_\lambda) = 1 - \frac{\tilde{j}}{n} \, \bar{\nu} (2 - \bar{\nu}) < 1$.
\end{enumerate}
\end{restatable}

\noindent
The proof is given in \Cref{daub:appdx_proof_theorem_weakness_update_fixed_sl}.
The complexity of a PLS base-learner update thus monotonically decreases in the penalty parameter $\lambda$.
For a positive definite penalty matrix $K$, the boosting update converges to an update with no contribution to the current model; if $K$ is singular, the contribution of the $\tilde{j}$ unpenalized spectral directions does not vanish, resulting in a limit smaller than one.

Since weaker updates typically lead to a later stopping iteration \citep{Schmid2008}, the choice of $\lambda$ has an effect on when the algorithm is stopped.
In general, the stopping iteration depends on a complex interplay between the response variable and covariate effects as well as on the stopping criterion.
To isolate the relationship between the stopping iteration and the penalty parameter $\lambda$ from effects on the base-learner selection, we consider a model with a single base-learner.
Models with multiples base-learners, for which $\lambda$ additionally affects the base-learner selection step, are beyond the scope of this paper.

Combining \Cref{daub:theorem_H-lambda} with the results from \cite{Buehlmann2007} and disregarding the offset, we obtain the hat matrix of the overall boosting model with a single PLS base-learner and a fixed step length $\bar{\nu} \in (0, 1)$ in iteration $m$
\begin{align}
\mathcal{B}_m = I - (I - \bar{\nu}\mathcal{H}_\lambda)^m
= U \,\mathrm{diag}\left(\left(1-\left(1-\frac{\bar{\nu}\zeta_j^2}{\zeta_j^2+\lambda\psi_j^2}\right)^m\right)_j\right) U^\top .
\label{daub:eq_Bm_fixed}
\end{align}
With respect to the relationship of the model hat matrix and the stopping iteration with the penalty parameter $\lambda$, this implies:
\begin{restatable}{remark}{MstopLambdaFixed}\label{daub:remark_mstop_lambda_fixed}
Consider an $L_2$ boosting algorithm with a fixed step length $\bar{\nu}$, $0<\bar{\nu}\ll 1$, and a single PLS base-learner with hat matrix $\mathcal{H}_\lambda$ and generalized singular value pairs $(\zeta_j, \psi_j), j=1, \dots, p$.
Let $\mathcal{B}_m(\lambda)$ denote the model hat matrix from \cref{daub:eq_Bm_fixed} in iteration $m \in \mathbb{N}$ if the base-learner has the penalty parameter $\lambda \in \mathbb{R}^+_0$.

\begin{enumerate}[label=(\roman*)]
\item If $\frac{\zeta_j^2}{\psi_j^2} = \frac{\zeta^2}{\psi^2} =: \gamma \in \mathbb{R}^+$ for all $j=1, \dots, p$, then for an arbitrary iteration $\tilde{m} \in \mathbb{N}$, an arbitrary $\tilde{\lambda} \in \mathbb{R}^+_0$ and every $\lambda \in \mathbb{R}^+_0$ holds
\begin{align}
\mathcal{B}_{\tilde{m}} (\tilde{\lambda}) 
\approx \mathcal{B}_m(\lambda) \quad \text{with }\,
 m = \left\lfloor \tilde{m} \left( 1+\frac{\lambda - \tilde{\lambda}}{\gamma + \tilde{\lambda}} \right) \right\rceil,
 \label{daub:eq_Bm_lambda_fixed}
\end{align}
where $\lfloor a \rceil$ denotes the nearest integer of $a \in \mathbb{R}$.

\noindent If the stopping iteration is determined by a stopping criterion that depends on the iteration only through the current model, the stopping iterations for $\lambda$ and $\tilde{\lambda}$ satisfy
\begin{align*}
 m_\text{stop}(\lambda) \approx m_\text{stop}(\tilde{\lambda}) \left( 1+\frac{\lambda - \tilde{\lambda}}{\gamma + \tilde{\lambda}} \right).
\end{align*}

\item If $K$ is positive definite, then for every $m \in \mathbb{N}$ holds
\begin{align*}
\lim_{\lambda \to \infty} \bar{\nu}\mathcal{H}_\lambda = 0 \quad \text{and} \quad \lim_{\lambda \to \infty} \mathcal{B}_m(\lambda) = 0.
\end{align*}

\noindent For $\lambda \to \infty$, a stopping iteration obtained by a suitable stopping criterion thus tends to infinity.

\end{enumerate}

\end{restatable}
\noindent Details on the derivation can be found in \Cref{daub:appdx_proof_remark_mstop_lambda_fixed}.
For a single base-learner with equal generalized eigenvalues, a boosting algorithm with different values of $\lambda$ thus goes through approximately the same path of model hat matrices; only the number of iterations required to reach a given model hat matrix differs.
The number of iterations needed to reach a certain model hat matrix increases approximately linearly in $\lambda$, such that the weaker updates resulting from a larger penalty parameter (see \Cref{daub:theorem_weakness_update_fixed_sl}) are compensated by a larger number of iterations.
Consequently, a stopping criterion that depends on the iteration only through the current model selects approximately the same model hat matrix for all values of $\lambda$, and the effect estimates are approximately independent of $\lambda$.
As $\lambda$ tends to infinity, however, each update vanishes in the case of a positive definite $K$, 
and thus in any fixed iteration the overall model converges to the model of only the offset.
This is in line with the result that the weakness of an update converges to one as $\lambda \to \infty$ (see \Cref{daub:theorem_weakness_update_fixed_sl} \textit{(ii)}).
In this limit, the weaker updates cannot be compensated by a finite number of iterations.

\subsection{Combining Shrunk Optimal Step Lengths and Penalized Least Squares Base-Learners}
\label{daub:section_methods_penBL_opt_sl}

Up to now, we have considered boosting with small fixed step lengths, which is the common default in statistical boosting \citep{Hofner2014, Mayr2017}.
We next investigate properties of using shrunk optimal step lengths \citep{Friedman2001, Zhang2022} in combination with PLS base-learners and compare the characteristics of the resulting update to those obtained with fixed step lengths.

When using shrunk optimal step lengths, the step length in iteration $m$ is defined as
\begin{align*}
\nu^{[m]} := \kappa \nu^{*[m]},
\end{align*}
where $\kappa \in \mathbb{R}^+$ with $\kappa \ll 1$ is a shrinkage factor ensuring small updates and
$\nu^{*[m]} \in \mathbb{R}$ is the optimal step length in iteration $m$.
Given the selected base-learner fit $\mathcal{H}_\lambda^{(j^{*[m]})} u^{[m]}$, 
the optimal step length $\nu^{*[m]}$ solves the optimization problem
\begin{align*}
\min_{\nu \in \mathbb{R}} \sum_{i=1}^n \rho\left(y_i, \eta^{[m-1]}(x_i) + \nu {\mathcal{H}_\lambda^{(j^{*[m]})}}_{i\cdot} \, u^{[m]} \right), 
\end{align*}
where $x_i\in \mathbb{R}^k$ contains all covariate realizations for observation $i$.
When using shrunk optimal step lengths, the boosting update is therefore determined in a two-stage optimization procedure.
First, the base-learners are fitted to the current negative gradient vector, which is done by solving the optimization problem in \cref{daub:eq_opt_problem_penalizedBL}, and the best-fitting base-learner determines the direction of the update.
Second, the optimal step length corresponding to the best base-learner fit is computed, which determines how far the update moves in this direction.
In the following, we investigate properties of the shrunk optimal step length in $L_2$ boosting, for which the optimal step length can be derived in closed form.

\begin{restatable}{plainbox}{NuoptDerivation}
In $L_2$ boosting, the empirical risk in iteration $m$ is 
\begin{align*}
\mathcal{R}(\eta^{[m]}) = \sum_{i=1}^n \rho(y_i, \tilde{\eta}_i^{[m]}) = \frac{1}{2}\left\Vert y - \tilde{\eta}^{[m]} \right\Vert_2^2,
\end{align*}
where $y\in \mathbb{R}^n$ is the vector of observed responses, $\tilde{\eta}^{[m]} := (\eta^{[m]}(x_i))_i\in \mathbb{R}^n$ is the vector of predicted responses in iteration $m$ and $\Vert \cdot \Vert^2_2$ denotes the squared Euclidean norm.
Since the negative gradient vector in $L_2$ boosting equals the residual vector, i.e., $u^{[m]}= \left( -\frac{\partial}{\partial \tilde{\eta}_i} \sum_{l=1}^n \rho(y_l, \tilde{\eta}_l) \middle\vert_{\tilde{\eta}_i = \tilde{\eta}^{[m-1]}_i}\right)_i =y-\tilde{\eta}^{[m-1]}$, the optimal step length $\nu^{*[m]}$ solves
\begin{align}
\min_{\nu \in \mathbb{R}} \left\Vert y - \tilde{\eta}^{[m]} \right\Vert_2^2 
=\min_{\nu \in \mathbb{R}} \left\Vert y - \left(\tilde{\eta}^{[m-1]} + \nu \mathcal{H}_\lambda^{(j^{*[m]})} u^{[m]} \right) \right\Vert_2^2 
= \min_{\nu \in \mathbb{R}} \left\Vert u^{[m]} - \nu \mathcal{H}_\lambda^{(j^{*[m]})} u^{[m]} \right\Vert_2^2,
\label{daub:eq_optimization_problem_sl_L2}
\end{align}
for which we assume $\mathcal{H}_\lambda^{(j^{*[m]})} u^{[m]} \neq 0$.
As the solution of \cref{daub:eq_optimization_problem_sl_L2} we obtain 
\begin{align}
\nu^{*[m]} = \frac{ {u^{[m]}}^\top \mathcal{H}_\lambda^{(j^{*[m]})} u^{[m]}}{{u^{[m]}}^\top \mathcal{H}_\lambda^{(j^{*[m]})} \mathcal{H}_\lambda^{(j^{*[m]})} u^{[m]}}. \label{daub:eq_opt_sl_L2}
\end{align}
\end{restatable}

\noindent Details on the derivation can be found in \Cref{daub:appdx_deriv_opt_sl_L2}.
Note that for $\lambda=0$ the hat matrix $\mathcal{H}_\lambda^{(j^{*[m]})}$ is idempotent, hence \cref{daub:eq_opt_sl_L2} directly implies $\nu^{*[m]}=1$ in this case. 
From here on, the index $m$ is dropped for notational convenience and we implicitly assume that the considered hat matrix corresponds to the selected base-learner with index $j^{*[m]}$.
Using the representation of $\mathcal{H}_\lambda$ from \Cref{daub:theorem_H-lambda}, the optimal step length corresponding to a PLS base-learner can be rewritten as
\begin{align}
\nu^* (\lambda) 
= \frac{u^\top U \mathrm{diag}\left(\left(\frac{\zeta_j^2}{\zeta_j^2 + \lambda\psi_j^2}\right)_j\right) U^\top  u}
{u^\top U \mathrm{diag}\left(\left(\frac{\zeta_j^4}{\left(\zeta_j^2 + \lambda\psi_j^2\right)^2}\right)_j\right) U^\top  u} 
= \frac{\sum_{j=1}^p \tilde{u}_j^2 \frac{\zeta_j^2}{\zeta_j^2 + \lambda\psi_j^2}}
{\sum_{j=1}^p \tilde{u}_j^2 \frac{\zeta_j^4}{\left(\zeta_j^2 + \lambda\psi_j^2\right)^2}} ,
\label{daub:eq_opt_sl-lambda}
\end{align}
where we define $\tilde{u} := U^\top u \in \mathbb{R}^p$.

Based on this representation, the following properties of the optimal step length in relation to the penalty parameter $\lambda$ can be obtained:
\begin{restatable}{theorem}{NuoptLambdaProps}\label{daub:theorem_nu_opt_lambda_properties}
Consider the selected PLS base-learner with hat matrix $\mathcal{H}_\lambda\in \mathbb{R}^{n\times n}$, design matrix $X \in \mathbb{R}^{n \times p}$, positive semi-definite penalty matrix $K=L^\top L \in \mathbb{R}^{p \times p}$ and penalty parameter $\lambda \in \mathbb{R}^+_0$ in an $L_2$ boosting iteration with negative gradient vector $u \in \mathbb{R}^n$, where $\lambda > 0$ if $\mathrm{rank}(X) < p$ and $\mathcal{H}_\lambda u \neq 0$.
Let $(\zeta_j, \psi_j), j=1, \dots, p,$ denote the generalized singular value pairs of $(X, L)$ and $U \in \mathbb{R}^{n \times p}$ the corresponding matrix of left generalized singular vectors of $X$.
Further, define $\gamma_j:= \frac{\zeta_j^2}{\psi_j^2} \in \mathbb{R}_0^+ \cup \{\infty\}, j=1, \dots, p,$ with $\gamma_1 \geq \gamma_2 \geq \dots \geq \gamma_p$, $\tilde{u} := U^\top u \in \mathbb{R}^p$ and $\tilde{\mathcal{J}} := \{j \in \{1, \dots, p\}: \psi_j = 0\}$.
For the relationship between the optimal step length $\nu^*$ and the penalty parameter $\lambda$, the following properties hold:
\begin{enumerate}[label=(\roman*)]
\item Using the conventions $\frac{x}{\infty} := 0$ and $\frac{x}{0} := \infty$ for $x \in \mathbb{R}^+$, holds
\begin{align*}
1 + \frac{\lambda}{\gamma_1} \leq \nu^*(\lambda) \leq 1 + \frac{\lambda}{\gamma_p}.
\end{align*}
\item If $\frac{\zeta_j^2}{\psi_j^2} = \gamma_j = \gamma \in \mathbb{R}^+$ for all $j=1, \dots, p$, then 
\begin{align}
\nu^*(\lambda) = 1 + \frac{\lambda}{\gamma}.
\label{daub:eq_opt_sl-lambda_approx}
\end{align}
\item For every $k =1, \dots, p$ with $\gamma_k>0$
\begin{align}
\lim_{\frac{\tilde{u}^2_k}{\sum_{j=1}^p \tilde{u}^2_j} \to 1} \nu^*(\lambda) = 1 + \frac{\lambda}{\gamma_k}
\label{daub:eq_opt_sl-lambda_approx_minmax}
\end{align}
holds using the same conventions as in \textit{(i)}.
\item If $K$ is positive definite, then
$\lim_{\lambda \to \infty} \nu^*(\lambda) = \infty$.
\item  If $K$ is singular and $\sum_{j \in \tilde{\mathcal{J}}} \tilde{u}_j^2 > 0$, then
$\lim_{\lambda \to \infty} \nu^*(\lambda) = 1$.
\end{enumerate}
\end{restatable}

\noindent
The proof is given in \Cref{daub:appdx_proof_theorem_nu_opt_lambda_properties}. 
We thus find an approximate positive linear relationship between the optimal step length $\nu^*$ and the penalty parameter $\lambda$ for PLS base-learners with approximately equal generalized eigenvalues $\gamma_j$ of $(X^\top X, K)$.
In the more general case of differing finite generalized eigenvalues, the optimal step length lies in a cone-shaped corridor determined by the largest and the smallest generalized eigenvalue.
If $K$ is singular, the lower bound becomes a constant of one, and for $\text{rank}(X)<p$ the upper bound degenerates since with $\gamma_p = 0$ it is infinitely large.
Where inside the corridor the optimal step length lies is determined by the weights $\tilde{u}^2_j$, which reflect how the mass of the negative gradient is distributed over the different spectral directions $u_1, \dots, u_p$ of $\mathcal{H}_\lambda$, or equivalently over the left generalized singular vectors of $X$.
If one direction $k$ resembles the negative gradient much better than the others and concentrates almost all mass, i.e., $\frac{\tilde{u}^2_k}{\sum_{j=1}^p \tilde{u}^2_j} \approx 1$, the relationship between $\nu^*$ and $\lambda$ is approximately linear and $\gamma_k$ determines the slope.
As the weights $\tilde{u}_j^2$ can vary across boosting iterations and $\lambda$ values, the relationship between $\nu^*$ and $\lambda$ can be non-linear or even non-monotonic.
Irrespective of the weights and the distribution of the generalized eigenvalues, $\nu^*$ always tends to infinity as $\lambda$ increases for a positive definite $K$.
If $K$ is singular, $\nu^*$ tends to one provided that there is gradient mass on the unpenalized spectral directions $j \in \tilde{\mathcal{J}}$.
The convergence can be, however, very slow and therefore not visible for $\lambda$ ranges used in practice, namely if the mass on the unpenalized directions is comparatively small and the finite generalized eigenvalues are large.
This follows from the proof of \Cref{daub:theorem_nu_opt_lambda_properties} \textit{(v)}, as it yields
\begin{align*}
\nu^*(\lambda) \approx 1 \Leftrightarrow \lambda 
\gg 
\frac{\sum_{j \in \mathcal{J} \setminus \tilde{\mathcal{J}}} \tilde{u}^2_j \gamma_j}{\sum_{j \in \tilde{\mathcal{J}}} \tilde{u}^2_j},
\end{align*}
where $\mathcal{J} := \{1, \dots, p\}$.

With respect to the weakness of updates obtained using shrunk optimal step lengths, the following properties can be inferred from the results of \Cref{daub:theorem_nu_opt_lambda_properties}:

\begin{restatable}{theorem}{WeaknessNuoptLambdaProps}\label{daub:theorem_weakness_update_opt_sl}
Consider the selected PLS base-learner with hat matrix $\mathcal{H}_\lambda\in \mathbb{R}^{n\times n}$, design matrix $X \in \mathbb{R}^{n \times p}$, positive semi-definite penalty matrix $K=L^\top L \in \mathbb{R}^{p \times p}$ and penalty parameter $\lambda \in \mathbb{R}^+_0$ in an $L_2$ boosting iteration with negative gradient vector $u \in \mathbb{R}^n$ and shrunk optimal step length $\kappa\nu^* \in \mathbb{R}^+$, where $\lambda > 0$ if $\mathrm{rank}(X) < p$ and $\mathcal{H}_\lambda u \neq 0$ .
Let $(\zeta_j, \psi_j), j=1, \dots, p,$ denote the generalized singular value pairs of $(X, L)$ and $U \in \mathbb{R}^{n \times p}$ the corresponding matrix of left generalized singular vectors of $X$.
Further, define $\gamma_j:= \frac{\zeta_j^2}{\psi_j^2} \in \mathbb{R}_0^+ \cup \{ \infty \}, j=1, \dots, p,$ with $\gamma_1 \geq \gamma_2 \geq \dots \geq \gamma_p$, $\tilde{\mathcal{J}} := \{j \in \{1, \dots, p\}: \psi_j = 0\}$ and $\tilde{u} := U^\top u \in \mathbb{R}^p$.
Then the weakness $\mathcal{W}$ of the update satisfies:

\begin{enumerate}[label=(\roman*)]
\item If $\gamma_j = \gamma \in \mathbb{R}^+$ for all $j=1, \dots, p$, then 
\begin{align*}
\frac{\partial}{\partial \lambda} \mathcal{W}(\kappa\nu^*\mathcal{H}_\lambda) = 0.
\end{align*}

\item If $\gamma_1 > \gamma_r$, $r := \mathrm{rank}(X)$, and $\kappa<1$, then
\begin{align*}
\frac{\partial}{\partial \lambda} \lim_{\frac{\tilde{u}^2_1}{\sum_{j=1}^p \tilde{u}^2_j} \to 1} \mathcal{W}(\kappa\nu^*\mathcal{H}_\lambda) > 0.
\end{align*}
If $\gamma_1 > \gamma_p$, $\mathrm{rank}(X)=p$ and $\kappa \frac{\gamma_1}{\gamma_p} \leq 1$, then 
\begin{align*}
\frac{\partial}{\partial \lambda} \lim_{\frac{\tilde{u}^2_p}{\sum_{j=1}^p \tilde{u}^2_j} \to 1} \mathcal{W}(\kappa\nu^*\mathcal{H}_\lambda) < 0.
\end{align*}

\item If $K$ is positive definite and $\kappa \frac{\gamma_1}{\gamma_p} < 2$, then 
$\lim_{\lambda \to \infty} \mathcal{W}(\kappa\nu^*\mathcal{H}_\lambda) < 1$.

\item If $K$ is singular and $\sum_{j \in \tilde{\mathcal{J}}} \tilde{u}_j^2 > 0$, then
$\lim_{\lambda \to \infty} \mathcal{W}(\kappa \nu^*\mathcal{H}_\lambda) = 1 - \frac{\vert\tilde{\mathcal{J}}\vert}{n} \, \kappa (2 - \kappa) < 1$.
\end{enumerate}
\end{restatable}

\noindent
The proof is given in \Cref{daub:appdx_proof_theorem_weakness_update_opt_sl}.
Comparing these results with the ones for fixed step lengths in \Cref{daub:theorem_weakness_update_fixed_sl} reveals clear differences between the step length approaches.
While for fixed step lengths the weakness of an update increases monotonically in $\lambda$, for shrunk optimal step lengths no general monotonicity properties hold.
If all negative gradient mass is on the left generalized singular vector $u_1$ of $X$ corresponding to the largest generalized eigenvalue $\gamma_1$, the weakness of an update increases monotonically in $\lambda$ as in the fixed step length approach.
If, in contrast, all negative gradient mass is on the direction of the smallest generalized eigenvalue $\gamma_p$ and the eigenvalue spread is moderate, the weakness of an update monotonically decreases in $\lambda$.
In case of equal generalized eigenvalues, the weakness of the update does not depend on $\lambda$. 
This independence arises because the positive effect of $\lambda$ on the optimal step length and the negative effect of $\lambda$ on the magnitude of $\mathcal{H}_\lambda$ (reflected in the size of its eigenvalues) cancel out, so that the hat matrix of the update does not depend on $\lambda$:
\begin{align}
\kappa \nu^* \mathcal{H}_\lambda = \kappa U U^\top \label{daub:eq_H_U_opt_equal_GSV}
\end{align}
For equal generalized eigenvalues, the hat matrix of the update is thus equal to the hat matrix of a boosting update with a fixed step length of $\kappa$ and an unpenalized OLS base-learner with design matrix $U$.
For the derivation of \cref{daub:eq_H_U_opt_equal_GSV}, see the proof of \Cref{daub:theorem_weakness_update_opt_sl} \textit{(i)} in \Cref{daub:appdx_proof_theorem_weakness_update_opt_sl}.

Similarly, fixed and shrunk optimal step lengths differ with respect to the limiting behavior of $\mathcal{W}\left(\nu \mathcal{H}_\lambda\right)$.
If the generalized eigenvalue spread is moderate, the weakness of updates obtained with shrunk optimal step lengths does not converge to one for large $\lambda$ values, i.e., the updates still have a non-zero contribution to the current model, which is not the case when using fixed step lengths.
Only if $K$ is singular and there is negative gradient mass on the unpenalized spectral directions of $\mathcal{H}_\lambda$ does the weakness of an update converge to the same value in both step length approaches.
Based on the same argument as for the limiting behavior of the optimal step length, the convergence can be very slow and not observable in practice.

From the hat matrix of the update in \cref{daub:eq_H_U_opt_equal_GSV} follows that for equal generalized eigenvalues the hat matrix $\mathcal{B}_m$ of the overall model with a single PLS base-learner in iteration $m$ is, disregarding the offset,
\begin{align}
\mathcal{B}_m = I - (I - \kappa U U^\top)^m,
\label{daub:eq_Bm_opt}
\end{align}
and hence $\mathcal{B}_m$ is also independent of $\lambda$.
A similar result holds for large $\lambda$ values.
With respect to the model hat matrix and the stopping iteration, the following behavior results:
\begin{restatable}{remark}{MstopNuoptLambda}\label{daub:remark_mstop_lambda_opt}
Consider an $L_2$ boosting algorithm with shrunk optimal step lengths $\kappa \nu^{*[m]} \in \mathbb{R}^+$ and a single PLS base-learner with hat matrix $\mathcal{H}_\lambda\in \mathbb{R}^{n\times n}$, generalized singular value pairs $(\zeta_j, \psi_j), j=1, \dots, p$, and $\gamma_j:= \frac{\zeta_j^2}{\psi_j^2} \in \mathbb{R}_0^+ \cup \{ \infty \}, j=1, \dots, p$.
Let $\mathcal{B}_m(\lambda) := I - \prod_{l=1}^m \big(I -\kappa \nu^{*[l]} \mathcal{H}_\lambda\big)\in \mathbb{R}^{n\times n}$ denote the model hat matrix in iteration $m \in \mathbb{N}$, disregarding the offset, if the base-learner has the penalty parameter $\lambda \in \mathbb{R}^+_0$.
Further, let $u^{[m]} \in \mathbb{R}^n$ denote the negative gradient vector in iteration $m$, where we assume $\mathcal{H}_\lambda u^{[m]} \neq 0$ for all $m$.

\begin{enumerate}[label=(\roman*)]
\item If $\gamma_j = \gamma \in \mathbb{R}^+$ for all $j=1, \dots, p$, 
then the model hat matrix $\mathcal{B}_m(\lambda)$ in iteration $m$ does not depend on the penalty parameter $\lambda$ (see \cref{daub:eq_Bm_opt}).
If the stopping iteration is determined by a stopping criterion that depends on the iteration only through the current model, the stopping iteration is therefore independent of $\lambda$.

\item If $K$ is positive definite, then the hat matrix of the boosting update in any iteration $m \in \mathbb{N}$ satisfies
\begin{align*}
\lim_{\lambda \to \infty} \kappa \nu^{*[m]} \mathcal{H}_\lambda = \kappa 
\frac{{u^{[m]}}^\top U \mathrm{diag}\left(\left(\gamma_j\right)_j\right) U^\top  u^{[m]}}
{{u^{[m]}}^\top U \mathrm{diag}\left(\left(\gamma_j^2\right)_j\right) U^\top  u^{[m]}}  
U \mathrm{diag}\left(\left(\gamma_j\right)_j\right) U^\top \neq 0.
\end{align*}
For large $\lambda$ values and a fixed $m \in \mathbb{N}$, $\mathcal{B}_m(\lambda)$ is therefore non-zero and approximately independent of $\lambda$.

\noindent If the stopping iteration is determined by a suitable stopping criterion that depends on the iteration only through the current model, the stopping iteration is approximately independent of $\lambda$ for large $\lambda$ values.
\end{enumerate}
\end{restatable}

\noindent Details on the derivation can be found in \Cref{daub:appdx_proof_remark_mstop_lambda_opt}. 
These results differ from those for fixed step lengths (see \Cref{daub:remark_mstop_lambda_fixed}), where the stopping iteration increases approximately linearly in $\lambda$ for equal generalized eigenvalues and tends to infinity as $\lambda$ grows large if $K$ is positive definite.
With shrunk optimal step lengths, the stronger penalization is instead compensated within each update by a larger optimal step length rather than by a larger number of iterations.

The independence of the model hat matrix from $\lambda$ (see \cref{daub:eq_Bm_opt}) implies that, for equal generalized eigenvalues, the effect estimates obtained with shrunk optimal step lengths are independent of $\lambda$. 
For $\lambda = 0$, the optimal step length equals one in all iterations, such that boosting with shrunk optimal step lengths coincides with boosting with fixed step lengths if $\bar{\nu} = \kappa$, and both approaches yield the same effect estimates.
For fixed step lengths, larger $\lambda$ values are compensated by a larger stopping iteration, resulting in approximately the same model hat matrix and thus approximately the same effect estimates for different $\lambda$ values (see \Cref{daub:remark_mstop_lambda_fixed}).
For equal generalized eigenvalues and the same stopping criterion, fixed and shrunk optimal step lengths therefore yield approximately the same effect estimates for all $\lambda$ values.

In summary, the relationship between $\lambda$ and the considered characteristics of a boosting algorithm with shrunk optimal step lengths depends on the properties of the base-learner, which are represented in the generalized singular values of $(X, L)$ and the corresponding left generalized singular vectors of $X$, in combination with the negative gradient. 
If all generalized singular values, or equivalently the generalized eigenvalues of $(X^\top X, K)$, are equal, boosting with shrunk optimal step lengths differs from boosting with fixed step lengths as the weakness of an update, the hat matrix of an update, the model hat matrix and the stopping iteration of the algorithm do not depend on $\lambda$.
These differences result from a positive linear relationship between the optimal step length and $\lambda$. 
In the general case of differing generalized eigenvalues, the behavior of these boosting properties depends on the spread of the generalized eigenvalues and on how the mass of the negative gradient is distributed across the directions of the left generalized singular vectors of $X$. 

\section{Illustration}
\label{daub:section_illustration}

In this section, we compare the theoretical results derived above with empirical findings obtained by applying a boosting algorithm to simulated and real-world data.
Our aim is to provide an overall picture of how different base-learners behave with respect to the properties of interest, using the simulation settings and the real-world data application as complementary scenarios.
For a selection of base-learner types and covariate specifications,
we investigate whether the following properties hold:

\begin{enumerate}[label=\roman*)]
\setlength\itemsep{-0.2em}
\item \textit{optimal step length $\nu^*$ vs. penalty parameter $\lambda$ [\Cref{daub:theorem_nu_opt_lambda_properties}]}: \\
positive linear relationship; $\nu^*$ inside cone-shaped corridor
\item \textit{weakness of the boosting update vs. penalty parameter $\lambda$ [\Cref{daub:theorem_weakness_update_fixed_sl}, \Cref{daub:theorem_weakness_update_opt_sl}]}: \\
increasing relationship in the fixed step length approach, converging to one as $\lambda$ grows large for a positive definite penalty matrix $K$ and to a value smaller than one for a singular $K$; \\
monotonically increasing, decreasing or constant value in the shrunk optimal step length approach depending on the base-learner and convergence to a value smaller than one
\item \textit{stopping iteration $m_\text{stop}$ vs. penalty parameter $\lambda$ [\Cref{daub:remark_mstop_lambda_fixed}, \Cref{daub:remark_mstop_lambda_opt}]}: \\
positive linear relationship in the fixed step length approach and approximately constant value in the shrunk optimal step length approach
\end{enumerate}

\noindent Additionally, we check whether the effect estimates at $m_\text{stop}$ approximately coincide for fixed and shrunk optimal step lengths.
For model estimation, we apply $L_2$ boosting with fixed step lengths of $\bar{\nu} = 0.01$ and shrunk optimal step lengths with a shrinkage factor of $\kappa = 0.01$;
the two step length approaches thus coincide for $\lambda = 0$.
The stopping iteration is determined via a robust 10-fold cross-validation that selects the earliest iteration within a 0.1\% range of the minimum.
Using a robust criterion improves the stability of the obtained stopping iteration when the cross-validated risk is flat near its minimum.

\begin{table}[!b]
\centering
\caption{Generalized eigenvalues of $(X^\top X, K)$ ordered by size (rows) in the simulation setting with a linear effect of a Gaussian covariate with varying standard deviation (columns).}
\label{daub:table_simu_norm_eigenvals}
\begin{tabular}{lrrrr}
\toprule
  & $\sigma_x=0.6$ & $\sigma_x=1$ & $\sigma_x=1.5$ & $\sigma_x=5$\\
\midrule
$\gamma_1$ & 1,000 & 1,023 & 2,178 & 25,807\\
$\gamma_2$ & 351 & 990 & 1,000 & 997\\
\bottomrule
\end{tabular}
\end{table}

\subsection{Simulated Data}

We first generate $n = 1,000$ realizations $y_i$ from 
\begin{align}
Y_i \overset{\text{indep.}}{\sim} \mathcal{N}(\mu(x_i), 1) \text{ with } \mu(x_i) = \beta x_i, \, i = 1, \dots, n,
\label{eq:simu_norm_setting}
\end{align}
where $x_i$ is drawn independently from $\mathcal{N}(0, \sigma_x^2)$ with $\sigma_x \in \{0.6, 1, 1.5, 5\}$ and $\beta = 1.5$.
To model the effect of $X_i$ on $Y_i$, we use a PLS base-learner with intercept, a penalty matrix of $K=I$ and varying values of the penalty parameter $\lambda$.
The design matrix $X \in \mathbb{R}^{n \times 2}$ of the base-learner thus consists of a column of ones and the covariate vector $\boldsymbol{x} = (x_i)_i$.
This setting of a linear effect and a Gaussian covariate with varying standard deviation is chosen to investigate specific constellations of generalized eigenvalues of $(X^\top X, K)$, or equivalently of generalized singular values of $(X, L), K = L^\top L,$ as they are governed by the scale of $\boldsymbol{x}$.
The generalized eigenvalues $\gamma_1$ and $\gamma_2$ in this setting are reported in \Cref{daub:table_simu_norm_eigenvals}.
Because $K=I$ holds, they coincide with the ordinary eigenvalues of $X^\top X$ here and we are in the case of a positive definite $K$.

\begin{figure}[!tb]
    \centering
    \includegraphics[width=\textwidth]{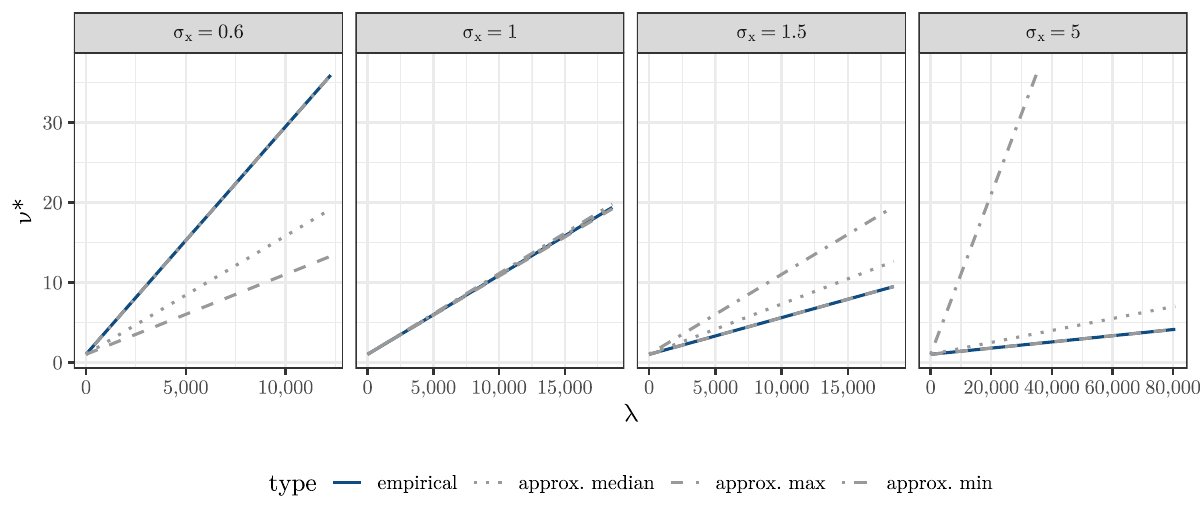}
    \caption{Optimal step lengths averaged over the first five iterations of a boosting run  (blue solid line) with varying penalty parameter $\lambda$ in the simulation setting with a linear effect of a Gaussian covariate with varying standard deviation (columns). The gray dashed, dotted and dashed-dotted lines represent the approximate optimal step lengths as specified in \cref{daub:eq_opt_sl-lambda_approx,daub:eq_opt_sl-lambda_approx_minmax} with $\gamma$ or $\gamma_k$ defined as the maximal, median and minimal generalized eigenvalue, respectively.}
    \label{daub:fig_simu_norm_sl_start}
\end{figure}
\begin{figure}[!b]
    \centering
    \includegraphics[width=\textwidth]{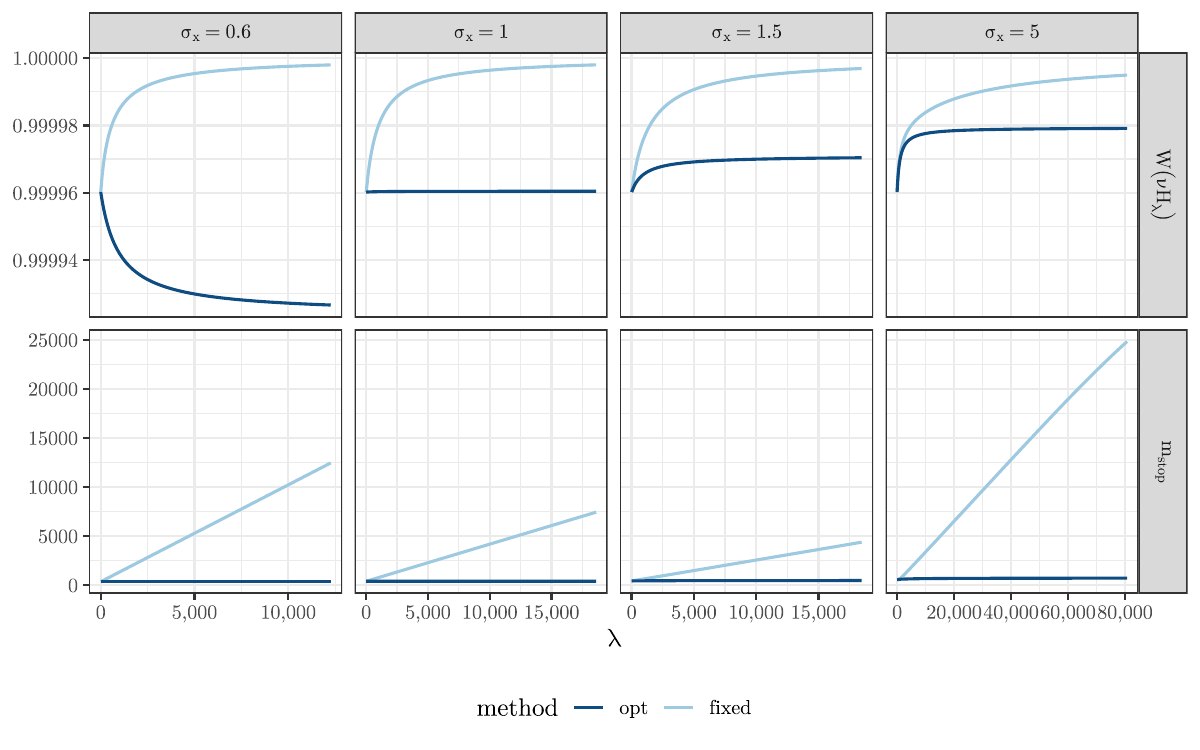}
    \caption{Weakness of the updates (as specified in \Cref{daub:def_weakness_update}) averaged over the first five boosting iterations (top row) and stopping iterations obtained via robust 10-fold cross-validation (bottom row) of boosting runs with varying penalty parameter $\lambda$ for different step length methods (colors) in the simulation setting with a linear effect of a Gaussian covariate with varying standard deviation (columns).}
    \label{daub:fig_simu_norm_weakness_start_mstop}
\end{figure}

\Cref{daub:fig_simu_norm_sl_start} displays the optimal step length depending on the penalty parameter $\lambda$ and shows a positive linear relationship between the two quantities for all generalized eigenvalue constellations.
The cone-shaped corridors from \Cref{daub:theorem_nu_opt_lambda_properties} \textit{(i)}, however, differ clearly in width and with respect to the location of the empirical optimal step length within them.
For approximately equal generalized eigenvalues ($\sigma_x = 1$),
the optimal step length approximations based on the smallest, median and largest generalized eigenvalue are very close to each other and all match the empirical step length well.
If one generalized eigenvalue is comparatively small ($\sigma_x = 0.6$), the corridor is wider and
the empirical optimal step length is represented best by the approximation based on the smaller eigenvalue, 
which equals the upper boundary of the corridor.
This can be attributed to almost all negative gradient mass being on the spectral direction corresponding to this eigenvalue (see \Cref{daub:appx_simus_gaussian}, \Cref{daub:fig_simu_norm_u2share_at_start_opt}).
If one eigenvalue is comparatively large ($\sigma_x > 1$), the approximation based on the larger generalized eigenvalue is closest; it represents the lower boundary of the corridor and again corresponds to the spectral direction with almost all negative gradient mass.
Due to the large eigenvalue spread, the corridor of possible optimal step length values is widest in the setting with $\sigma_x=5$.
These results are consistent with \Cref{daub:theorem_nu_opt_lambda_properties} \textit{(i) -- (iv)} for this setting with a positive definite $K$ and thus validate property i).

With respect to the relationship between the weakness of an update and the penalty parameter $\lambda$, the monotonicity properties vary across standard deviation configurations for the shrunk optimal step length approach (see \Cref{daub:fig_simu_norm_weakness_start_mstop}, top row).
If the generalized eigenvalues are approximately equal ($\sigma_x = 1$), the weakness of the updates is approximately constant across the $\lambda$ values.
It increases in $\lambda$ for $\sigma_x > 1$, where the spectral direction of the larger eigenvalue carries most of the negative gradient mass, and decreases for $\sigma_x = 0.6$, where most negative gradient mass lies on the spectral direction of the smaller eigenvalue.
This is in contrast to the fixed step length approach, in which the weakness of an update increases in $\lambda$ for all standard deviation configurations.
Moreover, the weakness of an update converges to one for fixed step lengths as $\lambda$ grows large and to a value strictly smaller than one when shrunk optimal step lengths are used.
For this setting with a positive definite $K$, these results are consistent with \Cref{daub:theorem_weakness_update_fixed_sl} \textit{(i) -- (ii)} and \Cref{daub:theorem_weakness_update_opt_sl} \textit{(i) -- (iii)} and validate property ii).

The bottom row of \Cref{daub:fig_simu_norm_weakness_start_mstop} shows the stopping iterations obtained via robust cross-validation and confirms \Cref{daub:remark_mstop_lambda_fixed,daub:remark_mstop_lambda_opt}:
for fixed step lengths, $m_\text{stop}$ increases linearly in $\lambda$, whereas it remains approximately constant when shrunk optimal step lengths are used.
In the cases with a comparatively large generalized eigenvalue ($\sigma_x>1$), 
the shrunk optimal step length approach exhibits a slight increase in $m_\text{stop}$ with growing $\lambda$ (see \Cref{daub:appx_simus_gaussian}, \Cref{daub:fig_simu_norm_mstop_opt}), which is minor compared to the increase observed for fixed step lengths and flattens for large $\lambda$ values, in line with \Cref{daub:remark_mstop_lambda_opt} \textit{(ii)}.
Property iii) is thus validated for this setting.
For all standard deviation configurations, the coefficient estimates at the stopping iteration obtained with fixed and shrunk optimal step lengths are very similar; a small difference is visible only for $\sigma_x = 0.6$ (see \Cref{daub:appx_simus_gaussian}, \Cref{daub:fig_simu_norm_beta_mstop}).
Across $\lambda$ values, the coefficient estimates of both approaches are approximately constant for approximately equal generalized eigenvalues ($\sigma_x = 1$), which is in line with \Cref{daub:remark_mstop_lambda_fixed} \textit{(i)} and \Cref{daub:remark_mstop_lambda_opt} \textit{(i)}.
For $\sigma_x > 1$, the estimates for small $\lambda$ values differ slightly from those for moderate to large $\lambda$ values; these differences are somewhat more pronounced for a larger generalized eigenvalue spread.

\begin{table}[!t]
\centering
\caption{Overview of the different simulation settings with respect to the base-learner specification, the covariate distribution and the true effect.}
\label{daub:table_simu_bl_spec}
\begin{tabular}{llll}
\toprule
name & base-learner specification & covariate & true effect \\
\midrule
\makecell[l]{linear \\ Gaussian} & \makecell[l]{\textbf{ridge PLS base-learner}\\ with intercept} & \makecell[l]{$X_i \sim \mathcal{N}(0, \sigma_x^2)$\\ $\sigma_x \in \{0.6, 1, 1.5, 5\}$} & $\mu(x_i) = 1.5 x_i$ \\[1em]
binary & \makecell[l]{\textbf{ridge PLS base-learner}\\ with intercept} & 
$X_i \sim \mathcal{B}(1, 0.5)$ & 
$\mu(x_i) = 3 x_i$ \\[1em] 
categorical & \makecell[l]{\textbf{ridge PLS base-learner}\\ with intercept} & 
$X_i \sim \mathcal{U}_{\{1, \dots, 5\}}$ & 
\makecell[l]{$\mu(x_i) = \beta_{x_i}$ \\ $\beta^\top = (-2, -1.5, 0, 1.5, 2)$} \\[1em]
smooth & \makecell[l]{\textbf{B-spline base-learner}\\ of degree 3, uncentered, with\\ second-order difference pen- \\
alty and equidistant knots} & 
$X_i \sim \mathcal{U}(-1, 1)$ &
\makecell[l]{$\mu(x_i)$ \\ \hspace*{1.2em} $= 8 \sin(\frac{\pi}{2} + x_i) - 6.5$} \\[1.5em]
spatial & \makecell[l]{\textbf{MRF base-learner}\\ uncentered, with regions $\mathcal{S}_k,$\\ $k = 1, \dots, 57$, from Zambia} & 
$X_i \sim \mathcal{U}_{\{1, \dots, 57\}}$ & 
\makecell[l]{$\mu(x_i) = \beta_{x_i}$, $\beta$ computed  \\ based on
$f(s_1, s_2) =$ \\ $\frac{1}{4}\left(\sin(2 \pi s_1) + \cos(2 \pi s_2)\right)$} \\[1em]
\bottomrule
\end{tabular}
\end{table}

Besides the Gaussian covariate modeled linearly, we consider a binary, categorical, smooth and spatial setting (see \Cref{daub:table_simu_bl_spec}), which use a ridge PLS base-learner for the binary and dummy-coded categorical covariate,
a P-spline base-learner and a Markov random field (MRF) base-learner.
Apart from the true effect $\mu(x_i)$ and the mechanism generating the covariate realizations $x_i, i = 1, \dots, n$, the response is specified  as in \cref{eq:simu_norm_setting}.
In the spatial setting, the region-specific effects $\beta_k$ are obtained by averaging the continuous effect $f$ over each region $\mathcal{S}_k$ and centering the resulting values across regions.
\begin{figure}[!tb]
    \centering
    \includegraphics[width=\textwidth]{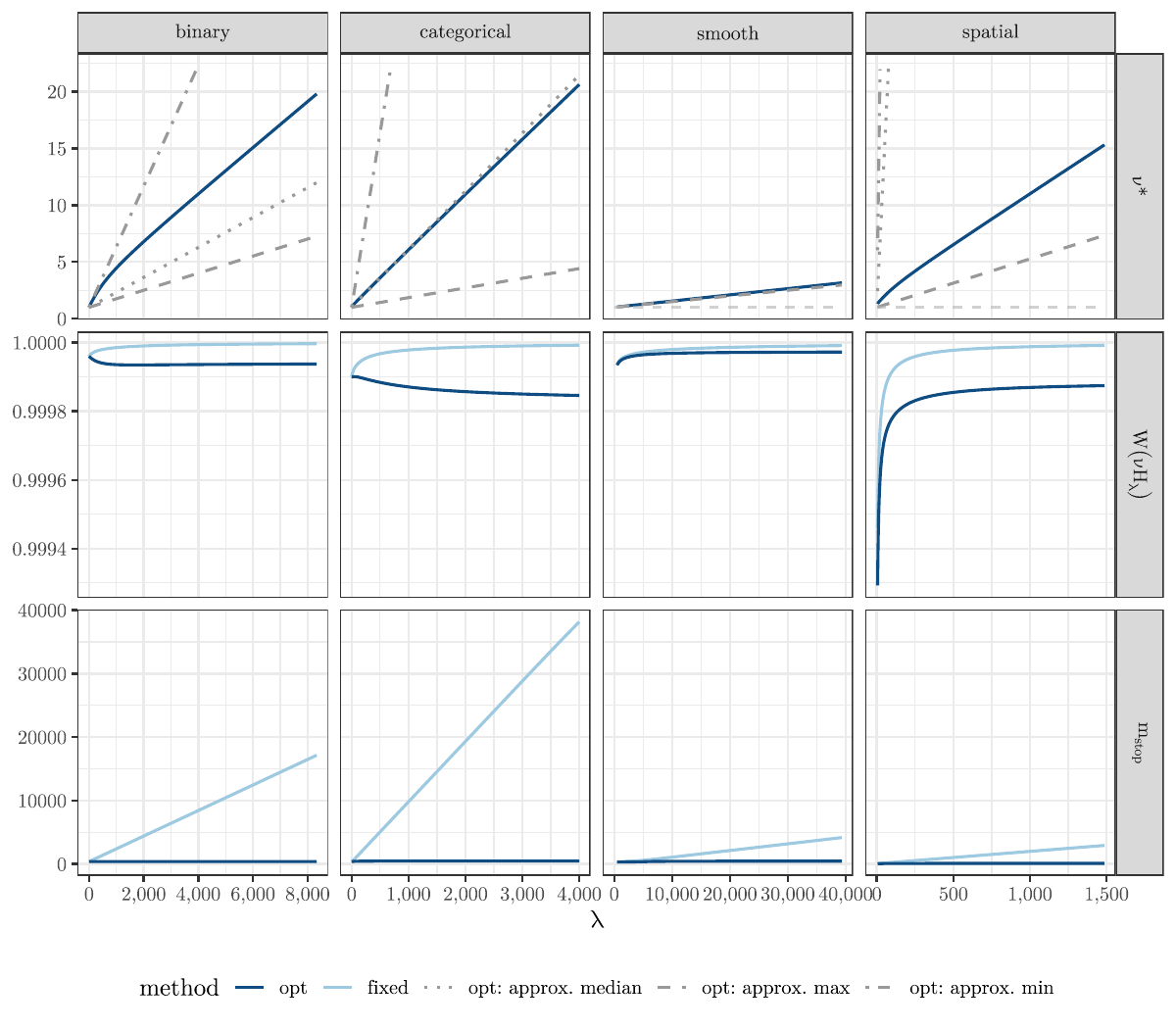}
    \caption{Optimal step lengths (top row) and weakness of the updates (middle row; as specified in \Cref{daub:def_weakness_update}) averaged over the first five iterations of a boosting run with varying penalty parameter $\lambda$ for different step length methods (colors) and different simulation settings (columns). The stopping iterations obtained via robust 10-fold cross-validation are displayed in the bottom row. The gray dashed, dotted and dashed-dotted lines represent the approximate optimal step lengths as specified in \cref{daub:eq_opt_sl-lambda_approx,daub:eq_opt_sl-lambda_approx_minmax} with $\gamma$ or $\gamma_k$ defined as the maximal (finite), median and minimal generalized eigenvalue, respectively.
In the smooth setting, the approximations based on the median and minimal eigenvalue are outside the frame of the plot.}
    \label{daub:fig_simu_variousbl_weakness_sl_start_mstop}
\end{figure}
\Cref{daub:fig_simu_variousbl_weakness_sl_start_mstop} shows that these base-learners have similar properties to those in the previous setting with a Gaussian covariate modeled linearly.
The optimal step length again increases linearly in $\lambda$, with a slight non-linearity for small $\lambda$ values in the binary and spatial settings.
The non-linearity arises because the negative gradient mass is not concentrated on a single spectral direction of $\mathcal{H}_\lambda$ here and the generalized eigenvalues do not coincide.
The shape of the relationship between the weakness of an update and $\lambda$ varies across settings when shrunk optimal step lengths are used and the weakness does not converge to one, whereas for fixed step lengths it increases monotonically from below to approximately one.
Whether for fixed step lengths and base-learners with a singular $K$ the weakness converges to a value smaller than one cannot be verified empirically here, since the alternative value is so close to one that it cannot be told apart from one given the limits in the numerical accuracy of the eigenvalue computation.
Finally, the stopping iteration grows linearly in $\lambda$ for fixed step lengths, 
whereas it increases only slightly for shrunk optimal step lengths, again flattening for large $\lambda$ values (see \Cref{daub:appx_simus_otherbl}, \Cref{daub:fig_simu_variousbl_mstop_opt}).
Apart from the limiting behavior for a singular $K$, which could not be assessed, properties i) -- iii) are thus validated for these specifications as well.
As in the setting with a Gaussian covariate, the two step length approaches result in very similar effect estimates (see \Cref{daub:appx_simus_otherbl}, \Cref{daub:fig_simu_variousbl_beta_mstop,daub:fig_simu_variousbl_fpartial,daub:fig_simu_variousbl_spatial_effect}).
Across $\lambda$ values, the effect estimates of both approaches differ only slightly; the only exception is the spatial effect, whose estimates are notably smoother for larger $\lambda$ values.

\begin{table}[!t]
\centering
\caption{Maximal, median and minimal (rows) finite generalized eigenvalues of $(X^\top X, K)$ in different simulation settings (columns).
The median eigenvalue is only included if the base-learner has more than two eigenvalues.}
\label{daub:table_simu_variousbl_eigenvals}
\begin{tabular}{lrrrr}
\toprule
  & binary & categorical & smooth & spatial\\
\midrule
$\max_j(\gamma_j)$ & 1,330 & 1,170 & 20,000 & 235\\
$\mathrm{median}_j(\gamma_j)$ & -- & 196 & 3.82 & 3.88\\
$\min_j(\gamma_j)$ & 188 & 32.6 & 0.147 & 1.02\\
\bottomrule
\end{tabular}
\end{table}

These findings can again be related to the generalized eigenvalue constellations (see \Cref{daub:table_simu_variousbl_eigenvals} and \Cref{daub:appx_simus_otherbl}, \Cref{daub:fig_simu_variousbl_eigenvals}) and the distribution of negative gradient mass across the corresponding spectral directions (see \Cref{daub:fig_simu_variousbl_u2share_at_start_opt,daub:fig_simu_variousbl_u2share_selcted_runs_opt} in \Cref{daub:appx_simus_otherbl}).
The binary setting resembles the setting of a linearly modeled Gaussian covariate with $\sigma_x = 0.6$ in terms of the eigenvalue constellation.
This is in accordance with the scaling of the covariates, since in the binary case the standard deviation of $\boldsymbol{x}$ is smaller than one.
As not all negative gradient mass is on the spectral direction of the smaller eigenvalue, 
the empirical step length does not equal the upper boundary of the corridor, while the weakness still decreases in $\lambda$.
The categorical setting lies between the settings of a linearly modeled Gaussian covariate with $\sigma_x = 0.6$ and $\sigma_x = 1$ with respect to the optimal step length and the weakness of an update.
This is because three of the five generalized eigenvalues are of similar size but are considerably smaller than the largest one, and the corresponding spectral directions carry only part of the negative gradient mass.
The smooth and the spatial settings, by contrast, come close to the setting of a linearly modeled Gaussian covariate with $\sigma_x = 5$, as in both settings the largest generalized eigenvalues clearly exceed the remaining ones and the corresponding spectral directions carry a large share of the negative gradient mass.

Notably, in the settings beyond a linearly modeled Gaussian covariate the distribution of negative gradient mass changes over the course of a boosting run for $\lambda>0$, tending toward directions corresponding to a lower signal-to-penalty ratio, i.e., smaller generalized eigenvalues. 
Along with that, the optimal step lengths increase over the iterations, most markedly for the smooth and the spatial base-learners, while the weakness of an update decreases correspondingly (see \Cref{daub:appx_simus_otherbl}, \Cref{daub:fig_simu_variousbl_sl_weakness_selcted_runs}).
This differs from the settings with a linearly modeled Gaussian covariate, where all three quantities are constant over a boosting run except for $\sigma_x = 5$ (see \Cref{daub:appx_simus_gaussian}, \Cref{daub:fig_simu_norm_sl_weakness_selcted_runs,daub:fig_simu_norm_u2share_selcted_runs_opt}).

\subsection{Zambia Malnutrition Data}
\label{daub:section_illustrations_data}

In the following, we consider a real-world data set that has been used to model the malnutrition of children in Zambia \citep{Kandala2001, Greven2010, Umlauf2015}.
The data set contains 4,421 observations on different characteristics of Zambian children and their mothers, including the so-called Z-score of the child (\textit{zscore}), the mother's age (\textit{m\_age}), her education level (\textit{m\_education}), the child's age (\textit{c\_age}), its gender (\textit{c\_gender}) and their region of residence (\textit{region}).
The Z-score is defined as the child's body height standardized by the median height and standard deviation of children from the same age group in the reference population of American children.
It serves as the response variable in the following. 
A short description of the data set including summary statistics is given in \Cref{daub:appx_data_info}, \Cref{daub:table_data_info}, and the empirical distributions of the variables are displayed in \Cref{daub:appx_data_info}, \Cref{daub:fig_data_empirical_distr}.
We consider the following covariates and base-learner specifications for our analysis:
\begin{itemize}
\setlength\itemsep{-0.2em}
\item \textit{m\_age} (continuous):\\ 
ridge PLS base-learner with intercept
\item \textit{c\_gender} (binary):\\ 
ridge PLS base-learner with intercept
\item \textit{c\_age} (continuous):\\ 
uncentered B-spline base-learner of degree 3 with second-order difference penalty and equidistant knots
\item \textit{m\_education} (categorical):\\ 
ridge PLS base-learner with intercept
\item \textit{region} (categorical):\\ 
uncentered MRF base-learner with first-order neighborhood structure
\end{itemize}
In addition to validating properties i) -- iii) on real-world data and for further covariate settings, our aim in this section is to link characteristics of the data to the behavior of the boosting algorithm for varying values of the penalty parameter $\lambda$ via the generalized eigenvalues of the base-learners.

\begin{figure}[!htb]
    \centering
    \includegraphics[width=\textwidth]{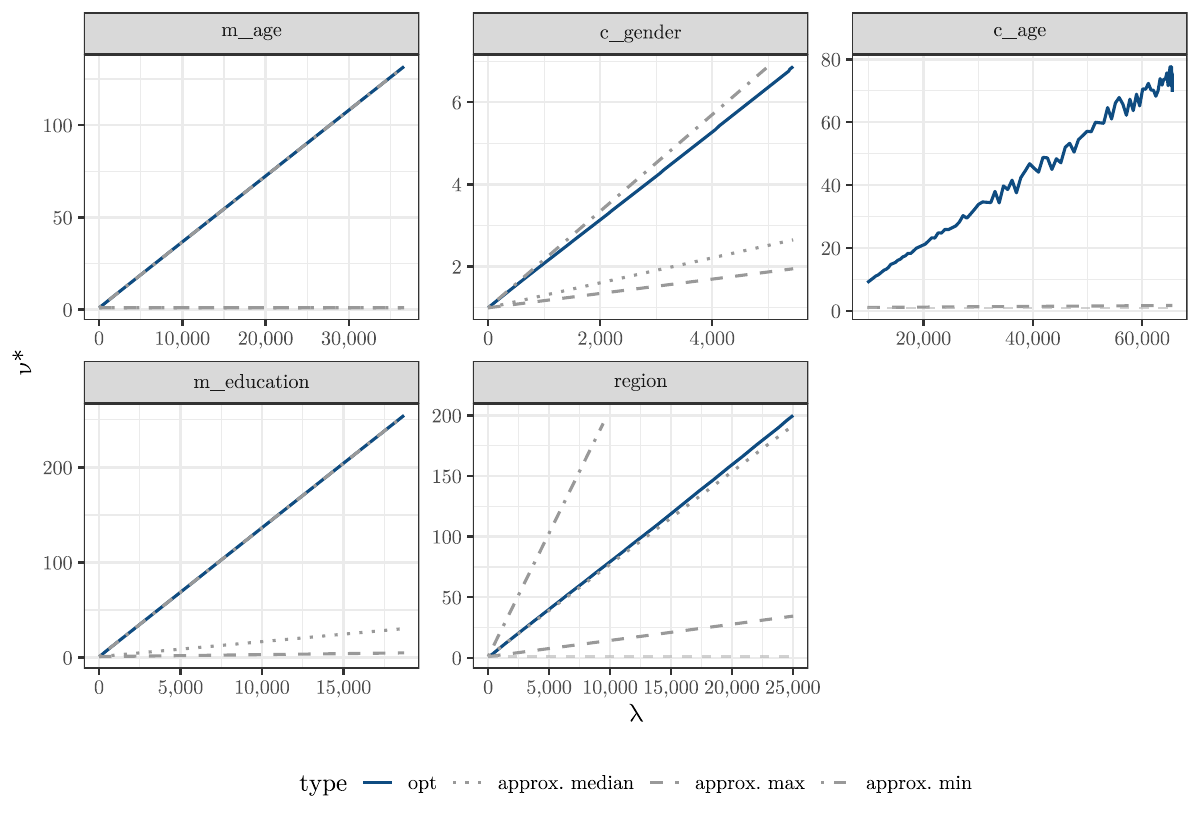}
    \caption{Optimal step lengths at $m_\text{stop}$ (blue solid line)  of a boosting run fitting the Zambia malnutrition data with varying penalty parameter $\lambda$ for different covariate effects (facets). The gray dashed, dotted, and dashed-dotted lines represent the approximate optimal step lengths as specified in \cref{daub:eq_opt_sl-lambda_approx,daub:eq_opt_sl-lambda_approx_minmax} with $\gamma$ or $\gamma_k$ defined as the maximal (finite), median and minimal generalized eigenvalue, respectively.
For c\_age, the approximations based on the median and minimal eigenvalue are outside the frame of the plot.}
    \label{daub:fig_data_sl_at_mstop}
\end{figure}

\begin{figure}[!htb]
    \centering
    \includegraphics[width=\textwidth]{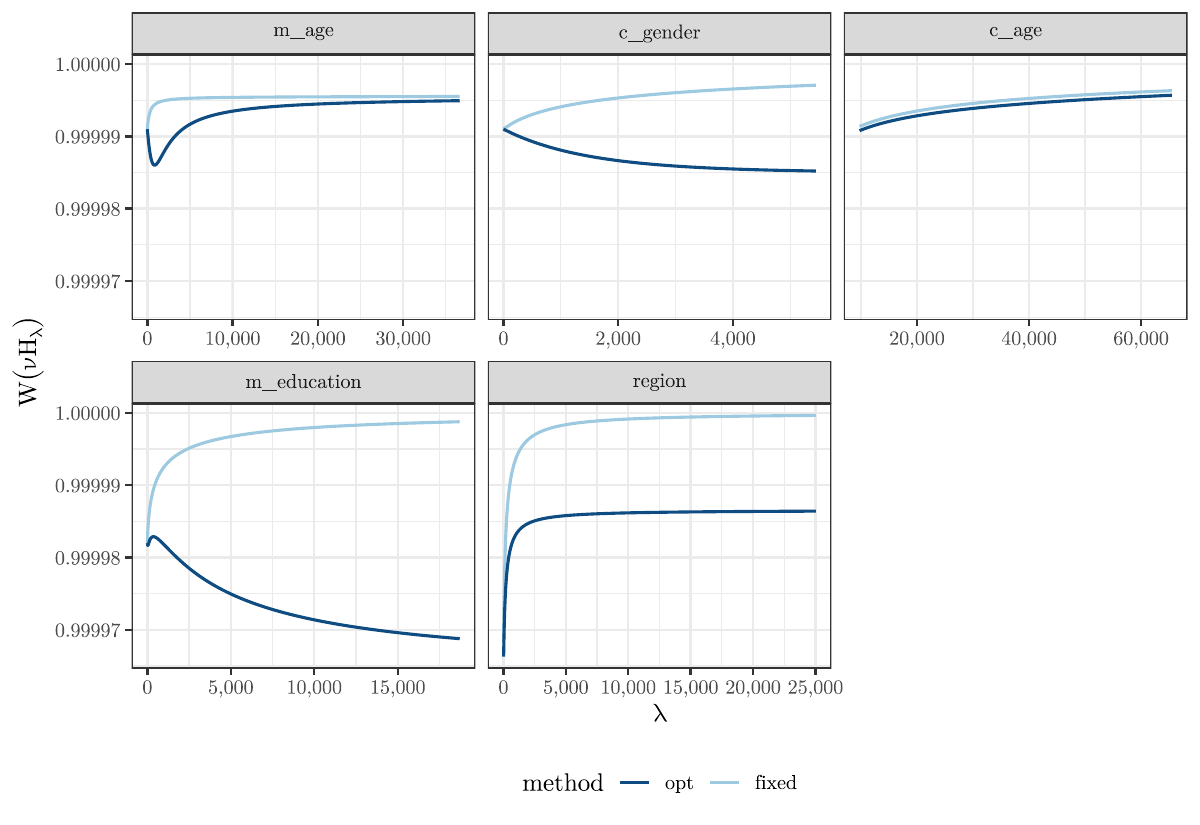}
    \caption{Weakness of the updates (as specified in \Cref{daub:def_weakness_update}) averaged over the first five iterations of a boosting run fitting the Zambia malnutrition data with varying penalty parameter $\lambda$ for different step length methods (colors) and different covariate effects (facets).}
    \label{daub:fig_data_weakness_start}
\end{figure}

Regarding the optimal step length, a linear relationship with $\lambda$ can be observed for most of the boosting run (see \Cref{daub:fig_data_sl_at_mstop}); for larger $\lambda$ values, the stopping iteration for \textit{c\_age} is less stable, which induces slight fluctuations around the linear relationship.
In the first iterations of the boosting algorithm, the slope of the optimal step length decreases slightly for \textit{c\_gender} and \textit{c\_age} as $\lambda$ grows, while for \textit{m\_age} the relationship is non-monotonic (see \Cref{daub:appx_data_orig}, \Cref{daub:fig_data_sl_start}).
These non-linearities can be attributed to the large spread of generalized eigenvalues in combination with the negative gradient mass not being concentrated on a single spectral direction of $\mathcal{H}_\lambda$ (see \Cref{daub:appx_data_orig}, \Cref{daub:fig_data_u2share_at_start_opt}).
The weakness of an update and the stopping iteration behave much as in the simulations: the shape of the relationship between the weakness of an update and $\lambda$ again differs across base-learners, with non-monotonicities appearing for \textit{m\_age} and \textit{m\_education} in the shrunk optimal step length approach, and the postulated behavior of $m_\text{stop}$ is less clean for \textit{c\_age} (see \Cref{daub:fig_data_weakness_start} and \Cref{daub:appx_data_orig}, \Cref{daub:fig_data_mstop}).
Properties i) -- iii) are thus validated for this real-world data set, with the exception that the relationship between the optimal step length and $\lambda$ can be non-linear in the first iterations of the boosting algorithm when generalized eigenvalues are spread widely and the negative gradient mass is not concentrated on a single spectral direction.
Additionally, the special limiting behavior of the optimal step length and the weakness for a singular $K$ was not observable here either.
The effect estimates at the stopping iteration are again very similar for both step length approaches (see \Cref{daub:appx_data_orig}, \Cref{daub:fig_data_beta_mstop,daub:fig_data_fpartial,daub:fig_data_spatial_effect}), and do not differ notably across $\lambda$ values.
A small difference occurs for the non-linear effect of \textit{c\_age}:
for larger $\lambda$ values, the estimate obtained with fixed step lengths is slightly smoother than the one obtained with shrunk optimal step lengths.
The latter is approximately the same for all $\lambda$ values and resembles the estimate obtained with fixed step lengths and a small penalty parameter, as the shrunk optimal step length partially compensates for the stronger penalization of the wigglier spectral directions of $\mathcal{H}_\lambda$ (see \Cref{daub:appx_data_orig}, \Cref{daub:fig_data_u2share_selcted_runs_opt,daub:fig_data_sl_selcted_runs}).

The generalized eigenvalues and therefore the observed properties of the boosting algorithm can be attributed to characteristics of the base-learners.
In particular, the extreme spread of the generalized eigenvalues of \textit{m\_age} is a consequence of the large scale of the covariate, which yields a design matrix with very different column scales that are, however, penalized equally.
For the remaining effects, the spread of the generalized eigenvalues depends on how the observations are distributed over the different categories (for binary, categorical and spatial) or across the domain (for the P-spline).
For the spatial effect, the distribution of the number of neighbors over the regions plays an additional role.
\begin{figure}[!t]
    \centering
    \includegraphics[width=\textwidth]{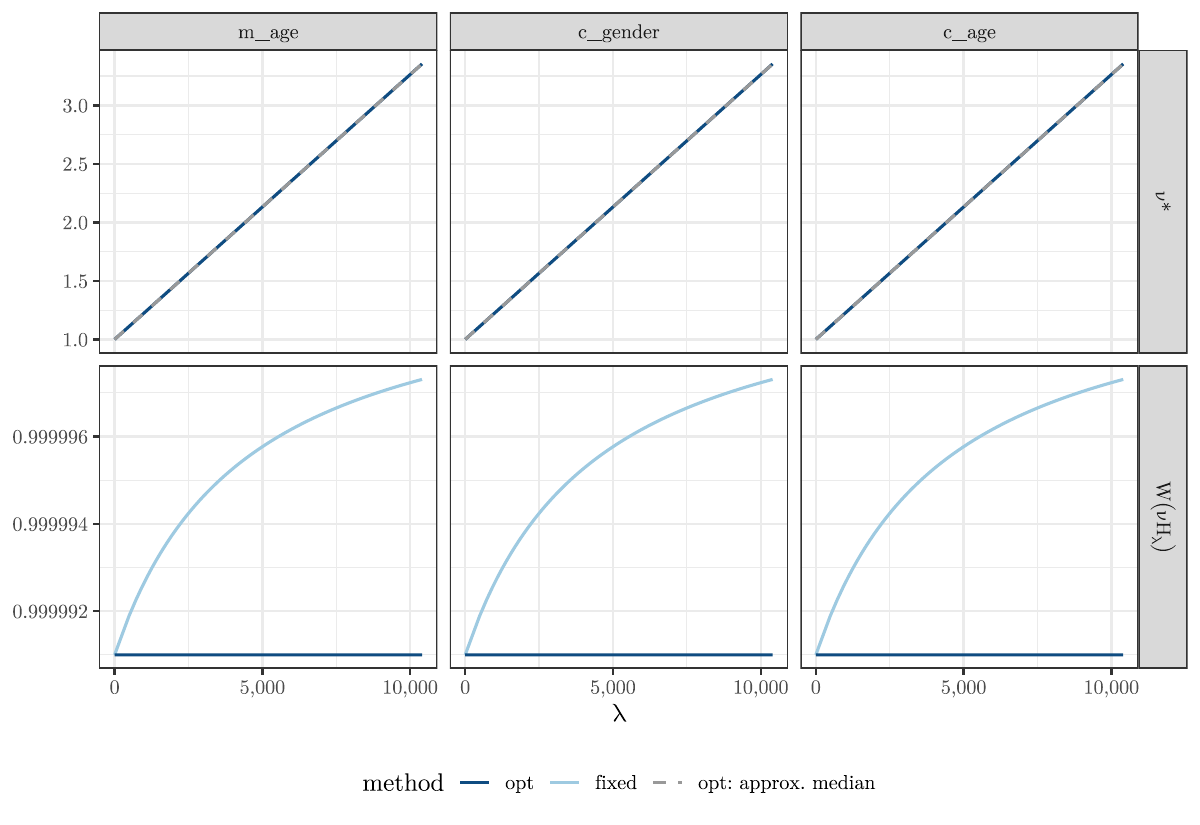}
    \caption{Optimal step length (top row) and weakness of the updates (bottom row; as specified in \Cref{daub:def_weakness_update}) averaged over the first five iterations of a boosting run fitting the standardized Zambia malnutrition data with varying penalty parameter $\lambda$ for different step length methods (colors) and covariates (columns). The gray dashed line represents the approximate optimal step length as specified in \cref{daub:eq_opt_sl-lambda_approx} with $\gamma$ defined as the median generalized eigenvalue.}
    \label{daub:fig_data_stand_sl_weakness_start}
\end{figure}

\begin{table}[!b]
\centering
\caption{Generalized eigenvalues of $(X^\top X, K)$ ordered by size (rows) for ridge PLS base-learners with intercept for standardized covariates (columns) from the Zambia malnutrition data.}
\label{daub:table_data_stand_eigenvals}
\begin{tabular}{lccc}
\toprule
  & \textit{m\_age} & \textit{c\_gender} & \textit{c\_age}\\
\midrule
$\gamma_1$ & 4,421 & 4,421 & 4,421\\
$\gamma_2$ & 4,420 & 4,420 & 4,420\\
\bottomrule
\end{tabular}
\end{table}
The characteristics of the generalized eigenvalues and the considered relationships therefore depend heavily on the data pre-processing as well as on the concrete base-learner specification.
If a covariate is standardized to mean zero and unit standard deviation, the generalized eigenvalues of a base-learner modeling it as a linear effect with intercept become approximately equal to one another, and also approximately equal across all such base-learners with continuous or binary covariates (see \Cref{daub:table_data_stand_eigenvals}).
Accordingly, the relationship between the optimal step length and $\lambda$ is captured well by the approximation based on the median eigenvalue, and the weakness of an update in the shrunk optimal step length approach is approximately constant in $\lambda$ (see \Cref{daub:fig_data_stand_sl_weakness_start}).
Both quantities are, moreover, almost identical across all standardized covariates for this base-learner specification.
The reason for this is that standardization brings all covariates to a common scale that also matches the scale of the intercept column, so that the eigenvalues become approximately equal irrespective of the data type (continuous or binary) and of the original scaling of the variables.
For other base-learner types like P-splines, standardizing the original variable does not have this unifying effect. 
However, modifying the configuration of a base-learner can have a similar effect.
For example, if the data are centered and the base-learner fits a linear effect without intercept, the design matrix reduces to a single column, so that only a single generalized eigenvalue remains and the equal-eigenvalue assumption is trivially satisfied.
For a categorical covariate, considering a fully dummy-coded effect instead of using treatment contrasts leads to more similar generalized eigenvalues of the corresponding base-learner.
If the observations are approximately evenly distributed across the categories (which is not the case for \textit{m\_education} here), this base-learner specification leads to approximately equal generalized eigenvalues.
Based on a similar reasoning, the generalized eigenvalues of a P-spline base-learner with an arbitrarily distributed covariate become similar to those of a base-learner with a uniformly distributed covariate when quantile-based knots are considered. 

\subsection{Summary} 

With respect to the properties listed at the beginning of this section, we obtained the following results:
\begin{enumerate}[label=\roman*)]
\setlength\itemsep{-0.2em}
\item \textit{optimal step length $\nu^*$ vs. penalty parameter $\lambda$ [\Cref{daub:theorem_nu_opt_lambda_properties}]}: \\
positive linear relationship throughout the boosting run for equal and moderately spread generalized eigenvalues; for a large eigenvalue spread, the relationship can be non-linear or non-monotonic in the first boosting iterations; 
the step lengths stay inside the derived corridor in all considered cases; \\
a convergence to one for a singular $K$ could not be observed in the considered $\lambda$ range
\item \textit{weakness of the boosting update vs. penalty parameter $\lambda$
[\Cref{daub:theorem_weakness_update_fixed_sl}, \Cref{daub:theorem_weakness_update_opt_sl}]}: \\
increasing relationship with a limit of approximately one as $\lambda$ grows large in the fixed step length approach; differences between a positive definite and a singular $K$ could not be observed for the considered $\lambda$ range;\\
in the shrunk optimal step length approach, the weakness of updates is nearly constant for approximately equal generalized eigenvalues, while non-monotonic, monotonically increasing and monotonically decreasing relationships occur for other generalized eigenvalue constellations; \\
converges to a value smaller than one for shrunk optimal step lengths
\item \textit{stopping iteration $m_\text{stop}$ vs. penalty parameter $\lambda$ [\Cref{daub:remark_mstop_lambda_fixed}, \Cref{daub:remark_mstop_lambda_opt}]}: \\
positive linear relationship in the fixed step length approach, which becomes less distinct in settings with a large generalized eigenvalue spread; for shrunk optimal step lengths, approximately constant for equal generalized eigenvalues and slightly increasing for a large generalized eigenvalue spread
\end{enumerate}

\noindent Additionally, the illustrations based on simulated and real-world data show that fixed and shrunk optimal step lengths result in very similar effect estimates overall, in line with the theoretical results for equal generalized eigenvalues.
The empirical findings moreover support the theoretical result that the relationship between the considered characteristics of a boosting run with a single base-learner and the penalty parameter $\lambda$ of that base-learner can be largely attributed to the generalized eigenvalues of $(X^\top X, K)$, and hence to the design matrix $X$ of the base-learner in combination with its penalty matrix $K$.
Since data pre-processing and the concrete base-learner specification shape the design and penalty matrices, they can alter how the optimal step length, the weakness of a boosting update and $m_\text{stop}$ depend on $\lambda$, which provides practical means of influencing these relationships.

\section{Conclusion and Discussion}
\label{daub:section_conclusion}

Shrunk optimal step lengths have recently regained attention, as they balance updates across additive predictors when boosting GAMLSS.
However, their interaction with penalized least squares (PLS) base-learners, a class that includes ridge penalized linear, P-spline and Markov random field base-learners, had not yet been investigated.
In this work, we analyzed how the optimal step length, the weakness of a boosting update and the stopping iteration depend on the penalty parameter $\lambda$ of the PLS base-learner in $L_2$ boosting.
For that, we derived a representation of the base-learner's hat matrix $\mathcal{H}_\lambda$ based on a generalized singular value decomposition of its design matrix $X$ and a matrix $L$ representing its penalty structure, where $K = L^\top L$ is the penalty matrix.
We showed that, in general, the optimal step length lies in a cone-shaped corridor determined by the largest and the smallest generalized eigenvalue of $(X^\top X, K)$.
Where exactly inside the corridor it lies depends on how the negative gradient mass is distributed across the spectral directions of $\mathcal{H}_\lambda$.
If all generalized eigenvalues are equal or the negative gradient mass is concentrated on a single spectral direction, the optimal step length increases linearly in $\lambda$.
This increase compensates for the shrinking effect of $\lambda$ on $\mathcal{H}_\lambda$, which in the fixed step length approach causes the weakness of an update to increase monotonically in $\lambda$.
For shrunk optimal step lengths, the weakness of an update can therefore increase, decrease or remain constant in $\lambda$, depending on the base-learner and the negative gradient, and does not converge to one under basic conditions.
Accordingly, for base-learners with approximately equal generalized eigenvalues, the stopping iteration is approximately constant in $\lambda$ when shrunk optimal step lengths are used, whereas it increases linearly in $\lambda$ for fixed step lengths.
Although the two step length approaches thus compensate for a stronger penalization differently, they yield approximately the same effect estimates.
For a singular penalty matrix $K$ and negative gradient mass on unpenalized directions, the optimal step length tends to one, so that the update coincides in the limit with a fixed step length update, whose step length equals the shrinkage factor.

In boosting runs on simulated data as well as on the Zambia malnutrition data, these characteristics were validated and in some aspects even observed beyond the theoretical conditions.
The distinct limiting behavior of the optimal step length and the weakness of an update for a singular $K$ could, however, not be observed within the considered $\lambda$ ranges.
Moreover, the real-world data illustrations showed that data pre-processing and the base-learner specification influence through their effect on the generalized eigenvalues of $(X^\top X, K)$ how the optimal step length, the weakness of an update and the stopping iteration depend on $\lambda$.

Beyond data pre-processing and the base-learner specification, our findings open the door to further advances in boosting with shrunk optimal step lengths.
In our illustrations, for example, the optimal step lengths of the P-spline and Markov random field base-learners increased considerably over the course of a boosting run, and correspondingly the weakness of an update decreased substantially.
When for example combining P-spline base-learners with shrunk optimal step lengths, care should therefore be taken to avoid overfitting the respective effects.
This is particularly relevant for non-cyclical boosting of GAMLSS, where a single stopping iteration has to suit all additive predictors simultaneously.
As our spectral analysis identifies the mechanism behind this behavior, namely a shift of negative gradient mass toward spectral directions with smaller generalized eigenvalues, it provides a natural starting point for adapting the step length scheme accordingly.
On the other hand, the faster convergence achieved with shrunk optimal step lengths can be beneficial for boosting with a single additive predictor, for example for Markov random field base-learners with many regions.
When such a base-learner is strongly penalized to match the degrees of freedom of other base-learners, the fixed step length approach requires many iterations, since the stopping iteration increases linearly in $\lambda$, whereas with shrunk optimal step lengths it depends far less on $\lambda$.
As the illustrations showed both step length approaches to yield very similar effect estimates, using shrunk optimal step lengths can thus considerably reduce computational cost without notably changing the resulting model.
Investigating these aspects is a promising direction for future research.

It is moreover evident from the illustrations that for base-learners with differing generalized eigenvalues the effect estimates can vary with $\lambda$ for both step length approaches, most notably for a discrete spatial effect with many regions.
In this regard, the derived representation of $\mathcal{H}_\lambda$ may help to revisit the question of how $\lambda$ should be chosen to achieve an optimal predictive performance of the resulting model.
Even for the common fixed step length approach, this question has, to the best of our knowledge, not been fully resolved, as the choice of $\lambda$ is generally considered to be of minor importance as long as the base-learner is sufficiently weak \citep{Buehlmann2007, Schmid2008}, and in practice $\lambda$ is typically chosen to ensure a fair base-learner selection rather than an optimal predictive performance \citep{Hofner2011,Hofner2014}.
Another natural extension concerns models with multiple base-learners, possibly of different types, for which $\lambda$ additionally affects the base-learner selection.
Finally, like most theoretical results on component-wise gradient boosting \citep{Buehlmann2003,Buehlmann2007,Schmid2008}, our analysis considers the squared error loss, for which the optimal step length has a closed form.
Many of these results on fixed step lengths have been shown to hold for other loss functions as well \citep{Zhang2005,Schmid2008b,Hothorn2011,Fenske2011}. 
A recently introduced approximation of the optimal step length for a general class of twice-differentiable loss functions \citep{Wu2026} has a very similar form as \cref{daub:eq_opt_sl_L2}, which makes us optimistic that our results on shrunk optimal step lengths carry over, at least approximately, to this broader class of loss functions.

In summary, combining shrunk optimal step lengths with PLS base-learners often yields a linear relationship between the optimal step length and the penalty parameter, which in many cases decouples the stopping iteration from $\lambda$ without notably changing the effect estimates, and yields a different behavior of the weakness of an update.
We hope that these findings provide a basis for further advances in component-wise gradient boosting, in particular for balanced boosting of GAMLSS with shrunk optimal step lengths and penalized base-learners.

\bibliographystyle{apalike} 
\bibliography{literature}

\begin{thebibliography}{}

\bibitem[B\"uhlmann and Hothorn, 2007]{Buehlmann2007}
B\"uhlmann, P. and Hothorn, T. (2007).
\newblock Boosting algorithms: Regularization, prediction and model fitting.
\newblock {\em Statistical Science}, 22(4):477--505.

\bibitem[B\"uhlmann and Yu, 2003]{Buehlmann2003}
B\"uhlmann, P. and Yu, B. (2003).
\newblock Boosting with the {$L_2$} loss: Regression and classification.
\newblock {\em Journal of the American Statistical Association},
  98(462):324--339.

\bibitem[Daub et~al., 2025]{Daub2025}
Daub, A., Mayr, A., Zhang, B., and Bergherr, E. (2025).
\newblock A balanced statistical boosting approach for {GAMLSS} via new step
  lengths.
\newblock {\em Computational Statistics}, 40(8):4741--4773.

\bibitem[Demmler and Reinsch, 1975]{Demmler1975}
Demmler, A. and Reinsch, C. (1975).
\newblock Oscillation matrices with spline smoothing.
\newblock {\em Numerische Mathematik}, 24:375-- 82.

\bibitem[Fenske et~al., 2011]{Fenske2011}
Fenske, N., Kneib, T., and Hothorn, T. (2011).
\newblock Identifying risk factors for severe childhood malnutrition by
  boosting additive quantile regression.
\newblock {\em Journal of the American Statistical Association},
  106(494):494--510.

\bibitem[Freund and Schapire, 1996]{Freund1996}
Freund, Y. and Schapire, R.~E. (1996).
\newblock Experiments with a new boosting algorithm.
\newblock In {\em Proceedings of the Thirteenth International Conference on
  Machine Learning}, pages 148--156, San Francisco, CA. Morgan Kaufmann.

\bibitem[Friedman et~al., 2000]{Friedman2000}
Friedman, J., Hastie, T., and Tibshirani, R. (2000).
\newblock Additive logistic regression: a statistical view of boosting (with
  discussion and a rejoinder by the authors).
\newblock {\em The Annals of Statistics}, 28(2):337--407.

\bibitem[Friedman, 2001]{Friedman2001}
Friedman, J.~H. (2001).
\newblock Greedy function approximation: A gradient boosting machine.
\newblock {\em The Annals of Statistics}, 29(5):1189--1232.

\bibitem[Greven and Kneib, 2010]{Greven2010}
Greven, S. and Kneib, T. (2010).
\newblock On the behaviour of marginal and conditional {AIC} in linear mixed
  models.
\newblock {\em Biometrika}, 97(4):773--789.

\bibitem[Hansen, 2010]{Hansen2010}
Hansen, P.~C. (2010).
\newblock {\em Discrete Inverse Problems: Insight and Algorithms}.
\newblock {SIAM}, Philadelphia.

\bibitem[Hastie et~al., 2009]{Hastie2009}
Hastie, T., Tibshirani, R., and Friedman, J. (2009).
\newblock {\em The Elements of Statistical Learning: Data Mining, Inference,
  and Prediction}.
\newblock Springer New York, 2nd edition.

\bibitem[Hofner et~al., 2011]{Hofner2011}
Hofner, B., Hothorn, T., Kneib, T., and Schmid, M. (2011).
\newblock A framework for unbiased model selection based on boosting.
\newblock {\em Journal of Computational and Graphical Statistics},
  20(4):956--971.

\bibitem[Hofner et~al., 2014]{Hofner2014}
Hofner, B., Mayr, A., Robinzonov, N., and Schmid, M. (2014).
\newblock Model-based boosting in {R}: a hands-on tutorial using the {R}
  package mboost.
\newblock {\em Computational Statistics}, 29(1):3--35.

\bibitem[Hothorn et~al., 2011]{Hothorn2011}
Hothorn, T., M\"uller, J., Schr\"oder, B., Kneib, T., and Brandl, R. (2011).
\newblock Decomposing environmental, spatial, and spatiotemporal components of
  species distributions.
\newblock {\em Ecological Monographs}, 81(2):329--347.

\bibitem[Kandala et~al., 2001]{Kandala2001}
Kandala, N.~B., Lang, S., Klasen, S., and Fahrmeir, L. (2001).
\newblock Semiparametric analysis of the socio-demographic and spatial
  determinants of undernutrition in two {A}frican countries.
\newblock {\em Research in Official Statistics}, 1:81--100.

\bibitem[Kneib et~al., 2009]{Kneib2009}
Kneib, T., Hothorn, T., and Tutz, G. (2009).
\newblock Variable selection and model choice in geoadditive regression models.
\newblock {\em Biometrics}, 65(2):626--634.

\bibitem[Mayr et~al., 2014]{Mayr2014}
Mayr, A., Binder, H., Gefeller, O., and Schmid, M. (2014).
\newblock The evolution of boosting algorithms: From machine learning to
  statistical modelling.
\newblock {\em Methods of Information in Medicine}, 53(6):419--427.

\bibitem[Mayr et~al., 2012a]{Mayr2012b}
Mayr, A., Fenske, N., Hofner, B., Kneib, T., and Schmid, M. (2012a).
\newblock Generalized additive models for location, scale and shape for high
  dimensional data - a flexible approach based on boosting.
\newblock {\em Journal of the Royal Statistical Society: Series C (Applied
  Statistics)}, 61(3):403--427.

\bibitem[Mayr et~al., 2012b]{Mayr2012a}
Mayr, A., Hofner, B., and Schmid, M. (2012b).
\newblock The importance of knowing when to stop: A sequential stopping rule
  for component-wise gradient boosting.
\newblock {\em Methods of Information in Medicine}, 51(2):178--186.

\bibitem[Mayr et~al., 2017]{Mayr2017}
Mayr, A., Hofner, B., Waldmann, E., Hepp, T., Meyer, S., and Gefeller, O.
  (2017).
\newblock An update on statistical boosting in biomedicine.
\newblock {\em Computational and Mathematical Methods in Medicine}, 2017:1--12.

\bibitem[Paige and Saunders, 1981]{Paige1981}
Paige, C.~C. and Saunders, M.~A. (1981).
\newblock Towards a generalized singular value decomposition.
\newblock {\em SIAM Journal on Numerical Analysis}, 18(3):398--405.

\bibitem[Rigby and Stasinopoulos, 2005]{Rigby2005}
Rigby, R.~A. and Stasinopoulos, D.~M. (2005).
\newblock Generalized additive models for location, scale and shape (with
  discussion).
\newblock {\em Journal of the Royal Statistical Society: Series C (Applied
  Statistics)}, 54(3):507--554.

\bibitem[Schmid and Hothorn, 2008a]{Schmid2008b}
Schmid, M. and Hothorn, T. (2008a).
\newblock Boosting additive models using component-wise {P}-splines.
\newblock {\em Computational Statistics \& Data Analysis}, 53(2):298--311.

\bibitem[Schmid and Hothorn, 2008b]{Schmid2008}
Schmid, M. and Hothorn, T. (2008b).
\newblock Flexible boosting of accelerated failure time models.
\newblock {\em BMC Bioinformatics}, 9(1):269.

\bibitem[Thomas et~al., 2018]{Thomas2018}
Thomas, J., Mayr, A., Bischl, B., Schmid, M., Smith, A., and Hofner, B. (2018).
\newblock Gradient boosting for distributional regression: faster tuning and
  improved variable selection via noncyclical updates.
\newblock {\em Statistics and Computing}, 28(3):673--687.

\bibitem[Tikhonov, 1963]{Tikhonov1963}
Tikhonov, A.~N. (1963).
\newblock Regularization of incorrectly posed problems.
\newblock {\em Soviet Math.}, 4:1624--1627.

\bibitem[Tutz and Binder, 2006]{Tutz2006}
Tutz, G. and Binder, H. (2006).
\newblock Generalized additive modeling with implicit variable selection by
  likelihood-based boosting.
\newblock {\em Biometrics}, 62(4):961--971.

\bibitem[Umlauf et~al., 2015]{Umlauf2015}
Umlauf, N., Adler, D., Kneib, T., Lang, S., and Zeileis, A. (2015).
\newblock Structured additive regression models: An {R} interface to
  {B}ayes{X}.
\newblock {\em Journal of Statistical Software}, 63(21):1--46.

\bibitem[van Loan, 1976]{vanLoan1976}
van Loan, C.~F. (1976).
\newblock Generalizing the singular value decomposition.
\newblock {\em SIAM Journal on Numerical Analysis}, 13(1):76--83.

\bibitem[Wu et~al., 2026]{Wu2026}
Wu, Q., Daub, A., Klinkhammer, H., and Mayr, A. (2026).
\newblock A general closed-form asymptotic adaptive step-length scheme for
  balanced gradient boosting in distributional regression.
\newblock arXiv preprint arXiv:2612.01478.

\bibitem[Zhang et~al., 2022]{Zhang2022}
Zhang, B., Hepp, T., Greven, S., and Bergherr, E. (2022).
\newblock Adaptive step-length selection in gradient boosting for {G}aussian
  location and scale models.
\newblock {\em Computational Statistics}, 37(5):2295--2332.

\bibitem[Zhang and Yu, 2005]{Zhang2005}
Zhang, T. and Yu, B. (2005).
\newblock Boosting with early stopping: Convergence and consistency.
\newblock {\em The Annals of Statistics}, 33(4):1538--1579.

\end{thebibliography}

\newpage

\appendix
\newpage

\noindent {\Huge \textbf{Appendices} }

\section{Proofs}

\subsection{Proofs on Boosting with Penalized Least Squares Base-Learners}

\subsubsection{Proof of \Cref{daub:theorem_H-lambda}}
\label{appx_proof_theorem_H-lambda}

\HLambda*

\begin{proof}

Inserting the GSVD from \cref{daub:eq_GSVD_XL} 
\begin{align*}
X = U \mathrm{diag}\left(\left(\zeta_j\right)_j\right) Z, \quad L = V \mathrm{diag}\left(\left(\psi_j\right)_j\right) Z
\end{align*}
into the hat matrix 
\begin{align*}
\mathcal{H}_\lambda = X (X^\top X + \lambda K)^{-1} X^\top
\end{align*}
from \cref{daub:eq_H_basic} we have
\begin{align*}
\mathcal{H}_\lambda 
&= U \mathrm{diag}\left((\zeta_j)_j\right) Z \left(Z^\top \mathrm{diag}\left((\zeta_j^2)_j\right) Z +  \lambda Z^\top \mathrm{diag}\left((\psi_j^2)_j\right) Z\right)^{-1}
Z^\top \mathrm{diag}\left((\zeta_j)_j\right) U^\top \\
&= U \mathrm{diag}\left((\zeta_j)_j\right) Z Z^{-1} \mathrm{diag}\left( \left(\frac{1}{\zeta_j^2 + \lambda\psi_j^2} \right)_j \right) {Z^\top}^{-1} Z^\top \mathrm{diag}\left((\zeta_j)_j\right) U^\top \\
&= U \mathrm{diag}\left( \left(\frac{\zeta_j^2}{\zeta_j^2 + \lambda\psi_j^2} \right)_j \right) U^\top.
\end{align*}
These results are in line with \cite{Hansen2010}, however in a different notation.

\end{proof}

\subsubsection{Proof of Comment on \Cref{daub:theorem_H-lambda}}
\label{appx_proof_comment_theorem_H-lambda}

\textit{\HLambdaEigenvals*}

\begin{proof}
Consider a GSVD of $(X, L)$, where $(\zeta_j, \psi_j), j=1, \dots,p$, are the generalized singular value pairs and $U=(u_1, \dots, u_p) \in \mathbb{R}^{n\times p}$ is the matrix of left generalized singular vectors of $X$.
We first show that $\frac{\zeta_j^2}{\zeta_j^2 + \lambda\psi_j^2}, j = 1, \dots, p$, are eigenvalues of $\mathcal{H}_\lambda$ with eigenvectors $u_j\in \mathbb{R}^n$ using the representation of $\mathcal{H}_\lambda$ from \cref{daub:eq_H-lambda}: 
\begin{align*}
\mathcal{H}_\lambda u_j 
&= U \mathrm{diag}\left(\left(\frac{\zeta_j^2}{\zeta_j^2 + \lambda\psi_j^2}\right)_j\right) U^\top u_j
= U \mathrm{diag}\left(\left(\frac{\zeta_j^2}{\zeta_j^2 + \lambda\psi_j^2}\right)_j\right) e_j
= U \frac{\zeta_j^2}{\zeta_j^2 + \lambda\psi_j^2} e_j \\
&= \frac{\zeta_j^2}{\zeta_j^2 + \lambda\psi_j^2} u_j,
\end{align*}
where $e_j \in \mathbb{R}^p$ is the $j$th unit vector. \\
For the remaining eigenvalue-eigenvector pairs we consider an orthonormal basis $v_1, \dots, v_{n-p} \in \mathbb{R}^n$ of $\mathrm{ker}(\mathcal{H}_\lambda) \setminus \text{span}(u_1, \dots, u_p)$, which is $n-p$ dimensional since 
\begin{align*}
\mathrm{rank}(\mathcal{H}_\lambda)=\min\left\{\mathrm{rank}(U), \mathrm{rank}\left(\mathrm{diag}\left(\left(\frac{\zeta_j^2}{\zeta_j^2 + \lambda\psi_j^2}\right)_j\right)\right)\right\} \leq p
\end{align*}
and can be chosen as an orthogonal complement to $u_1, \dots, u_p$.
For $l=1, \dots, n-p$ then holds
\begin{align*}
\mathcal{H}_\lambda v_l = U \mathrm{diag}\left(\left(\frac{\zeta_j^2}{\zeta_j^2 + \lambda\psi_j^2}\right)_j\right) U^\top v_l = 0_n = 0 v_l,
\end{align*}
where $U^\top v_l = 0_p, l=1, \dots, n-p,$ holds, since $v_1, \dots, v_{n-p}$ are pairwise orthogonal to $u_1,\dots,u_p$.\\
A spectral decomposition of $\mathcal{H}_\lambda$ is thus 
\begin{align*}
\mathcal{H}_\lambda = \tilde{U} \mathrm{diag}\left( \frac{\zeta_1^2}{\zeta_1^2 + \lambda\psi_1^2}, \dots, \frac{\zeta_p^2}{\zeta_p^2 + \lambda\psi_p^2}, 0_{n-p}\right) \tilde{U}^\top ,
\end{align*}
where $\tilde{U} := \left( u_1, \dots, u_p, v_1, \dots, v_{n-p}\right) \in \mathbb{R}^{n \times n}$.
\end{proof}

\subsubsection{Proof of \Cref{daub:remark_H-lambda_special_cases}}
\label{appx_proof_remark_H-lambda_special_cases}

\HLambdaSpecialCases*

\begin{proof}
\item\begin{enumerate}[label=(\roman*)]
\item Consider a GSVD of $(X, L)$, where $(\zeta_j, \psi_j), j=1, \dots,p$ are the generalized singular value pairs and $Z$ is the matrix of right generalized singular vectors.
For $\mathrm{rank}(X)=p$, additionally $\zeta_j > 0, j=1, \dots,p$ holds.
We first show that $\frac{\psi_1^2}{\zeta_1^2}, \dots, \frac{\psi_p^2}{\zeta_p^2}$ are the generalized eigenvalues of $(K, X^\top X)$ and the corresponding matrix of generalized eigenvectors is $Z^{-1}$. \\
The generalized eigenvalue problem for $(K, X^\top X)$ of finding $\tilde{\gamma}_1, \dots, \tilde{\gamma}_p \in \mathbb{R}$ and a non-singular $\tilde{Z} \in \mathbb{R}^{p \times p}$ such that 
\begin{align*}
K \tilde{Z} = X^\top X \tilde{Z} \mathrm{diag}((\tilde{\gamma}_j)_j)
\end{align*}
holds, can be solved by setting $\tilde{Z}:=Z^{-1}$ and $\tilde{\gamma}_j := \frac{\psi_j^2}{\zeta_j^2}$ and using a GSVD of $(X,L)$ (see \cref{daub:eq_GSVD_XL}):
\begin{align*}
K Z^{-1} &= Z^\top \mathrm{diag}\left((\psi_j^2)_j\right) Z Z^{-1} \\
&= Z^\top \mathrm{diag}\left((\psi_j^2)_j\right) \\
&= Z^\top \mathrm{diag}\left((\zeta_j^2)_j\right) Z Z^{-1} \mathrm{diag}\left(\left(\frac{\psi_j^2}{\zeta_j^2}\right)_j \right) \\
&= X^\top X Z^{-1} \mathrm{diag}((\tilde{\gamma}_j)_j)
\end{align*}
Inserting $\tilde{\gamma}_j = \frac{\psi_j^2}{\zeta_j^2}, j=1, \dots,p,$ into \cref{daub:eq_H-lambda} then yields
\begin{align*}
\mathcal{H}_\lambda = U \mathrm{diag}\left(\left(\frac{1}{1 + \lambda \tilde{\gamma}_j}\right)_j\right) U^\top.
\end{align*}

\item Consider a GSVD of $(X, L)$, where $(\zeta_j, \psi_j), j=1, \dots,p$ are the generalized singular value pairs and $Z$ is the matrix of right generalized singular vectors.
For a positive definite $K$ with $L$ chosen accordingly, additionally $\psi_j > 0, j=1, \dots,p$ holds.
We first show that $\frac{\zeta_1^2}{\psi_1^2}, \dots, \frac{\zeta_p^2}{\psi_p^2}$ are the generalized eigenvalues of $(X^\top X, K)$ and the corresponding matrix of generalized eigenvectors is $Z^{-1}$. \\
The generalized eigenvalue problem for $(X^\top X, K)$ of finding $\gamma_1, \dots, \gamma_p \in \mathbb{R}$ and a non-singular $\tilde{Z} \in \mathbb{R}^{p \times p}$ such that 
\begin{align*}
X^\top X \tilde{Z} = K \tilde{Z} \mathrm{diag}((\gamma_j)_j)
\end{align*}
holds, can be solved by setting $\tilde{Z}:=Z^{-1}$ and $\gamma_j := \frac{\zeta_j^2}{\psi_j^2}$ and using a GSVD of $(X,L)$ (see \cref{daub:eq_GSVD_XL}):
\begin{align*}
X^\top X Z^{-1} &= Z^\top \mathrm{diag}\left((\zeta_j^2)_j\right) Z Z^{-1} \\
&= Z^\top \mathrm{diag}\left((\zeta_j^2)_j\right) \\
&= Z^\top \mathrm{diag}\left((\psi_j^2)_j\right) Z Z^{-1} \mathrm{diag}\left(\left(\frac{\zeta_j^2}{\psi_j^2}\right)_j \right) \\
&= K Z^{-1} \mathrm{diag}((\gamma_j)_j)
\end{align*}
Inserting $\gamma_j = \frac{\zeta_j^2}{\psi_j^2}, j=1, \dots,p,$ into \cref{daub:eq_H-lambda} then yields
\begin{align*}
\mathcal{H}_\lambda = U \mathrm{diag}\left(\left(\frac{1}{1 + \frac{\lambda}{\gamma_j}}\right)_j\right) U^\top.
\end{align*}

\item Consider the singular value decomposition $X = \tilde{U} \begin{pmatrix}\mathrm{diag}\left(\left(\tilde{\zeta}_j\right)_j\right) \\ 0\end{pmatrix} \tilde{V}^\top$, where $\tilde{\zeta}_j, j = 1, \dots, p,$ are the singular values of $X$, $\tilde{U} \in \mathbb{R}^{n\times n}$ is the matrix of left singular vectors, $\tilde{V} \in \mathbb{R}^{p\times p}$ is the matrix of right singular vectors and $\tilde{U}^\top \tilde{U} = I_n, \tilde{V}^\top \tilde{V} = I_p$ holds. 
If $K=I_p$ holds, we obtain with $U = \tilde{U}_{(\cdot , (1, \dots, p))} \in \mathbb{R}^{n \times p}$
\begin{align*}
\mathcal{H}_\lambda &= X (X^\top X + \lambda I_p)^{-1} X^\top \\
&= \tilde{U} \begin{pmatrix}\mathrm{diag}\left(\left(\tilde{\zeta}_j\right)_j\right) \\ 0\end{pmatrix} \tilde{V}^\top \left( \tilde{V} \mathrm{diag}\left(\left(\tilde{\zeta}_j^2 + \lambda\right)_j\right) \tilde{V}^\top \right)^{-1} \tilde{V} \left(\mathrm{diag}\left(\left(\tilde{\zeta}_j\right)_j\right) \, 0\right) \tilde{U}^\top \\
&= \tilde{U} \begin{pmatrix}\mathrm{diag}\left( \left(\frac{\tilde{\zeta}_j^2}{\tilde{\zeta}_j^2 + \lambda}\right)_j \right) & 0 \\ 0 & 0 \end{pmatrix} \tilde{U}^\top \\
&= U \mathrm{diag}\left( \left(\frac{1}{1 + \frac{\lambda}{\tilde{\zeta}_j^2}}\right)_j \right)U^\top.
\end{align*}
\end{enumerate}
\end{proof}

\subsubsection{Proof of \Cref{daub:theorem_weakness_update_fixed_sl}}
\label{daub:appdx_proof_theorem_weakness_update_fixed_sl}

\WeaknessNufixedLambdaProps*

\begin{proof}
The structure of this proof follows the structure of the proof of Theorem 2 by \cite{Schmid2008}.\\
We first show the representation of the weakness $\mathcal{W}(\nu\mathcal{H}_\lambda)$ from \cref{daub:eq_weakness_bl} for arbitrary $\nu \in \mathbb{R}_0^+$.
Using the representation of $\mathcal{H}_\lambda$ from \Cref{daub:theorem_H-lambda} and the orthogonality of $U$ we have 
\begin{align*}
\mathrm{tr}(\mathcal{H}_\lambda) &=\sum_{j=1}^p \frac{\zeta_j^2}{\zeta_j^2 + \lambda\psi_j^2} \\
\mathrm{tr}(\mathcal{H}_\lambda^2) &= \sum_{j=1}^p \frac{\zeta_j^4}{\left(\zeta_j^2 + \lambda\psi_j^2\right)^2},
\end{align*}
where $(\zeta_j,\psi_j), j = 1, \dots, p,$ are the generalized singular value pairs of $(X, L)$.
For the weakness $\mathcal{W}(\nu\mathcal{H}_\lambda)$ then follows using the symmetry of $\mathcal{H}_\lambda$:
\begin{align*}
\mathcal{W}(\nu\mathcal{H}_\lambda) = \frac{1}{n} \Vert I_n - \nu \mathcal{H}_\lambda \Vert_F^2 &= \frac{1}{n} \mathrm{tr}((I_n - \nu \mathcal{H}_\lambda)^\top (I_n - \nu \mathcal{H}_\lambda)) \nonumber \\
&= \frac{1}{n} \left( \mathrm{tr}(I_n) - 2 \nu\mathrm{tr}(\mathcal{H}_\lambda) + \nu^2 \mathrm{tr}(\mathcal{H}_\lambda^2) \right) \nonumber \\
&=  1 - \frac{2\nu}{n} \left( \sum_{j=1}^p \frac{\zeta_j^2}{\zeta_j^2 + \lambda\psi_j^2} \right) + \frac{\nu^2}{n} \left( \sum_{j=1}^p \frac{\zeta_j^4}{\left(\zeta_j^2 + \lambda\psi_j^2\right)^2} \right) 
\end{align*}
\begin{enumerate}[label=(\roman*)] 
\item With respect to the derivative we therefore have for a fixed step length $\bar{\nu} \in (0,1)$:
\begin{align*}
\frac{\partial}{\partial \lambda} \mathcal{W}(\bar{\nu}\mathcal{H}_\lambda) &= 
\frac{\partial}{\partial \lambda} \frac{1}{n}  \Vert I_n - \bar{\nu} \mathcal{H}_\lambda \Vert_F^2 \\
&= \frac{2\bar{\nu}}{n} \left( \sum_{j=1}^p \frac{\zeta_j^2 \psi_j^2}{\left(\zeta_j^2 + \lambda\psi_j^2\right)^2} \right) - \frac{2\bar{\nu}^2}{n} \left( \sum_{j=1}^p \frac{\zeta_j^4 \psi_j^2}{\left(\zeta_j^2 + \lambda\psi_j^2\right)^3} \right) \\
&= \frac{2\bar{\nu}}{n} \left( \sum_{j=1}^p \frac{\zeta_j^2 \psi_j^2}{\left(\zeta_j^2 + \lambda\psi_j^2\right)^2} - \bar{\nu} \frac{\zeta_j^4 \psi_j^2}{\left(\zeta_j^2 + \lambda\psi_j^2\right)^3} \right)
\end{align*}
Moreover,
\begin{align*}
&\frac{\zeta_j^2 \psi_j^2}{\left(\zeta_j^2 + \lambda\psi_j^2\right)^2}
\geq 
\bar{\nu} \frac{\zeta_j^4 \psi_j^2}{\left(\zeta_j^2 + \lambda\psi_j^2\right)^3} \\
&\Leftrightarrow \zeta_j^2 \psi_j^2 \geq \bar{\nu} \frac{\zeta_j^4 \psi_j^2}{\zeta_j^2 + \lambda\psi_j^2} \\
&\Leftrightarrow \zeta_j^4 \psi_j^2 + \lambda\zeta_j^2\psi_j^4 \geq \bar{\nu} \zeta_j^4 \psi_j^2 \\
&\Leftrightarrow 
\underbrace{
(1-\bar{\nu})
}_{>0}
\underbrace{
\zeta_j^4
}_{\geq 0} 
\underbrace{
\psi_j^2
}_{\geq 0}
\geq -
\underbrace{
\lambda
}_{\geq 0}
\underbrace{ 
\zeta_j^2
}_{\geq 0} 
\underbrace{ 
\psi_j^4
}_{\geq 0} 
\end{align*}
holds since $0<\bar{\nu}<1$, $\lambda \geq 0$.
Since $\mathrm{rank}(X) + \mathrm{rank}(K) > p$ and therefore there exists at least one $j \in \{1, \dots, p\}$ with $\zeta_j>0$ and $\psi_j>0$, a strict inequality holds for at least one $j \in \{1, \dots, p\}$.
We hence have
\begin{align*}
\frac{\partial}{\partial \lambda} \mathcal{W}(\bar{\nu}\mathcal{H}_\lambda) = \frac{2\bar{\nu}}{n} \left( \sum_{j=1}^p \frac{\zeta_j^2 \psi_j^2}{\left(\zeta_j^2 + \lambda\psi_j^2\right)^2} - \bar{\nu} \frac{\zeta_j^4 \psi_j^2}{\left(\zeta_j^2 + \lambda\psi_j^2\right)^3} \right) > 0.
\end{align*}

\item Since $K$ is positive definite, $\psi_j > 0$ for all $j=1, \dots, p$. The statement then follows directly from \cref{daub:eq_weakness_bl} setting $\nu = \bar{\nu}$:
\begin{align*}
\lim_{\lambda \to \infty} \mathcal{W}(\bar{\nu}\mathcal{H}_\lambda) = \lim_{\lambda \to \infty} \Bigg( 1 - \frac{2\bar{\nu}}{n} \Bigg( \sum_{j=1}^p 
\underbrace{
\frac{\zeta_j^2}{\zeta_j^2 + \lambda\psi_j^2}
}_{\xrightarrow{\lambda \to \infty} 0}
\Bigg) + \frac{\bar{\nu}^2}{n} \Bigg( \sum_{j=1}^p 
\underbrace{
\frac{\zeta_j^4}{\left(\zeta_j^2 + \lambda\psi_j^2\right)^2} 
}_{\xrightarrow{\lambda \to \infty} 0}
\Bigg) \Bigg) = 1
\end{align*}

\item Let $\mathcal{J} := \{1, \dots, p\}$ and $\tilde{\mathcal{J}} := \{j \in \mathcal{J}: \psi_j = 0\}$.
For a singular $K$, we have $\tilde{j} = \mathrm{dim}(\mathrm{ker}(K)) = \vert \tilde{\mathcal{J}} \vert >0$.
From \cref{daub:eq_weakness_bl} then follows setting $\nu = \bar{\nu}$:
\begin{align*}
\lim_{\lambda \to \infty} \mathcal{W}(\bar{\nu}\mathcal{H}_\lambda) 
&= \lim_{\lambda \to \infty} \Bigg( 1 - \frac{2\bar{\nu}}{n} \Bigg( \sum_{j=1}^p 
\frac{\zeta_j^2}{\zeta_j^2 + \lambda\psi_j^2}
\Bigg) + \frac{\bar{\nu}^2}{n} \Bigg( \sum_{j=1}^p 
\frac{\zeta_j^4}{\left(\zeta_j^2 + \lambda\psi_j^2\right)^2} 
\Bigg) \Bigg) \\
&= \lim_{\lambda \to \infty} \Bigg( 1 - \frac{2\bar{\nu}}{n} \Bigg( 
\sum_{j \in \mathcal{J} \setminus \tilde{\mathcal{J}}}
\underbrace{
\frac{\zeta_j^2}{\zeta_j^2 + \lambda\psi_j^2}
}_{\xrightarrow{\lambda \to \infty} 0}
+
\sum_{j \in \tilde{\mathcal{J}}}
\underbrace{
\frac{\zeta_j^2}{\zeta_j^2 + \lambda\psi_j^2}
}_{=1}
\Bigg) \\
& \hspace{5em}+ 
\frac{\bar{\nu}^2}{n} \Bigg( 
\sum_{j \in \mathcal{J} \setminus \tilde{\mathcal{J}}}
\underbrace{
\frac{\zeta_j^4}{\left(\zeta_j^2 + \lambda\psi_j^2\right)^2} 
}_{\xrightarrow{\lambda \to \infty} 0}
+
\sum_{j \in \tilde{\mathcal{J}}}
\underbrace{
\frac{\zeta_j^4}{\left(\zeta_j^2 + \lambda\psi_j^2\right)^2} 
}_{=1}
\Bigg) \Bigg) \\
&= 1 - \frac{2\bar{\nu}}{n} \vert \tilde{\mathcal{J}} \vert
+ \frac{\bar{\nu}^2}{n} \vert \tilde{\mathcal{J}} \vert \\
&= 1 - \frac{\tilde{j}}{n} \bar{\nu} (2 - \bar{\nu}) \\
&< 1
\end{align*}

\end{enumerate}

\end{proof}

\subsubsection{Proof of \Cref{daub:remark_mstop_lambda_fixed}}
\label{daub:appdx_proof_remark_mstop_lambda_fixed}

\MstopLambdaFixed*

\begin{proof}
\item\begin{enumerate}[label=(\roman*)]
\item Consider boosting a model with a single PLS base-learner and a fixed step length $\bar{\nu} \in (0, 1)$. Using the representation of $\mathcal{H}_\lambda$ from \Cref{daub:theorem_H-lambda}, we obtain for the hat matrix of the overall model in iteration $m$ 
\begin{align*}
\mathcal{B}_m(\lambda) &= I - (I - \bar{\nu} \mathcal{H}_\lambda)^m \\
&= I - \left(I - \bar{\nu} U \mathrm{diag}\left(\left(\frac{\zeta_j^2}{\zeta_j^2 + \lambda\psi_j^2}\right)_j\right) U^\top\right)^m \\
&= I - \left(I - \tilde{U} \mathrm{diag}\left(\left(\frac{\bar{\nu}\zeta_j^2}{\zeta_j^2 + \lambda\psi_j^2}\right)_j, 0_{n-p}\right) \tilde{U}^\top\right)^m \\
&= I - \left(\tilde{U} \mathrm{diag}\left(\left(1 - \frac{\bar{\nu}\zeta_j^2}{\zeta_j^2 + \lambda\psi_j^2}\right)_j, 1_{n-p}\right) \tilde{U}^\top\right)^m \\
&= I - \tilde{U} \mathrm{diag}\left(\left(\left(1 - \frac{\bar{\nu}\zeta_j^2}{\zeta_j^2 + \lambda\psi_j^2}\right)^m\right)_j, 1_{n-p}\right) \tilde{U}^\top \\
&= \tilde{U} \mathrm{diag}\left(\left(1 - \left(1 - \frac{\bar{\nu}\zeta_j^2}{\zeta_j^2 + \lambda\psi_j^2}\right)^m\right)_j, 0_{n-p}\right) \tilde{U}^\top \\
&= U \mathrm{diag}\left(\left(1 - \left(1 - \frac{\bar{\nu}\zeta_j^2}{\zeta_j^2 + \lambda\psi_j^2}\right)^m\right)_j\right) U^\top,
\end{align*}
where $\tilde{U} := \left( U, U_\perp \right) \in \mathbb{R}^{n \times n}$ and $U_\perp \in \mathbb{R}^{n \times (n-p)}$ contains an orthonormal basis of the orthogonal complement of $\mathrm{span}\left(u_1, \dots, u_p\right)$.
Since the GSVD of $(X, L)$ does not depend on $\lambda$, the matrix $U$ of left generalized singular vectors is the same for all $\lambda \in \mathbb{R}^+_0$, so that $\lambda$ and $m$ enter $\mathcal{B}_m(\lambda) $ only through its eigenvalues.

\noindent In case of equal generalized singular values $\frac{\zeta_j}{\psi_j} = \frac{\zeta}{\psi}, j=1, \dots, p$, the $p$ non-zero eigenvalues of $\mathcal{B}_m(\lambda)$ are therefore equal to $1 - \left(1-\frac{\bar{\nu} \zeta^2}{\zeta^2 + \lambda\psi^2}\right)^m$, and
\begin{align*}
\mathcal{B}_m(\lambda) = U \mathrm{diag}\left(\left(1 - \left(1 - \frac{\bar{\nu}\zeta^2}{\zeta^2 + \lambda\psi^2}\right)^m\right)_j\right) U^\top
= \left(1 - \left(1 - \frac{\bar{\nu}\zeta^2}{\zeta^2 + \lambda\psi^2}\right)^m\right) U U^\top. 
\end{align*}
It therefore suffices to show that $\left(1 - \frac{\bar{\nu}\zeta^2}{\zeta^2 + \lambda\psi^2}\right)^m \approx \left(1 - \frac{\bar{\nu}\zeta^2}{\zeta^2 + \tilde{\lambda}\psi^2}\right)^{\tilde{m}}$.

\noindent For a small step length $\bar{\nu}$ also $\frac{\bar{\nu} \zeta^2}{\zeta^2 + \lambda\psi^2} \leq \bar{\nu}$ is close to 0. 
We can therefore apply a first-order Taylor approximation of the logarithm around 1
\begin{align*}
\log\left(1-\frac{\bar{\nu} \zeta^2}{\zeta^2 + \lambda\psi^2}\right) 
\approx -\frac{\bar{\nu} \zeta^2}{\zeta^2 + \lambda\psi^2}
\end{align*}
and analogously for $\tilde{\lambda}$.
Moreover, with $\gamma = \frac{\zeta^2}{\psi^2}$ holds 
\begin{align*}
m^* &:= \tilde{m} \left( 1+\frac{\lambda - \tilde{\lambda}}{\gamma + \tilde{\lambda}} \right) \\
&= \tilde{m} \frac{\gamma + \lambda}{\gamma + \tilde{\lambda}}\\
&= \tilde{m} \frac{\zeta^2 + \lambda\psi^2}{\zeta^2 + \tilde{\lambda}\psi^2},
\end{align*}
where $m^*$ denotes the unrounded iteration index for the penalty parameter $\lambda$, i.e., $ m = \lfloor m^*\rceil$. 

\noindent Inserting these relationships into $\left(1-\frac{\bar{\nu} \zeta^2}{\zeta^2 + \lambda\psi^2}\right)^m$ yields
\begin{align*}
\left(1 - \frac{\bar{\nu}\zeta^2}{\zeta^2 + \lambda\psi^2}\right)^m
&\approx \left(1 - \frac{\bar{\nu}\zeta^2}{\zeta^2 + \lambda\psi^2}\right)^{m^*} \\
&= \exp\left(m^* \log\left(1 - \frac{\bar{\nu}\zeta^2}{\zeta^2 + \lambda\psi^2}\right) \right) \\
&\approx \exp\left(-m^* \frac{\bar{\nu} \zeta^2}{\zeta^2 + \lambda\psi^2} \right) \\
&= \exp\left(-\tilde{m} \frac{\zeta^2 + \lambda\psi^2}{\zeta^2 + \tilde{\lambda}\psi^2} \frac{\bar{\nu} \zeta^2}{\zeta^2 + \lambda\psi^2} \right) \\
&= \exp\left(-\tilde{m} \frac{\bar{\nu} \zeta^2}{\zeta^2 + \tilde{\lambda}\psi^2} \right) \\
&\approx \exp\left(\tilde{m} \log\left(1-\frac{\bar{\nu} \zeta^2}{\zeta^2 + \tilde{\lambda}\psi^2}\right) \right) \\
&= \left(1 - \frac{\bar{\nu}\zeta^2}{\zeta^2 + \tilde{\lambda}\psi^2}\right)^{\tilde{m}}.
\end{align*}
For the model hat matrices, it thus follows that
\begin{align*}
\mathcal{B}_m (\lambda) = \left(1 - \left(1 - \frac{\bar{\nu}\zeta^2}{\zeta^2 + \lambda\psi^2}\right)^m\right) U U^\top
\approx
\left(1 - \left(1 - \frac{\bar{\nu}\zeta^2}{\zeta^2 + \tilde{\lambda}\psi^2}\right)^{\tilde{m}}\right) U U^\top
=\mathcal{B}_{\tilde{m}} (\tilde{\lambda}).
\end{align*}
A stopping criterion that depends on the iteration only through the current model selects approximately the same model hat matrix for all values of $\lambda$, where only the iteration index differs as specified in \cref{daub:eq_Bm_lambda_fixed}.
For the corresponding stopping iterations therefore holds
\begin{align*}
 m_\text{stop}(\lambda) \approx  m_\text{stop}(\tilde{\lambda}) \left( 1+\frac{\lambda - \tilde{\lambda}}{\gamma + \tilde{\lambda}} \right).
\end{align*}

\item If $K$ is positive definite, $\psi_j>0$ holds for all $j \in \{1, \dots, p\}$.
Again using the representation of $\mathcal{H}_\lambda$ from \Cref{daub:theorem_H-lambda}, we then have
\begin{align*}
\lim_{\lambda \to \infty} \bar{\nu} \mathcal{H}_\lambda 
= \lim_{\lambda \to \infty} \bar{\nu} U \mathrm{diag}\Bigg(\Bigg(
\underbrace{
\frac{\zeta_j^2}{\zeta_j^2 + \lambda\psi_j^2}
}_{\xrightarrow{\lambda \to \infty} 0}
\Bigg)_j\Bigg) U^\top
= 0.
\end{align*}
With \cref{daub:eq_Bm_fixed} follows for every fixed $m$
\begin{align*}
\lim_{\lambda \to \infty} \mathcal{B}_m(\lambda) 
&= \lim_{\lambda \to \infty} \left( I - (I - \bar{\nu}\mathcal{H}_\lambda)^m \right) \\
&= \lim_{\lambda \to \infty} U \,\mathrm{diag}\Bigg(\Bigg(
1-\Bigg(1-
\underbrace{
\frac{\bar{\nu}\zeta_j^2}{\zeta_j^2+\lambda\psi_j^2}
}_{\xrightarrow{\lambda \to \infty} 0}
\Bigg)^m\Bigg)_j\Bigg) U^\top \\
&= 0.
\end{align*}
Since the eigenvalues of $\mathcal{B}_m(\lambda)$ increase in $m$ and for every $m_\text{stop} \in \mathbb{N}$ it holds $\mathcal{B}_m(\lambda) \xrightarrow{\lambda \to \infty} 0$, $m_\text{stop}$ tends to infinity for $\lambda \to \infty$, if the stopping criterion selects non-vanishing model hat matrices.
\end{enumerate}
\end{proof}

\newpage

\subsection{Proofs on Combining Shrunk Optimal Step Lengths and Penalized Least Squares Base-Learners}

\subsubsection{Derivation of the Optimal Step Length in $\boldsymbol{L_2}$ Boosting}
\label{daub:appdx_deriv_opt_sl_L2}

\textit{\NuoptDerivation*}

\begin{proof}
In $L_2$ boosting, for the negative gradient vector $u^{[m]}=\left(u_i^{[m]}\right)_i\in \mathbb{R}^n$ in iteration $m$ holds
\begin{align*}
u_i^{[m]}= -\frac{\partial}{\partial \eta_i} \frac{1}{2}\sum_{l=1}^n (y_l - \eta_l)^2 \Big\vert_{\eta_i=\tilde{\eta}^{[m-1]}_i} = y_i - \tilde{\eta}^{[m-1]}_i,
\end{align*}
which verifies the last equality in \cref{daub:eq_optimization_problem_sl_L2}. 
The objective function for obtaining the optimal step length (see \cref{daub:eq_optimization_problem_sl_L2}) can be reformulated to
\begin{align*}
\left\Vert u - \nu \mathcal{H}_\lambda u \right\Vert_2^2 
= (u - \nu \mathcal{H}_\lambda u)^\top \left(u - \nu \mathcal{H}_\lambda u\right) = u^\top u - 2 \nu u^\top \mathcal{H}_\lambda u + \nu^2 u^\top \mathcal{H}_\lambda^\top \mathcal{H}_\lambda u,
\end{align*}
where the indices corresponding to the iteration and the selected base-learner are dropped for better readability.
Since $\mathcal{H}_\lambda$ is symmetric, the solution of \cref{daub:eq_optimization_problem_sl_L2} is then obtained by
\begin{align*}
&0 \overset{!}{=} - 2 u^\top \mathcal{H}_\lambda u + 2 \nu^* u^\top \mathcal{H}_\lambda^\top \mathcal{H}_\lambda u \nonumber \\
&\Leftrightarrow \nu^* = \frac{u^\top \mathcal{H}_\lambda u}{u^\top \mathcal{H}_\lambda \mathcal{H}_\lambda u},
\end{align*}
which proves \cref{daub:eq_opt_sl_L2}.
\end{proof}

\subsubsection{Proof of \Cref{daub:theorem_nu_opt_lambda_properties}}
\label{daub:appdx_proof_theorem_nu_opt_lambda_properties}

\NuoptLambdaProps*

\begin{proof}
\item\begin{enumerate}[label=(\roman*)]

\item If $K$ is positive definite and $\mathrm{rank}(X)=p$ holds, $\zeta_j, \psi_j > 0$ for all $j = 1, \dots, p$ and hence $\gamma_j \in \mathbb{R}^+$ for all $j = 1, \dots, p$.
\Cref{daub:eq_opt_sl-lambda} can then be rewritten to
\begin{align*}
\nu^* (\lambda) 
= \frac{\sum_{j=1}^p \tilde{u}_j^2 \frac{1}{1 + \frac{\lambda}{\gamma_j}}}
{\sum_{j=1}^p \tilde{u}_j^2 \frac{1}{\left(1 + \frac{\lambda}{\gamma_j}\right)^2}}.
\end{align*}
Since from $\gamma_1 \geq \gamma_2 \geq \dots \geq \gamma_p$ follows
\begin{align*}
\frac{1}{1 + \frac{\lambda}{\gamma_p}} \sum_{j=1}^p \tilde{u}_j^2 \frac{1}{1 + \frac{\lambda}{\gamma_j}}
\leq
\sum_{j=1}^p \tilde{u}_j^2 \frac{1}{\left(1 + \frac{\lambda}{\gamma_j}\right)^2} 
\leq
\frac{1}{1 + \frac{\lambda}{\gamma_1}} \sum_{j=1}^p \tilde{u}_j^2 \frac{1}{1 + \frac{\lambda}{\gamma_j}},
\end{align*}
we obtain when dividing $\sum_{j=1}^p \tilde{u}_j^2 \frac{1}{1 + \frac{\lambda}{\gamma_j}}$ by each component of this inequality
\begin{align*}
1 + \frac{\lambda}{\gamma_1}
=
\frac{\sum_{j=1}^p \tilde{u}_j^2 \frac{1}{1 + \frac{\lambda}{\gamma_j}}}{\frac{1}{1 + \frac{\lambda}{\gamma_1}} \sum_{j=1}^p \tilde{u}_j^2 \frac{1}{1 + \frac{\lambda}{\gamma_j}}}
\leq
\nu^*(\lambda) 
\leq
\frac{\sum_{j=1}^p \tilde{u}_j^2 \frac{1}{1 + \frac{\lambda}{\gamma_j}}}{\frac{1}{1 + \frac{\lambda}{\gamma_p}} \sum_{j=1}^p \tilde{u}_j^2 \frac{1}{1 + \frac{\lambda}{\gamma_j}}}
=
1 + \frac{\lambda}{\gamma_p} .
\end{align*}
If $K$ is singular, $\psi_1 = 0$ holds. 
Together with $\lambda \geq 0$ and $\psi_j \geq 0$ we have 
\begin{align*}
\frac{\zeta_j^2}{\zeta_j^2 + \lambda\psi_j^2}
\leq
1
=
\frac{\zeta_1^2}{\zeta_1^2 + \lambda\psi_1^2}
\end{align*}
for all $j=1, \dots, p$. 
Analogously to above this yields
\begin{align*}
1
=
\frac{\sum_{j=1}^p \tilde{u}_j^2 \frac{\zeta_j^2}{\zeta_j^2 + \lambda\psi_j^2}}
{\frac{\zeta_1^2}{\zeta_1^2 + \lambda\psi_1^2} \sum_{j=1}^p \tilde{u}_j^2 \frac{\zeta_j^2}{\zeta_j^2 + \lambda\psi_j^2}}
\leq
\nu^* (\lambda) ,
\end{align*}
which is in line with the convention.
Since from the ordering of $\gamma_j$ and the assumption $K \neq 0$ follows $\psi_p>0$, and also for $j \in \tilde{\mathcal{J}}$ holds $\frac{\zeta_j^2}{\zeta_j^2 + \lambda\psi_j^2} = 1 \geq \frac{1}{1 + \frac{\lambda}{\gamma_p}}$, the right inequality holds analogously to above here when replacing $\frac{1}{1 + \frac{\lambda}{\gamma_j}}$ by $\frac{\zeta_j^2}{\zeta_j^2 + \lambda\psi_j^2}$ for $j = 1, \dots, p-1$. \\

For $\mathrm{rank}(X)<p$, $\zeta_p = \gamma_p = 0$ holds and hence the right inequality is satisfied trivially.
Since $\zeta_j = 0$ implies $\frac{\zeta_j^2}{\zeta_j^2 + \lambda\psi_j^2}=0$, we have setting $\bar{p}:=\mathrm{rank}(X)$:
\begin{align*}
\nu^*(\lambda)
= \frac{\sum_{j=1}^p \tilde{u}_j^2 \frac{\zeta_j^2}{\zeta_j^2 + \lambda\psi_j^2}}
{\sum_{j=1}^p \tilde{u}_j^2 \frac{\zeta_j^4}{\left(\zeta_j^2 + \lambda\psi_j^2\right)^2}}
= \frac{\sum_{j=1}^{\bar{p}} \tilde{u}_j^2 \frac{\zeta_j^2}{\zeta_j^2 + \lambda\psi_j^2}}
{\sum_{j=1}^{\bar{p}} \tilde{u}_j^2 \frac{\zeta_j^4}{\left(\zeta_j^2 + \lambda\psi_j^2\right)^2}}
\end{align*}
As $\gamma_j > 0$ for all $j \in \{1, \dots, \bar{p}\}$, the proof of the left inequality is analogous to the one with $\mathrm{rank}(X)=p$ replacing $p$ by $\bar{p}$.
In case of both, $K$ singular and $\mathrm{rank}(X)<p$, the same argumentation applies as in the separate cases.

\item This follows directly from $(i)$ with $\gamma_1 = \gamma_p = \gamma$.

\item We have
\begin{align*}
\lim_{\frac{\tilde{u}^2_k}{\sum_{j=1}^p \tilde{u}^2_j} \to 1} 
\sum_{j \in \{1,\dots, p\} \setminus \{k\} } \tilde{u}^2_j
= \lim_{\sum_{j=1}^p \tilde{u}^2_j \to \tilde{u}^2_k}
\sum_{j=1}^p \tilde{u}^2_j - \tilde{u}^2_k
=
\tilde{u}^2_k - \tilde{u}^2_k 
= 0 ,
\end{align*}
which implies with $\tilde{u}^2_j \geq 0$ that
\begin{align*}
\lim_{\frac{\tilde{u}^2_k}{\sum_{j=1}^p \tilde{u}^2_j} \to 1} \tilde{u}^2_j = 0 \, , \,\, j \in \{1, \dots, p\} \setminus \{k\}.
\end{align*}

For $\gamma_k> 0$ and therefore $\zeta_k> 0$, we then obtain based on \cref{daub:eq_opt_sl-lambda}
\begin{align*}
\lim_{\frac{\tilde{u}^2_k}{\sum_{j=1}^p \tilde{u}^2_j} \to 1} 
\nu^* (\lambda) 
&= \lim_{\frac{\tilde{u}^2_k}{\sum_{j=1}^p \tilde{u}^2_j} \to 1} 
\frac{\sum_{j=1}^p \tilde{u}_j^2 \frac{\zeta_j^2}{\zeta_j^2 + \lambda\psi_j^2}}
{\sum_{j=1}^p \tilde{u}_j^2 \frac{\zeta_j^4}{\left(\zeta_j^2 + \lambda\psi_j^2\right)^2}}
= \frac{\tilde{u}_k^2 \frac{\zeta_k^2}{\zeta_k^2 + \lambda\psi_k^2}}
{\tilde{u}_k^2 \frac{\zeta_k^4}{\left(\zeta_k^2 + \lambda\psi_k^2\right)^2}}
= \frac{1}{\frac{\zeta_k^2}{\zeta_k^2 + \lambda\psi_k^2}}
= 1 + \lambda \frac{\psi_k^2}{\zeta_k^2}.
\end{align*}

If $\psi_k>0$, this is equal to $1 + \frac{\lambda}{\gamma_k}$ and if $\psi_k=0$ it equals to 1, which is in line with the introduced conventions. 

\item For a positive definite $K$ with $L$ chosen accordingly, $\psi_j>0, j=1, \dots, p$ holds.
It then follows
\begin{align*}
\lim_{\lambda \to \infty} \nu^*(\lambda) 
= \lim_{\lambda \to \infty} \frac{\sum_{j=1}^p \tilde{u}_j^2 \frac{\zeta_j^2}{\zeta_j^2 + \lambda\psi_j^2}}
{\sum_{j=1}^p \tilde{u}_j^2 \frac{\zeta_j^4}{\left(\zeta_j^2 + \lambda\psi_j^2\right)^2}} 
= \lim_{\lambda \to \infty} \frac{\sum_{j=1}^p \tilde{u}_j^2 
\overbrace{
\frac{\lambda^2 \zeta_j^2}{\zeta_j^2 + \lambda\psi_j^2}
}^{\xrightarrow{\lambda \to \infty} \infty}
}
{\sum_{j=1}^p \tilde{u}_j^2 
\underbrace{
\frac{\lambda^2 \zeta_j^4}{\zeta_j^4 + 2\lambda \zeta_j^2 \psi_j^2 + \lambda^2 \psi_j^4}
}_{\xrightarrow{\lambda \to \infty} \frac{\zeta_j^4}{\psi_j^4}}
} = \infty.
\end{align*}

\item Let $\mathcal{J} := \{1, \dots, p\}$. If $K$ is singular, then there is at least one $\psi_j = 0$. 
If additionally $\sum_{j \in \tilde{\mathcal{J}}} \tilde{u}_j^2 > 0$ holds, we have:
\begin{align*}
\lim_{\lambda \to \infty} \nu^*(\lambda) 
&= \lim_{\lambda \to \infty} \frac{\sum_{j=1}^p \tilde{u}^2_j \frac{\zeta_j^2}{\zeta_j^2 + \lambda\psi_j^2}}
{\sum_{j=1}^p \tilde{u}^2_j \frac{\zeta_j^4}{\left(\zeta_j^2 + \lambda\psi_j^2\right)^2}} \\
&= \lim_{\lambda \to \infty} \frac{\sum_{j \in \mathcal{J} \setminus \tilde{\mathcal{J}}} \tilde{u}^2_j \frac{\zeta_j^2}{\zeta_j^2 + \lambda\psi_j^2}
+ \sum_{j \in \tilde{\mathcal{J}}} \tilde{u}^2_j \frac{\zeta_j^2}{\zeta_j^2 + \lambda\psi_j^2}}
{\sum_{j \in \mathcal{J} \setminus \tilde{\mathcal{J}}} \tilde{u}^2_j \frac{\zeta_j^4}{\left(\zeta_j^2 + \lambda\psi_j^2\right)^2}
+ \sum_{j \in \tilde{\mathcal{J}}} \tilde{u}^2_j \frac{\zeta_j^4}{\left(\zeta_j^2 + \lambda\psi_j^2\right)^2}} \\
&= \lim_{\lambda \to \infty} \frac{\sum_{j \in \mathcal{J} \setminus \tilde{\mathcal{J}}} 
\overbrace{
\tilde{u}^2_j \frac{\zeta_j^2}{\zeta_j^2 + \lambda\psi_j^2}
}^{\xrightarrow{\lambda \to \infty} 0}
+ \sum_{j \in \tilde{\mathcal{J}}} \tilde{u}^2_j}
{\sum_{j \in \mathcal{J} \setminus \tilde{\mathcal{J}}} 
\underbrace{
\tilde{u}^2_j \frac{\zeta_j^4}{\left(\zeta_j^2 + \lambda\psi_j^2\right)^2}
}_{\xrightarrow{\lambda \to \infty} 0}
+ \sum_{j \in \tilde{\mathcal{J}}} \tilde{u}^2_j} \\
&= \frac{\sum_{j \in \tilde{\mathcal{J}}} \tilde{u}^2_j}{\sum_{j \in \tilde{\mathcal{J}}} \tilde{u}^2_j} \\
&= 1
\end{align*}
\end{enumerate}
\end{proof}

\subsubsection{Proof of \Cref{daub:theorem_weakness_update_opt_sl}}
\label{daub:appdx_proof_theorem_weakness_update_opt_sl}

\WeaknessNuoptLambdaProps*

\begin{proof}
\item \begin{enumerate}[label=(\roman*)]
\setlength\itemsep{-0.05em}

\item Using the representation of $\mathcal{H}_\lambda$ from \cref{daub:eq_H-lambda} and the result for $\nu^*(\lambda)$ from \Cref{daub:theorem_nu_opt_lambda_properties} \textit{(ii)}, 
we obtain for the hat matrix of a boosting update with shrunk optimal step length in the case of equal generalized singular values:
\begin{align*}
\kappa \nu^* \mathcal{H}_\lambda
= \kappa\left(1 + \lambda \frac{\psi^2}{\zeta^2}\right) U \mathrm{diag}\left(\left(\frac{\zeta^2}{\zeta^2 + \lambda\psi^2}\right)_j\right) U^\top 
= \kappa U U^\top
\end{align*}
With $U^\top U = I_p$ then follows
\begin{align*}
\mathcal{W}(\kappa\nu^*\mathcal{H}_\lambda) &= \frac{1}{n} \Vert I_n - \kappa \nu^* \mathcal{H}_\lambda \Vert_F^2 
= \frac{1}{n} \Vert I_n - \kappa U U^\top \Vert_F^2 \\
&= \frac{1}{n} \mathrm{tr}((I_n - \kappa U U^\top)^\top (I_n - \kappa U U^\top)) \\
&= \frac{1}{n} \mathrm{tr}(I_n - \kappa U U^\top - \kappa U^\top U + \kappa^2 U^\top U U U^\top) \\
&= \frac{1}{n} \left( \mathrm{tr}(I_n) - 2 \kappa\mathrm{tr}(U^\top U) + \kappa^2 \mathrm{tr}(U^\top U) \right) \\
&=  1 - \frac{2\kappa}{n} p + \frac{\kappa^2}{n} p .
\end{align*}

\item Let $K$ be positive definite and $\mathrm{rank}(X)=p$.
Inserting the results from \Cref{daub:theorem_nu_opt_lambda_properties} \textit{(iii)} into the representation of $\mathcal{W}(\kappa\nu^*\mathcal{H}_\lambda)$ from \cref{daub:eq_weakness_bl} and setting $\nu=\kappa \nu^*$ we obtain:
\begin{align}
\lim_{\frac{\tilde{u}^2_k}{\sum_{j=1}^p \tilde{u}^2_j} \to 1} 
\mathcal{W}(\kappa\nu^*\mathcal{H}_\lambda) 
&= \lim_{\frac{\tilde{u}^2_k}{\sum_{j=1}^p \tilde{u}^2_j} \to 1} 
\frac{1}{n} \Vert I_n - \kappa\nu^* \mathcal{H}_\lambda \Vert_F^2 \nonumber \\
&= \lim_{\frac{\tilde{u}^2_k}{\sum_{j=1}^p \tilde{u}^2_j} \to 1} 
1 - \frac{2\kappa\nu^*}{n} \sum_{j=1}^p \frac{\zeta_j^2}{\zeta_j^2 + \lambda\psi_j^2}  + \frac{\kappa^2{\nu^*}^2}{n} \sum_{j=1}^p \frac{\zeta_j^4}{\left(\zeta_j^2 + \lambda\psi_j^2\right)^2} \label{daub:eq_weakness_bl_nu_opt} \\
&= \lim_{\frac{\tilde{u}^2_k}{\sum_{j=1}^p \tilde{u}^2_j} \to 1} 
1 - \frac{2\kappa\nu^*}{n} \sum_{j=1}^p \frac{1}{1 + \frac{\lambda}{\gamma_j}} + \frac{\kappa^2{\nu^*}^2}{n} \sum_{j=1}^p \frac{1}{\left(1 + \frac{\lambda}{\gamma_j}\right)^2}  \nonumber \\
&= 1 - \frac{2\kappa}{n} \sum_{j=1}^p \frac{1+\frac{\lambda}{\gamma_k}}{1 + \frac{\lambda}{\gamma_j}} + \frac{\kappa^2}{n} \sum_{j=1}^p \left(\frac{1+\frac{\lambda}{\gamma_k}}{1 + \frac{\lambda}{\gamma_j}}\right)^2 \nonumber
\end{align}
Since 
\begin{align*}
\frac{\partial}{\partial \lambda} \frac{1+\frac{\lambda}{\gamma_k}}{1+\frac{\lambda}{\gamma_j}} 
= \frac{\frac{1}{\gamma_k}\left(1+\frac{\lambda}{\gamma_j}\right) - \left(1+\frac{\lambda}{\gamma_k}\right)\frac{1}{\gamma_j}}{\left(1+\frac{\lambda}{\gamma_j} \right)^2}
= \frac{\frac{1}{\gamma_k} - \frac{1}{\gamma_j}}{\left(1+\frac{\lambda}{\gamma_j} \right)^2}
\end{align*}
holds, we have for the derivative with respect to $\lambda$:
\begin{align*}
\frac{\partial}{\partial \lambda} \lim_{\frac{\tilde{u}^2_k}{\sum_{j=1}^p \tilde{u}^2_j} \to 1} 
\mathcal{W}(\kappa\nu^*\mathcal{H}_\lambda) 
&=
- \frac{2\kappa}{n} \sum_{j=1}^p \frac{\frac{1}{\gamma_k} - \frac{1}{\gamma_j}}{\left(1+\frac{\lambda}{\gamma_j} \right)^2} + \frac{\kappa^2}{n} \sum_{j=1}^p 2 \frac{\frac{1}{\gamma_k} - \frac{1}{\gamma_j}}{\left(1+\frac{\lambda}{\gamma_j} \right)^2} \frac{1+\frac{\lambda}{\gamma_k}}{1 + \frac{\lambda}{\gamma_j}} \\
&= \frac{2\kappa}{n} \sum_{j=1}^p \frac{\frac{1}{\gamma_k} - \frac{1}{\gamma_j}}{\left(1+\frac{\lambda}{\gamma_j} \right)^2} 
\left(\kappa \frac{1+\frac{\lambda}{\gamma_k}}{1 + \frac{\lambda}{\gamma_j}} - 1\right) 
\end{align*}
For $k=1$ follows from $\gamma_1 \geq \gamma_j, j= 1, \dots, p$ that 
\begin{align*}
\frac{1}{\gamma_1} - \frac{1}{\gamma_j} \leq 0 
\quad \text{and} \quad
\frac{1+\frac{\lambda}{\gamma_1}}{1 + \frac{\lambda}{\gamma_j}} \leq 1
\end{align*}
holds. We therefore have with $\kappa < 1$
\begin{align*}
\frac{\partial}{\partial \lambda} \lim_{\frac{\tilde{u}^2_1}{\sum_{j=1}^p \tilde{u}^2_j} \to 1} 
\mathcal{W}(\kappa\nu^*\mathcal{H}_\lambda) 
&=
\frac{2\kappa}{n} \sum_{j=1}^p 
\underbrace{
\frac{\frac{1}{\gamma_1} - \frac{1}{\gamma_j}}{\left(1+\frac{\lambda}{\gamma_j} \right)^2} 
}_{\leq 0}
\underbrace{
\left(\kappa \frac{1+\frac{\lambda}{\gamma_1}}{1 + \frac{\lambda}{\gamma_j}} - 1\right)
}_{< 0} \geq 0,
\end{align*}
where the strict inequality holds if $\gamma_1 > \gamma_p$.
Similarly, for $k=p$ we have with $\gamma_1 \geq \gamma_j \geq \gamma_p > 0, j=1, \dots, p,$
\begin{align*}
\frac{1}{\gamma_p} - \frac{1}{\gamma_j} \geq 0
\quad \text{and} \quad
\frac{1+\frac{\lambda}{\gamma_p}}{1 + \frac{\lambda}{\gamma_j}} 
\leq 
\frac{1+\frac{\lambda}{\gamma_p}}{1 + \frac{\lambda}{\gamma_1}} 
=
\frac{\gamma_1}{\gamma_p} \frac{\gamma_p + \lambda}{\gamma_1 + \lambda}
\leq
\frac{\gamma_1}{\gamma_p}.
\end{align*}
For $\kappa \frac{\gamma_1}{\gamma_p} \leq 1$ follows
\begin{align*}
\frac{\partial}{\partial \lambda} \lim_{\frac{\tilde{u}^2_p}{\sum_{j=1}^p \tilde{u}^2_j} \to 1} 
\mathcal{W}(\kappa\nu^*\mathcal{H}_\lambda) 
&=
\frac{2\kappa}{n} \sum_{j=1}^p 
\underbrace{
\frac{\frac{1}{\gamma_p} - \frac{1}{\gamma_j}}{\left(1+\frac{\lambda}{\gamma_j} \right)^2} 
}_{\geq 0}
\underbrace{
\left(\kappa \frac{1+\frac{\lambda}{\gamma_p}}{1 + \frac{\lambda}{\gamma_j}} - 1\right)
}_{\leq 0} \leq 0,
\end{align*}
where the strict inequality holds if $\gamma_1 > \gamma_p$.

If $K$ is singular, $\tilde{\mathcal{J}} \neq \emptyset$ and we have
\begin{align*}
\lim_{\frac{\tilde{u}^2_k}{\sum_{j=1}^p \tilde{u}^2_j} \to 1} 
\mathcal{W}(\kappa\nu^*\mathcal{H}_\lambda) 
&= \lim_{\frac{\tilde{u}^2_k}{\sum_{j=1}^p \tilde{u}^2_j} \to 1} 
\frac{1}{n} \Vert I_n - \kappa\nu^* \mathcal{H}_\lambda \Vert_F^2  \\
&= \lim_{\frac{\tilde{u}^2_k}{\sum_{j=1}^p \tilde{u}^2_j} \to 1} 
1 - \frac{2\kappa\nu^*}{n} \sum_{j=1}^p \frac{\zeta_j^2}{\zeta_j^2 + \lambda\psi_j^2}  + \frac{\kappa^2{\nu^*}^2}{n} \sum_{j=1}^p \frac{\zeta_j^4}{\left(\zeta_j^2 + \lambda\psi_j^2\right)^2} \\
&= \lim_{\frac{\tilde{u}^2_k}{\sum_{j=1}^p \tilde{u}^2_j} \to 1} 
1 - \frac{2\kappa\nu^*}{n} 
\left(\sum_{j \in \mathcal{J} \setminus \tilde{\mathcal{J}}} \frac{\zeta_j^2}{\zeta_j^2 + \lambda\psi_j^2}  
+ \sum_{j \in \tilde{\mathcal{J}}} \frac{\zeta_j^2}{\zeta_j^2 + \lambda\psi_j^2}\right)\\
&\hspace*{5em}+ \frac{\kappa^2{\nu^*}^2}{n} 
\left( \sum_{j \in \mathcal{J} \setminus \tilde{\mathcal{J}}} \frac{\zeta_j^4}{\left(\zeta_j^2 + \lambda\psi_j^2\right)^2}
+ \sum_{j \in \tilde{\mathcal{J}}} \frac{\zeta_j^4}{\left(\zeta_j^2 + \lambda\psi_j^2\right)^2} \right)\\
&= \lim_{\frac{\tilde{u}^2_k}{\sum_{j=1}^p \tilde{u}^2_j} \to 1} 
1 - \frac{2\kappa\nu^*}{n} 
\left(\sum_{j \in \mathcal{J} \setminus \tilde{\mathcal{J}}} \frac{1}{1 + \frac{\lambda}{\gamma_j}}
+ \vert \tilde{\mathcal{J}} \vert \right) \\
&\hspace*{10em}+ \frac{\kappa^2{\nu^*}^2}{n} 
\left( \sum_{j \in \mathcal{J} \setminus \tilde{\mathcal{J}}} \frac{1}{\left(1 + \frac{\lambda}{\gamma_j}\right)^2} 
+\vert \tilde{\mathcal{J}} \vert \right)
\end{align*}

As for a singular $K$ with the ordering $\psi_1 = 0$ holds and therefore $\lim_{\frac{\tilde{u}^2_1}{\sum_{j=1}^p \tilde{u}^2_j} \to 1} \nu^* = 1$, follows
\begin{align*}
\lim_{\frac{\tilde{u}^2_1}{\sum_{j=1}^p \tilde{u}^2_j} \to 1} 
\mathcal{W}(\kappa\nu^*\mathcal{H}_\lambda) 
&= 1 - \frac{2\kappa}{n} 
\left(\sum_{j \in \mathcal{J} \setminus \tilde{\mathcal{J}}} \frac{1}{1 + \frac{\lambda}{\gamma_j}}
+ \vert \tilde{\mathcal{J}} \vert \right) 
+ \frac{\kappa^2}{n} 
\left( \sum_{j \in \mathcal{J} \setminus \tilde{\mathcal{J}}} \frac{1}{\left(1 + \frac{\lambda}{\gamma_j}\right)^2}
+ \vert \tilde{\mathcal{J}} \vert \right).
\end{align*}
With $\frac{\lambda}{\gamma_j}\geq 0$ and $\frac{1}{\gamma_j}>0$ for all $j \in \mathcal{J} \setminus \tilde{\mathcal{J}}$ this yields
\begin{align*}
\frac{\partial}{\partial \lambda} \lim_{\frac{\tilde{u}^2_1}{\sum_{j=1}^p \tilde{u}^2_j} \to 1} 
\mathcal{W}(\kappa\nu^*\mathcal{H}_\lambda) 
&=
- \frac{2\kappa}{n} \sum_{j \in \mathcal{J} \setminus \tilde{\mathcal{J}}} \frac{- \frac{1}{\gamma_j}}{\left(1+\frac{\lambda}{\gamma_j} \right)^2}
+ \frac{\kappa^2}{n} \sum_{j \in \mathcal{J} \setminus \tilde{\mathcal{J}}} \frac{- 2\frac{1}{\gamma_j}}{\left(1+\frac{\lambda}{\gamma_j} \right)^3}  \\
&= \frac{2\kappa}{n} \sum_{j \in \mathcal{J} \setminus \tilde{\mathcal{J}}} 
\underbrace{
\frac{\frac{1}{\gamma_j}}{\left(1+\frac{\lambda}{\gamma_j} \right)^2}
}_{> 0}
\underbrace{
\big(1 - 
\underbrace{
\kappa
}_{<1}
\underbrace{
\frac{1}{1 + \frac{\lambda}{\gamma_j}}
}_{\leq 1}
\big)
}_{> 0}
> 0.
\end{align*}
Note that with $\mathrm{rank}(X)=p$, $\kappa \frac{\gamma_1}{\gamma_p} \leq 1$ implies that $K$ is positive definite.
So for the second statement there is no need to consider the special case of $K$ singular.

\noindent If $\mathrm{rank}(X)<p$, the summands indexed by $j:\zeta_j = 0$ equal 0 and drop out. 
Since $\gamma_1 > \gamma_r$, $r=\mathrm{rank}(X)$ the sum is not empty.
The remaining proof holds analogously.

\item We insert the representation of an optimal step length from \cref{daub:eq_opt_sl-lambda} in \cref{daub:eq_weakness_bl_nu_opt}.
For the weakness $\mathcal{W}$ of an update with shrunk optimal step lengths then holds:
\begin{align*}
\mathcal{W}&(\kappa\nu^*\mathcal{H}_\lambda) 
= \frac{1}{n} \Vert I_n - \kappa\nu^* \mathcal{H}_\lambda \Vert_F^2 \\
&=  1 - \frac{2\kappa\nu^*}{n} \left( \sum_{j=1}^p \frac{\zeta_j^2}{\zeta_j^2 + \lambda\psi_j^2} \right) + \frac{\kappa^2{\nu^*}^2}{n} \left( \sum_{j=1}^p \frac{\zeta_j^4}{\left(\zeta_j^2 + \lambda\psi_j^2\right)^2} \right)  \\
&=  1 - \frac{2\kappa}{n} 
\frac{\sum_{j=1}^p \tilde{u}_j^2 \frac{\zeta_j^2}{\zeta_j^2 + \lambda\psi_j^2}}
{\sum_{j=1}^p \tilde{u}_j^2 \frac{\zeta_j^4}{\left(\zeta_j^2 + \lambda\psi_j^2\right)^2}}
\left( \sum_{j=1}^p \frac{\zeta_j^2}{\zeta_j^2 + \lambda\psi_j^2} \right)
+ \frac{\kappa^2}{n} \left(
\frac{\sum_{j=1}^p \tilde{u}_j^2 \frac{\zeta_j^2}{\zeta_j^2 + \lambda\psi_j^2}}
{\sum_{j=1}^p \tilde{u}_j^2 \frac{\zeta_j^4}{\left(\zeta_j^2 + \lambda\psi_j^2\right)^2}}
\right)^2 \left( \sum_{j=1}^p \frac{\zeta_j^4}{\left(\zeta_j^2 + \lambda\psi_j^2\right)^2} \right) \\
&=  1 - \frac{2\kappa}{n} 
\frac{\sum_{j=1}^p \tilde{u}_j^2 \frac{\zeta_j^2}{\zeta_j^2 + \lambda\psi_j^2} 
\left( \sum_{l=1}^p \frac{\zeta_l^2}{\zeta_l^2 + \lambda\psi_l^2} \right)}
{\sum_{j=1}^p \tilde{u}_j^2 \frac{\zeta_j^4}{\left(\zeta_j^2 + \lambda\psi_j^2\right)^2}} 
+ \frac{\kappa^2}{n} \left(
\frac{\sum_{j=1}^p \tilde{u}_j^2 \frac{\zeta_j^2}{\zeta_j^2 + \lambda\psi_j^2} 
\sqrt{\sum_{l=1}^p \frac{\zeta_l^4}{\left(\zeta_l^2 + \lambda\psi_l^2\right)^2}}}
{\sum_{j=1}^p \tilde{u}_j^2 \frac{\zeta_j^4}{\left(\zeta_j^2 + \lambda\psi_j^2\right)^2}}
\right)^2 \\
&=  1 - \frac{2\kappa}{n} 
\frac{\sum_{j=1}^p \sum_{l=1}^p \tilde{u}_j^2 \frac{\zeta_j^2 \zeta_l^2}
{\left(\zeta_j^2 + \lambda\psi_j^2\right) \left( \zeta_l^2 + \lambda\psi_l^2\right)}}
{\sum_{j=1}^p \tilde{u}_j^2 \frac{\zeta_j^4}{\left(\zeta_j^2 + \lambda\psi_j^2\right)^2}} 
+ \frac{\kappa^2}{n} \left(
\frac{\sum_{j=1}^p \tilde{u}_j^2 \sqrt{\sum_{l=1}^p \frac{\zeta_j^4 \zeta_l^4}{\left(\zeta_j^2 + \lambda\psi_j^2\right)^2 \left(\zeta_l^2 + \lambda\psi_l^2\right)^2}}} 
{\sum_{j=1}^p \tilde{u}_j^2 \frac{\zeta_j^4}{\left(\zeta_j^2 + \lambda\psi_j^2\right)^2}}
\right)^2 . 
\end{align*}
For the limit $\lim_{\lambda \to \infty}$ follows
\begin{align}
\lim_{\lambda \to \infty} &\mathcal{W}(\kappa\nu^*\mathcal{H}_\lambda) 
= \lim_{\lambda \to \infty} \frac{1}{n} \Vert I_n - \kappa\nu^* \mathcal{H}_\lambda \Vert_F^2 \nonumber \\
&= \lim_{\lambda \to \infty} 
1 - \frac{2\kappa}{n} 
\frac{\sum_{j=1}^p \sum_{l=1}^p \tilde{u}_j^2 
\overbrace{
\frac{\lambda^2 \zeta_j^2 \zeta_l^2}
{\left(\zeta_j^2 + \lambda\psi_j^2\right) \left( \zeta_l^2 + \lambda\psi_l^2\right)}
}^{\xrightarrow{\lambda \to \infty} \frac{\zeta_j^2 \zeta_l^2}{\psi_j^2 \psi_l^2}}
}
{\sum_{j=1}^p \tilde{u}_j^2 
\underbrace{
\frac{\lambda^2\zeta_j^4}{\left(\zeta_j^2 + \lambda\psi_j^2\right)^2}
}_{\xrightarrow{\lambda \to \infty} \frac{\zeta_j^4}{\psi_j^4}} 
} \nonumber \\
&\hspace*{5em}+ \frac{\kappa^2}{n} \Bigg(
\frac{\sum_{j=1}^p \tilde{u}_j^2 
\overbrace{
\sqrt{\sum_{l=1}^p \frac{\lambda^4 \zeta_j^4 \zeta_l^4}{\left(\zeta_j^2 + \lambda\psi_j^2\right)^2 \left(\zeta_l^2 + \lambda\psi_l^2\right)^2}}
}^{\xrightarrow{\lambda \to \infty} \sqrt{\sum_{l=1}^p \frac{\zeta_j^4 \zeta_l^4}{\psi_j^4 \psi_l^4}}}
} 
{\sum_{j=1}^p \tilde{u}_j^2 
\underbrace{
\frac{\lambda^2 \zeta_j^4}{\left(\zeta_j^2 + \lambda\psi_j^2\right)^2}
}_{\xrightarrow{\lambda \to \infty} \frac{\zeta_j^4}{\psi_j^4}} 
}
\Bigg)^2 \nonumber \\
&= 1 - \frac{2\kappa}{n} 
\frac{\sum_{j=1}^p \sum_{l=1}^p \tilde{u}_j^2 \frac{\zeta_j^2 \zeta_l^2}{\psi_j^2 \psi_l^2}}
{\sum_{j=1}^p \tilde{u}_j^2 \frac{\zeta_j^4}{\psi_j^4}} 
+ \frac{\kappa^2}{n} \Bigg(
\frac{\sum_{j=1}^p \tilde{u}_j^2 \sqrt{\sum_{l=1}^p \frac{\zeta_j^4 \zeta_l^4}{\psi_j^4 \psi_l^4}}} 
{\sum_{j=1}^p \tilde{u}_j^2 \frac{\zeta_j^4}{\psi_j^4}}
\Bigg)^2 \nonumber \\
&= 1 - \frac{2\kappa}{n} 
\frac{\sum_{j=1}^p \tilde{u}_j^2 \frac{\zeta_j^2}{\psi_j^2}}
{\sum_{j=1}^p \tilde{u}_j^2 \frac{\zeta_j^4}{\psi_j^4}} 
\sum_{j=1}^p \frac{\zeta_j^2}{\psi_j^2} 
+ \frac{\kappa^2}{n} \left(
\frac{\sum_{j=1}^p \tilde{u}_j^2 \frac{\zeta_j^2}{\psi_j^2}} 
{\sum_{j=1}^p \tilde{u}_j^2 \frac{\zeta_j^4}{\psi_j^4}}
\right)^2 
\sum_{j=1}^p \frac{\zeta_j^4}{\psi_j^4} \nonumber \\
&= 1 - \frac{\kappa}{n}
\frac{\sum_{j=1}^p \tilde{u}_j^2 \frac{\zeta_j^2}{\psi_j^2}}
{\sum_{j=1}^p \tilde{u}_j^2 \frac{\zeta_j^4}{\psi_j^4}} 
\left(
2 \sum_{j=1}^p \frac{\zeta_j^2}{\psi_j^2} 
- \kappa 
\frac{\sum_{j=1}^p \tilde{u}_j^2 \frac{\zeta_j^2}{\psi_j^2}} 
{\sum_{j=1}^p \tilde{u}_j^2 \frac{\zeta_j^4}{\psi_j^4}}
\sum_{j=1}^p \frac{\zeta_j^4}{\psi_j^4}
\right) \label{daub:eq_weakness_bl_nu_opt_approx}
\end{align}

With $\kappa \frac{\gamma_1}{\gamma_p} < 2$ and using $\sum_{j=1}^p \frac{\zeta_j^4}{\psi_j^4} \leq \max_l \left(\frac{\zeta_l^2}{\psi_l^2}\right) \sum_{j=1}^p \frac{\zeta_j^2}{\psi_j^2} = \gamma_1 \sum_{j=1}^p \frac{\zeta_j^2}{\psi_j^2}$ as well as 
$\sum_{j=1}^p \tilde{u}_j^2 \frac{\zeta_j^4}{\psi_j^4} \geq \min_l \left(\frac{\zeta_l^2}{\psi_l^2}\right) \sum_{j=1}^p \tilde{u}_j^2 \frac{\zeta_j^2}{\psi_j^2} = \gamma_p \sum_{j=1}^p \tilde{u}_j^2 \frac{\zeta_j^2}{\psi_j^2}$ we furthermore have
\begin{align}
&\kappa \frac{\sum_{j=1}^p \tilde{u}_j^2 \frac{\zeta_j^2}{\psi_j^2}} 
{\sum_{j=1}^p \tilde{u}_j^2 \frac{\zeta_j^4}{\psi_j^4}}
\sum_{j=1}^p \frac{\zeta_j^4}{\psi_j^4}
\leq 
\kappa \frac{\sum_{j=1}^p \tilde{u}_j^2 \frac{\zeta_j^2}{\psi_j^2}}
{\gamma_p  \sum_{j=1}^p \tilde{u}_j^2 \frac{\zeta_j^2}{\psi_j^2}} 
\gamma_1 \sum_{j=1}^p \frac{\zeta_j^2}{\psi_j^2}
= \kappa \frac{\gamma_1}{\gamma_p} \sum_{j=1}^p \frac{\zeta_j^2}{\psi_j^2}
< 2 \sum_{j=1}^p \frac{\zeta_j^2}{\psi_j^2} .
\label{daub:eq_weakness_bl_nu_opt_approx_limit}
\end{align}
Inserting \cref{daub:eq_weakness_bl_nu_opt_approx_limit} into \cref{daub:eq_weakness_bl_nu_opt_approx} yields $\lim_{\lambda \to \infty} \mathcal{W}(\kappa\nu^*\mathcal{H}_\lambda) < 1$.

\item Let $\mathcal{J} := \{1, \dots, p\}$ and $\tilde{\mathcal{J}} := \{j \in \mathcal{J}: \psi_j = 0\}$.
If $K$ is singular, $\lim_{\lambda \to \infty} \nu^*(\lambda) = 1$ holds according to \Cref{daub:theorem_nu_opt_lambda_properties} \textit{(iv)}. 
For $\mathcal{W}(\kappa\nu^*\mathcal{H}_\lambda)$ therefore follows analogously to the fixed step length case
\begin{align*}
\lim_{\lambda \to \infty} &\mathcal{W}(\kappa\nu^*\mathcal{H}_\lambda) 
= \lim_{\lambda \to \infty} \frac{1}{n} \Vert I_n - \kappa\nu^* \mathcal{H}_\lambda \Vert_F^2  \\
&= \lim_{\lambda \to \infty} \Bigg( 1 - 
\underbrace{
\frac{2\kappa\nu^*}{n} 
}_{\xrightarrow{\lambda \to \infty} \frac{2\kappa}{n} }
\Bigg( 
\sum_{j \in \mathcal{J} \setminus \tilde{\mathcal{J}}}
\underbrace{
\frac{\zeta_j^2}{\zeta_j^2 + \lambda\psi_j^2}
}_{\xrightarrow{\lambda \to \infty} 0}
+
\sum_{j \in \tilde{\mathcal{J}}}
\underbrace{
\frac{\zeta_j^2}{\zeta_j^2 + \lambda\psi_j^2}
}_{=1}
\Bigg) \\
&\hspace{5em}+ 
\underbrace{
\frac{\kappa^2{\nu^*}^2}{n} 
}_{\xrightarrow{\lambda \to \infty} \frac{\kappa^2}{n} }
\Bigg( 
\sum_{j \in \mathcal{J} \setminus \tilde{\mathcal{J}}}
\underbrace{
\frac{\zeta_j^4}{\left(\zeta_j^2 + \lambda\psi_j^2\right)^2} 
}_{\xrightarrow{\lambda \to \infty} 0}
+
\sum_{j \in \tilde{\mathcal{J}}}
\underbrace{
\frac{\zeta_j^4}{\left(\zeta_j^2 + \lambda\psi_j^2\right)^2} 
}_{=1}
\Bigg) \Bigg) \\
&= 1 - \frac{2\kappa}{n} \vert \tilde{\mathcal{J}} \vert
+ \frac{\kappa^2}{n} \vert \tilde{\mathcal{J}} \vert \\
&= 1 - \frac{\vert \tilde{\mathcal{J}} \vert}{n} \kappa (2 - \kappa) \\
&< 1.
\end{align*}

\end{enumerate}

\end{proof}

\subsubsection{Proof of \Cref{daub:remark_mstop_lambda_opt}}
\label{daub:appdx_proof_remark_mstop_lambda_opt}

\MstopNuoptLambda*

\begin{proof}
\item \begin{enumerate}[label=(\roman*)]
\setlength\itemsep{-0.05em}

\item This follows directly from the assumption together with \cref{daub:eq_Bm_opt}.
Since $\mathcal{B}_m(\lambda)$ is the same for all $\lambda \in \mathbb{R}^+_0$, a stopping criterion that depends on the iteration only through the current model yields the same stopping iteration for all $\lambda$.

\item If $K$ is positive definite, $\psi_j>0$ holds for all $j \in \{1, \dots, J\}$ and we have
\begin{align*}
\lim_{\lambda \to \infty} \kappa \nu^{*[m]} \mathcal{H}_\lambda
&= \lim_{\lambda \to \infty} \kappa \frac{{u^{[m]}}^\top U \mathrm{diag}\left(\left(\frac{\zeta_j^2}{\zeta_j^2 + \lambda\psi_j^2}\right)_j\right) U^\top  u^{[m]}}
{{u^{[m]}}^\top U \mathrm{diag}\left(\left(\frac{\zeta_j^4}{\left(\zeta_j^2 + \lambda\psi_j^2\right)^2}\right)_j\right) U^\top  u^{[m]}}  
U \mathrm{diag}\left(\left(\frac{\zeta_j^2}{\zeta_j^2 + \lambda\psi_j^2}\right)_j\right) U^\top \\
&= \lim_{\lambda \to \infty} \kappa \frac{\lambda {u^{[m]}}^\top U \mathrm{diag}\left(\left(\frac{\zeta_j^2}{\zeta_j^2 + \lambda\psi_j^2}\right)_j\right) U^\top  u^{[m]}}
{\lambda^2 {u^{[m]}}^\top U \mathrm{diag}\left(\left(\frac{\zeta_j^4}{\left(\zeta_j^2 + \lambda\psi_j^2\right)^2}\right)_j\right) U^\top  u^{[m]}}  
\lambda U \mathrm{diag}\left(\left(\frac{\zeta_j^2}{\zeta_j^2 + \lambda\psi_j^2}\right)_j\right) U^\top \\
&= \lim_{\lambda \to \infty} \kappa \frac{{u^{[m]}}^\top U \mathrm{diag}\Bigg(\Bigg(
\overbrace{
\frac{\lambda\zeta_j^2}{\zeta_j^2 + \lambda\psi_j^2}
}^{\xrightarrow{\lambda \to \infty} \frac{\zeta_j^2}{\psi_j^2}}
\Bigg)_j\Bigg) U^\top  u^{[m]}}
{{u^{[m]}}^\top U \mathrm{diag}\Bigg(\Bigg(
\underbrace{
\frac{\lambda^2 \zeta_j^4}{\left(\zeta_j^2 + \lambda\psi_j^2\right)^2}
}_{\xrightarrow{\lambda \to \infty} \frac{\zeta_j^4}{\psi_j^4}}
\Bigg)_j\Bigg) U^\top  u^{[m]}}  
U \mathrm{diag}\Bigg(\Bigg(
\underbrace{
\frac{\lambda \zeta_j^2}{\zeta_j^2 + \lambda\psi_j^2}
}_{\xrightarrow{\lambda \to \infty} \frac{\zeta_j^2}{\psi_j^2}}
\Bigg)_j\Bigg) U^\top \\
&= \kappa 
\frac{{u^{[m]}}^\top U \mathrm{diag}\left(\left(\frac{\zeta_j^2}{\psi_j^2}\right)_j\right) U^\top  u^{[m]}}
{{u^{[m]}}^\top U \mathrm{diag}\left(\left(\frac{\zeta_j^4}{\psi_j^4}\right)_j\right) U^\top  u^{[m]}}  
U \mathrm{diag}\left(\left(\frac{\zeta_j^2}{\psi_j^2}\right)_j\right) U^\top \\
&= \kappa 
\frac{{u^{[m]}}^\top U \mathrm{diag}\left(\left(\gamma_j\right)_j\right) U^\top  u^{[m]}}
{{u^{[m]}}^\top U \mathrm{diag}\left(\left(\gamma_j^2\right)_j\right) U^\top  u^{[m]}}  
U \mathrm{diag}\left(\left(\gamma_j\right)_j\right) U^\top.
\end{align*}

Since $\gamma_j = \frac{\zeta_j^2}{\psi_j^2} \geq 0$ for all $j \in \{1, \dots, p\}$, $\gamma_j = \frac{\zeta_j^2}{\psi_j^2} > 0$ holds for at least one $j \in \{1, \dots, p\}$ as $X$ is non-zero and $\mathcal{H}_\lambda u^{[m]} \neq 0$, for the quadratic forms holds
\begin{align*}
{u^{[m]}}^\top U \mathrm{diag}\left(\left(\gamma_j\right)_j\right) U^\top  u^{[m]} > 0
\quad \text{and} \quad
{u^{[m]}}^\top U \mathrm{diag}\left(\left(\gamma_j^2\right)_j\right) U^\top  u^{[m]} >0,
\end{align*}
and 
\begin{align*}
U \mathrm{diag}\left(\left(\gamma_j\right)_j\right) U^\top \neq 0.
\end{align*}
This implies
\begin{align*}
\lim_{\lambda \to \infty} \kappa \nu^{*[m]} \mathcal{H}_\lambda 
= \kappa 
\frac{{u^{[m]}}^\top U \mathrm{diag}\left(\left(\gamma_j\right)_j\right) U^\top  u^{[m]}}
{{u^{[m]}}^\top U \mathrm{diag}\left(\left(\gamma_j^2\right)_j\right) U^\top  u^{[m]}}  
U \mathrm{diag}\left(\left(\gamma_j\right)_j\right) U^\top
\neq 0.
\end{align*}

For every $l \in \{1, \dots m\}$ follows
\begin{align*}
\lim_{\lambda \to \infty} \left( I - \kappa \nu^{*[l]} \mathcal{H}_\lambda \right) \neq I
\end{align*}
so that $\mathcal{B}_m(\lambda) = I - \prod_{l=1}^m \left(I - \kappa \nu^{*[l]} \mathcal{H}_\lambda\right) \neq 0$.

Based on the same reasoning as in part \textit{(i)} follows from $\mathcal{B}_m(\lambda)$ being non-zero and independent of $\lambda$ for large $\lambda$ values that a stopping iteration obtained by a criterion which only depends on the iteration through the current model is approximately independent for large $\lambda$ values. 

\end{enumerate}
\end{proof}
\newpage

\section{Additional Results of the Illustration}

\subsection{Simulated Data}
\label{daub:appx_simus}

\subsubsection{Linear Gaussian Setting}
\label{daub:appx_simus_gaussian}

\begin{figure}[!ht]
    \centering
    \includegraphics[width=\textwidth]{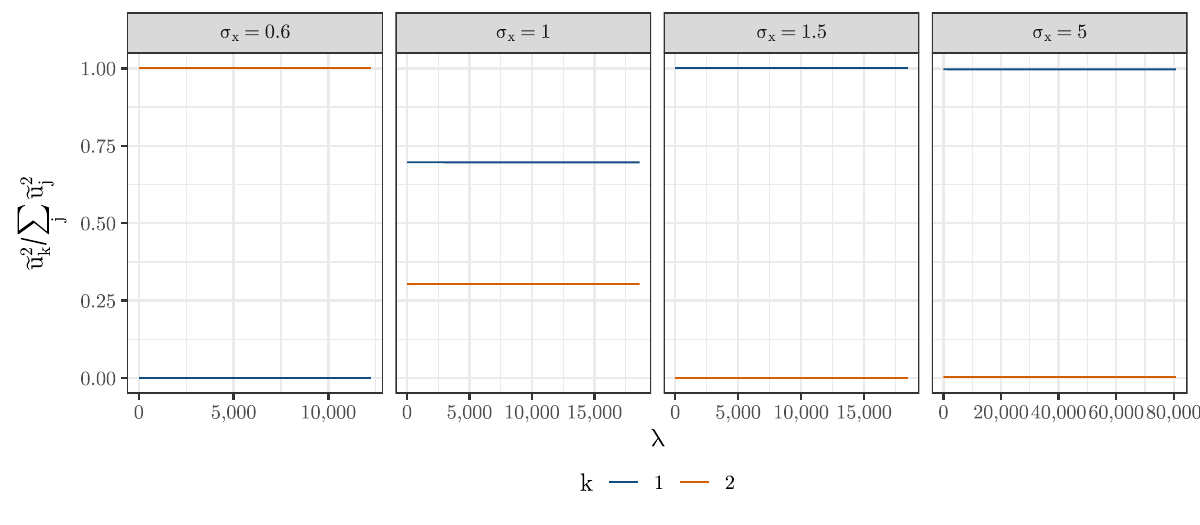}
        \caption{Weights $\tilde{u}_k^2$ from \cref{daub:eq_opt_sl-lambda} normalized by their total sum and averaged over the first five iterations of a boosting run with varying penalty parameter $\lambda$ for different spectral directions $k$ (colors) in the simulation setting with a linear effect of a Gaussian covariate with varying standard deviation (columns).}
    \label{daub:fig_simu_norm_u2share_at_start_opt}
\end{figure}

\begin{figure}[!ht]
    \centering
    \includegraphics[width=\textwidth]{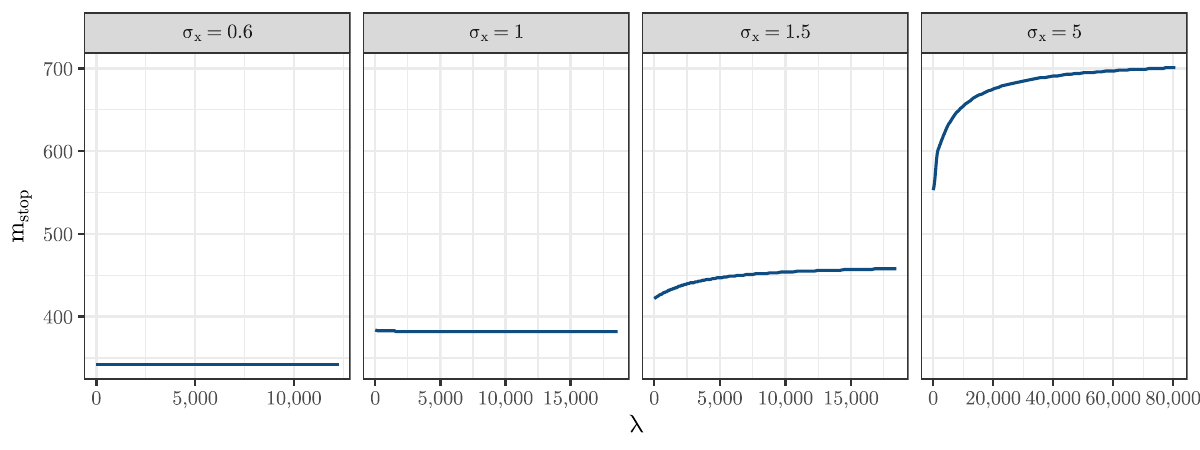}
    \caption{Stopping iterations obtained via robust 10-fold cross-validation of boosting runs with shrunk optimal step lengths and varying penalty parameter $\lambda$ in the simulation setting with a linear effect of a Gaussian covariate with varying standard deviation (columns).}
    \label{daub:fig_simu_norm_mstop_opt}
\end{figure}

\begin{figure}[!ht]
    \centering
    \includegraphics[width=0.9\textwidth]{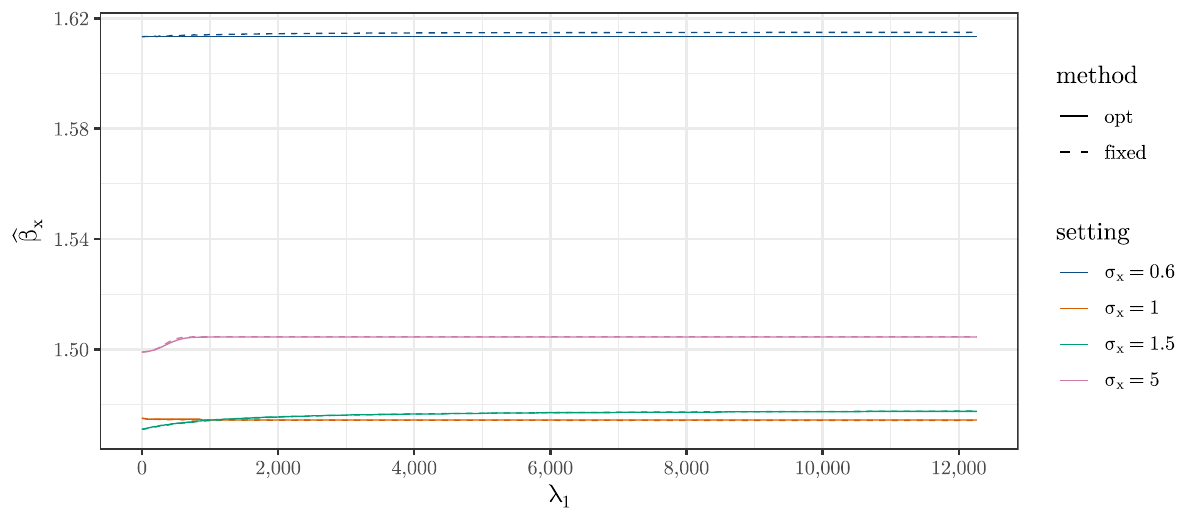}
    \caption{Coefficient estimates in the simulation setting with a linear effect of a Gaussian covariate with varying standard deviation (color) for a varying penalty parameter $\lambda$ and the two step length methods (line type). The different $\lambda$ ranges are standardized to the range of the setting $\sigma_x = 0.6$, i.e., of $\lambda_1$, for better interpretability.
    For approximately equal coefficient estimates, the solid and dashed lines overlap.}
    \label{daub:fig_simu_norm_beta_mstop}
\end{figure}

\begin{figure}[!ht]
    \centering
    \includegraphics[width=\textwidth]{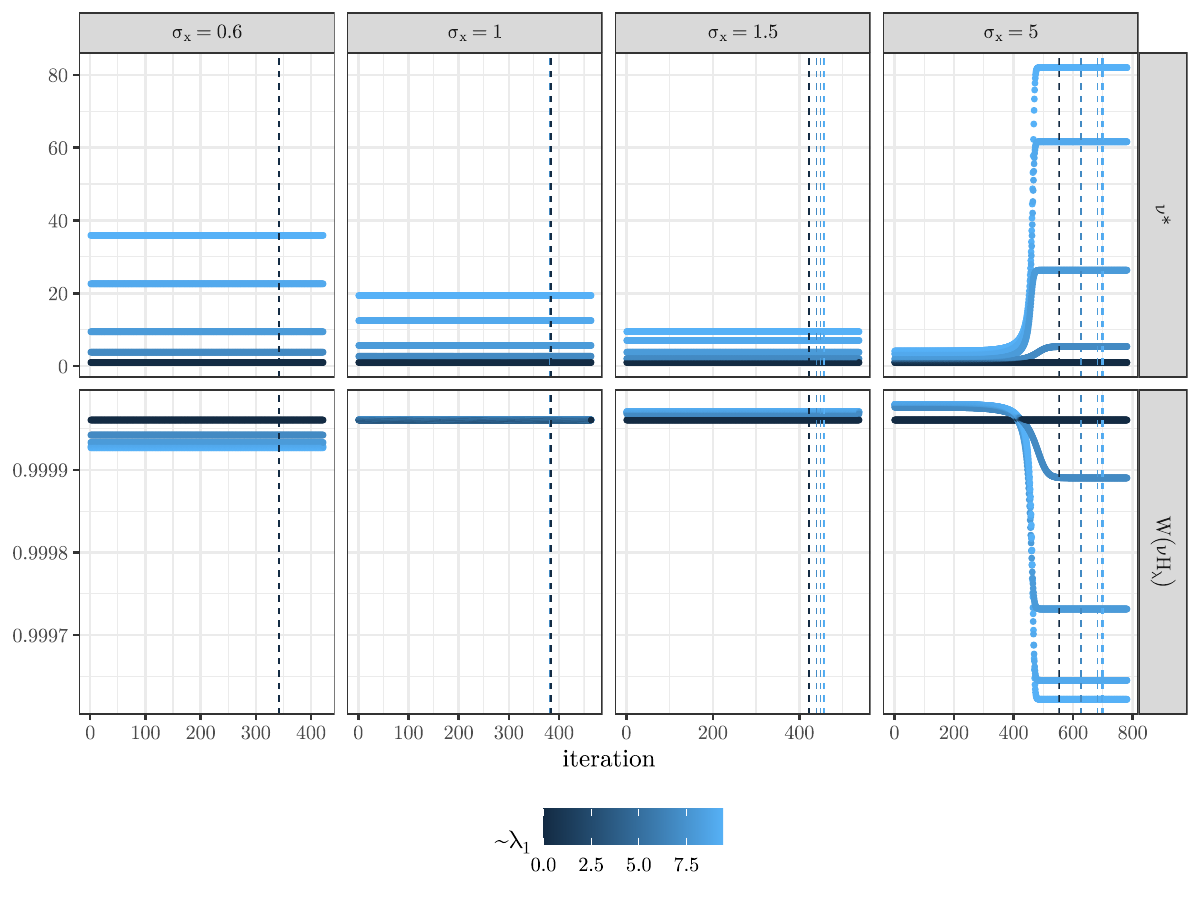}
    \caption{Optimal step lengths (top row) and weakness of the updates (bottom row) over a whole boosting run for selected penalty parameter values $\lambda$ (color) in the simulation setting with a linear effect of a Gaussian covariate with varying standard deviation (columns). The dashed vertical lines represent the stopping iterations obtained via robust 10-fold cross-validation and the different $\lambda$ ranges are standardized to the range of the setting $\sigma_x = 0.6$, i.e., of $\lambda_1$, for better interpretability.}
    \label{daub:fig_simu_norm_sl_weakness_selcted_runs}
\end{figure}

\begin{figure}[!ht]
    \centering
    \includegraphics[width=\textwidth]{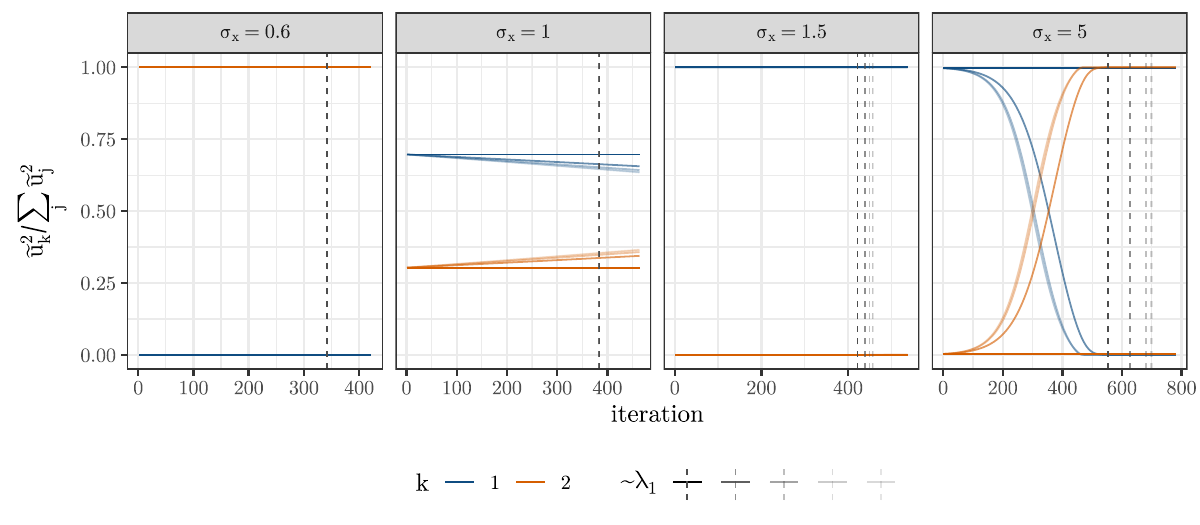}
    \caption{
     Weights $\tilde{u}_k^2$ from \cref{daub:eq_opt_sl-lambda} normalized by their total sum over a whole boosting run for selected penalty parameter values $\lambda$ (opacity) and different spectral directions $k$ (color) in the simulation setting with a linear effect of a Gaussian covariate with varying standard deviation (columns). The dashed vertical lines represent the stopping iterations obtained via robust 10-fold cross-validation and the different $\lambda$ ranges are standardized to the range of the setting $\sigma_x = 0.6$, i.e., of $\lambda_1$, for better interpretability.}
    \label{daub:fig_simu_norm_u2share_selcted_runs_opt}
\end{figure}

\clearpage

\subsubsection{Binary, Categorical, Smooth and Spatial Settings}
\label{daub:appx_simus_otherbl}

\begin{figure}[!ht]
    \centering
    \includegraphics[width=\textwidth]{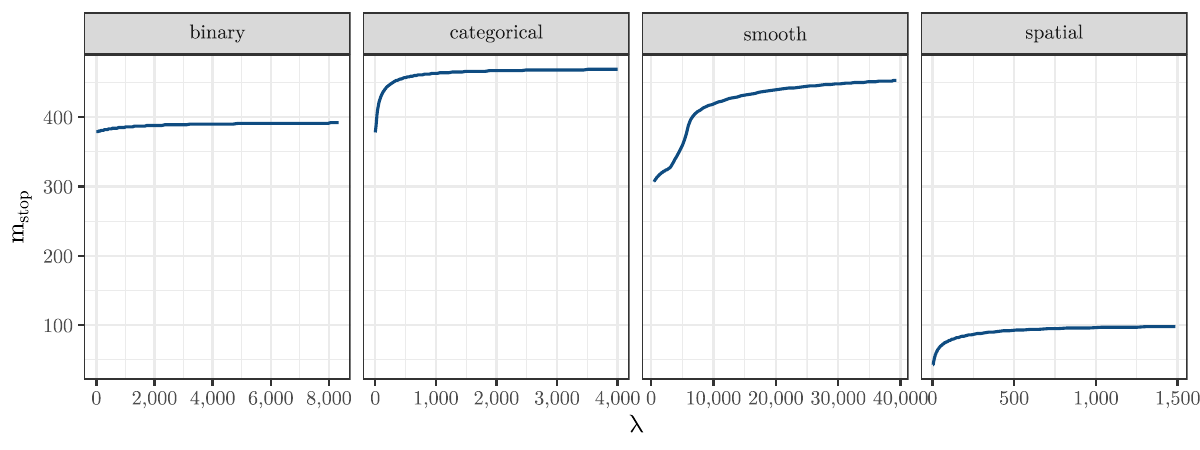}
    \caption{Stopping iterations obtained via robust 10-fold cross-validation of boosting runs with shrunk optimal step lengths and varying penalty parameter $\lambda$ in different simulation settings (columns).}
    \label{daub:fig_simu_variousbl_mstop_opt}
\end{figure}

\begin{figure}[!ht]
    \centering
    \includegraphics[width=0.9\textwidth]{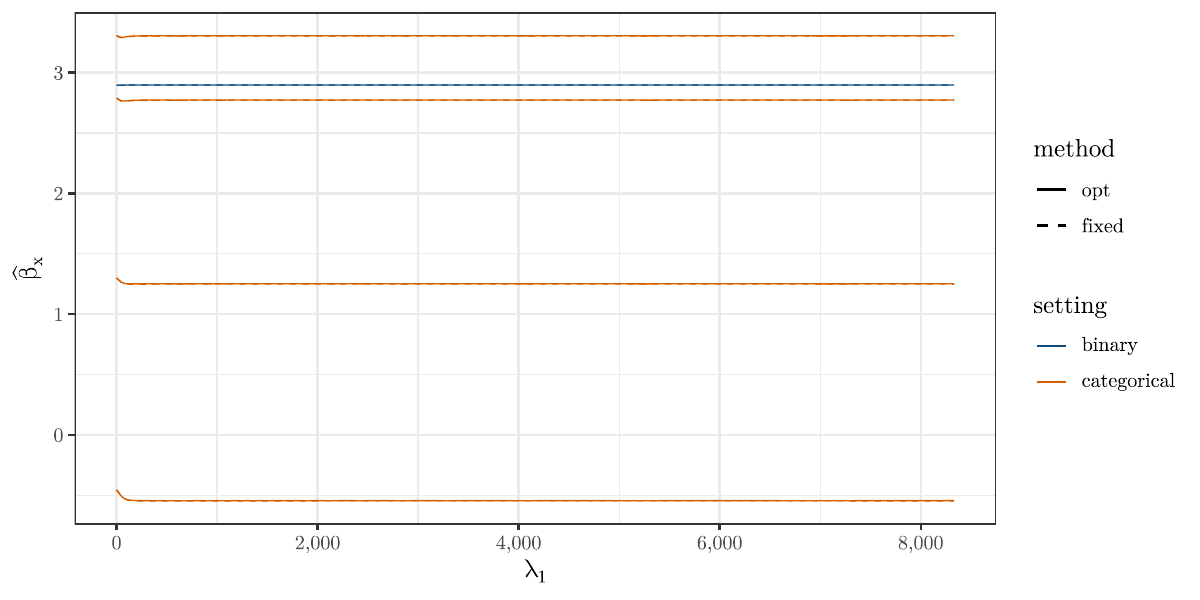}
    \caption{Coefficient estimates in the setting with a binary and a categorical covariate (colors) for a varying penalty parameter $\lambda$ and the two step length methods (line type). The different $\lambda$ ranges are standardized to the range of the binary setting, i.e., of $\lambda_1$, for better interpretability. For approximately equal coefficient estimates, the solid and dashed lines overlap.}
    \label{daub:fig_simu_variousbl_beta_mstop}
\end{figure}

\begin{figure}[!ht]
    \centering
    \includegraphics[width=0.9\textwidth]{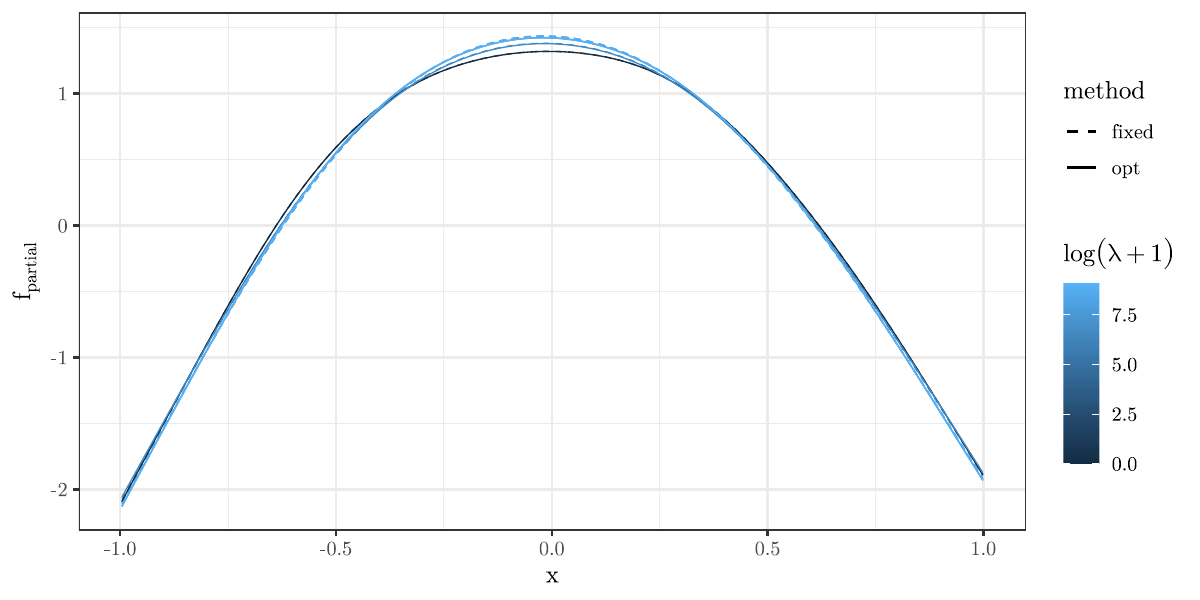}
    \caption{Estimated smooth effect for a varying penalty parameter $\lambda$ and the two step length methods (line type). For approximately equal effect estimates, the solid and dashed lines overlap.}
    \label{daub:fig_simu_variousbl_fpartial}
\end{figure}

\begin{figure}[!ht]
    \centering
    \includegraphics[width=\textwidth]{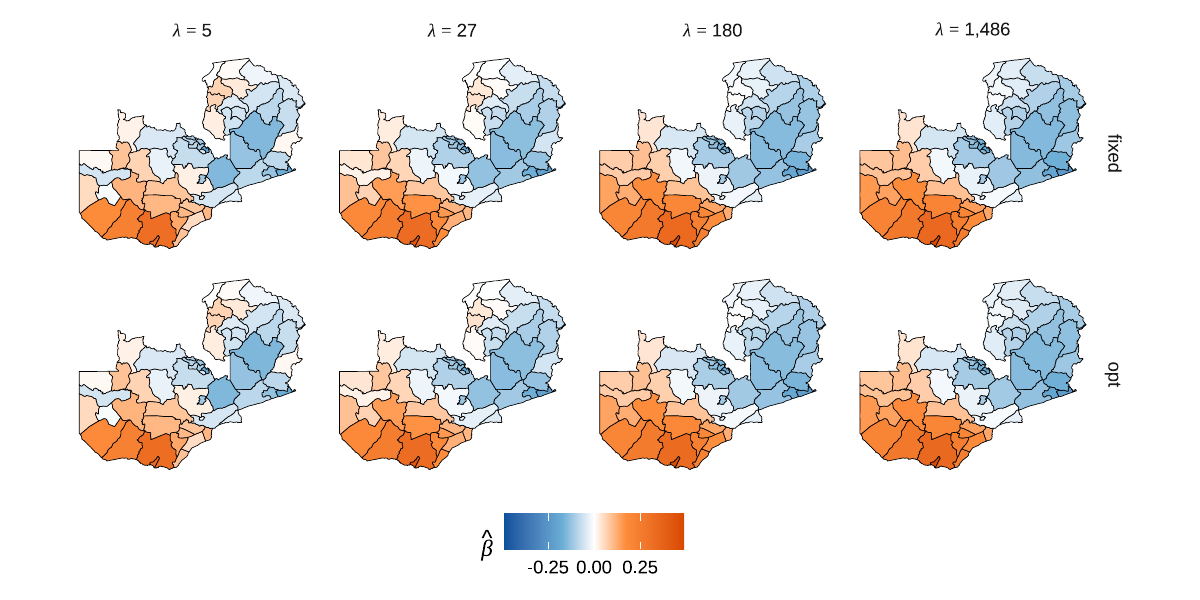}
    \caption{Estimated spatial effect for a varying penalty parameter $\lambda$ (columns) and the two step length methods (rows).}
    \label{daub:fig_simu_variousbl_spatial_effect}
\end{figure}

\begin{figure}[!ht]
    \centering
    \includegraphics[width=\textwidth]{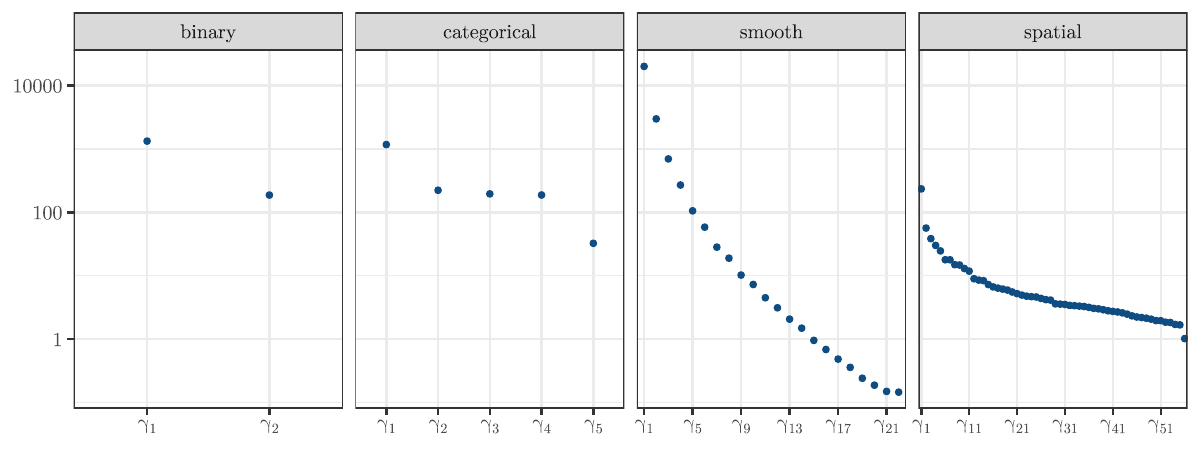}
    \caption{Finite generalized eigenvalues of $(X^\top X, K)$ ordered by size in different simulation settings (columns). Note the log-scale of the y-axis.} 
    \label{daub:fig_simu_variousbl_eigenvals}
\end{figure}

\begin{figure}[!ht]
    \centering
    \includegraphics[width=\textwidth]{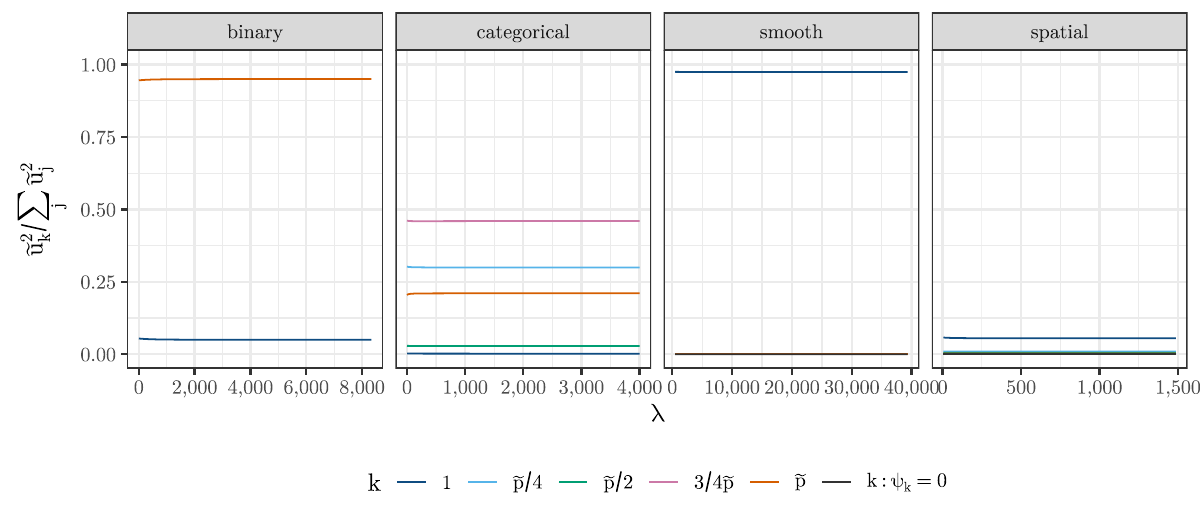}
    \caption{Weights $\tilde{u}_k^2$ from \cref{daub:eq_opt_sl-lambda} normalized by their total sum and averaged over the first five iterations of a boosting run with varying penalty parameter $\lambda$ for different spectral directions $k$ (colors) in different simulation settings (columns).
    $\tilde{p}$ denotes the number of penalized directions; additional directions besides $k = 1$ and $k = \tilde{p}$ are only included if they exist.}
    \label{daub:fig_simu_variousbl_u2share_at_start_opt}
\end{figure}

\begin{figure}[!ht]
    \centering
    \includegraphics[width=\textwidth]{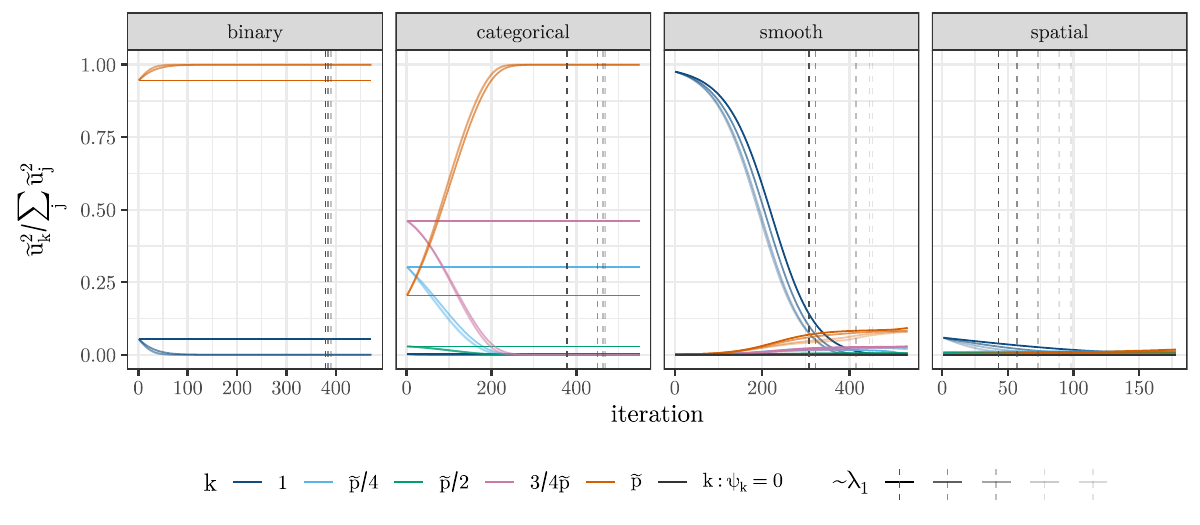}
    \caption{Weights $\tilde{u}_k^2$ from \cref{daub:eq_opt_sl-lambda} normalized by their total sum over a whole boosting run for selected penalty parameter values $\lambda$ (opacity) and different spectral directions $k$ (colors) in different simulation settings (columns). $\tilde{p}$ denotes the number of penalized directions; additional directions besides $k = 1$ and $k = \tilde{p}$ are only included if they exist. The dashed vertical lines represent the stopping iterations obtained via robust 10-fold cross-validation and the different $\lambda$ ranges are standardized to the range of the binary setting, i.e., of $\lambda_1$, for better interpretability.}
    \label{daub:fig_simu_variousbl_u2share_selcted_runs_opt}
\end{figure}

\begin{figure}[!ht]
    \centering
    \includegraphics[width=\textwidth]{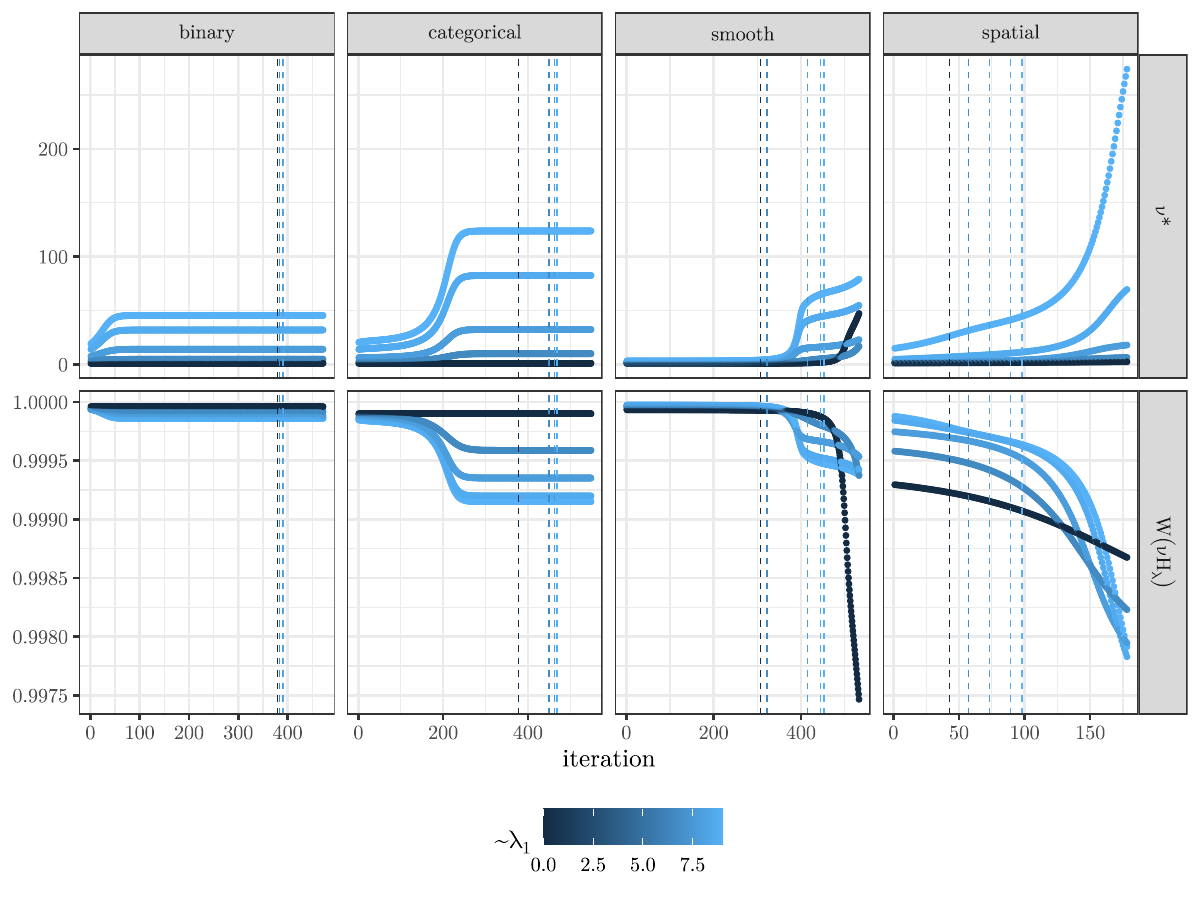}
    \caption{Optimal step lengths (top row) and weakness of the updates (bottom row) over a whole boosting run for selected penalty parameter values $\lambda$ (color) in different simulation settings (columns). The dashed vertical lines represent the stopping iterations obtained via robust 10-fold cross-validation and the different $\lambda$ ranges are standardized to the range of the binary setting, i.e., of $\lambda_1$, for better interpretability.}
    \label{daub:fig_simu_variousbl_sl_weakness_selcted_runs}
\end{figure}

\clearpage
\newpage

\subsection{Zambia Malnutrition Data}

\subsubsection{Information on the Data}
\label{daub:appx_data_info}

\begin{table}[!htb]
\caption{Overview of the variables and their summary statistics for the Zambia malnutrition data. }
\label{daub:table_data_info}
\begin{tabular*}{\columnwidth}{@{\extracolsep\fill}llcccc@{\extracolsep\fill}}
\toprule
variable & short description & mean/frequency & standard dev. & min & max \\ 
\midrule
\textbf{zscore} & z-score of the child & -171.19 & 139.34 & -600 & 503 \\ 
\textbf{c\_age} & child's age in months & 27.12 & 17.012 & 0 & 59 \\ 
\textbf{m\_age} & mother's age at birth in years & 26.40 & 6.87 & 13.17 & 48.47 \\ 
\textbf{c\_gender} & child's gender \\
& 1 = male & 50.98\% \\ 
& 0 = female  & 49.02\% \\ 
\textbf{m\_education} & mother's level of education\\
& 1 = no education & 18.59\% \\ 
& 2 = primary school & 62.34\% \\ 
& 3 = secondary school & 17.35\% \\ 
& 4 = higher education & 1.72\% \\ 
\textbf{region} & region of residence\\
& 1 = Central  & 8.89\% \\ 
& 2 = Copperbelt  & 21.87\% \\ 
& 3 = Eastern  & 9.27\% \\ 
& 4 = Luapula  & 8.91\% \\ 
& 5 = Lusaka  & 13.78\% \\ 
& 6 = Northern  & 9.73\% \\ 
& 7 = North Western  & 5.88\% \\ 
& 8 = Southern  & 14.91\% \\ 
& 9 = Western  & 6.76\% \\ 
\bottomrule
\end{tabular*}
\end{table}

\begin{figure}[!ht]
    \centering
    \includegraphics[width=\textwidth]{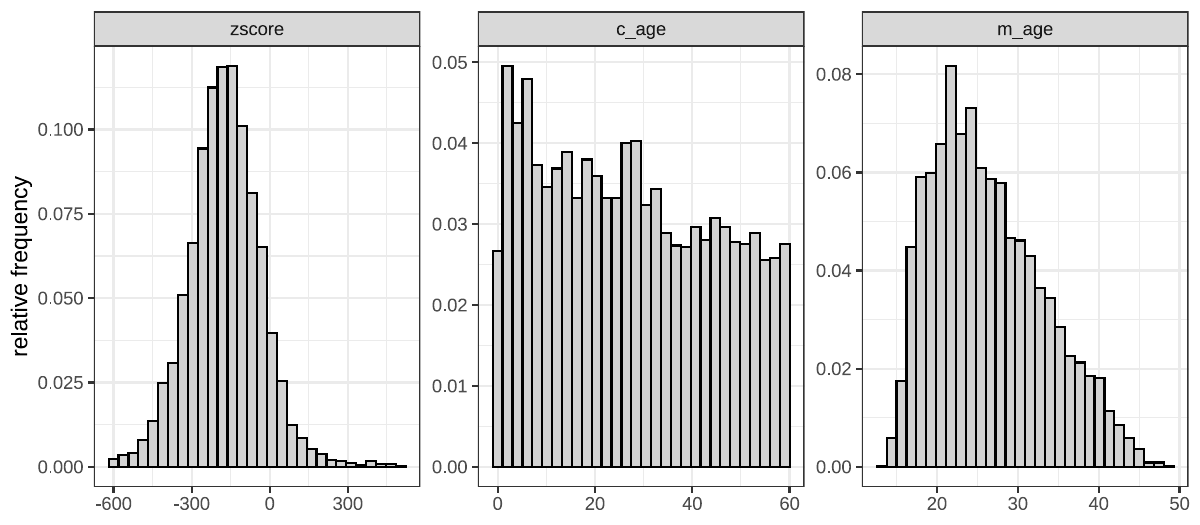}
    \caption{Empirical distributions of the continuous variables in the Zambia malnutrition data.}
    \label{daub:fig_data_empirical_distr}
\end{figure}

\clearpage
\newpage

\subsubsection{Further Results}
\label{daub:appx_data_orig}

\begin{figure}[!htb]
    \centering
    \includegraphics[width=\textwidth]{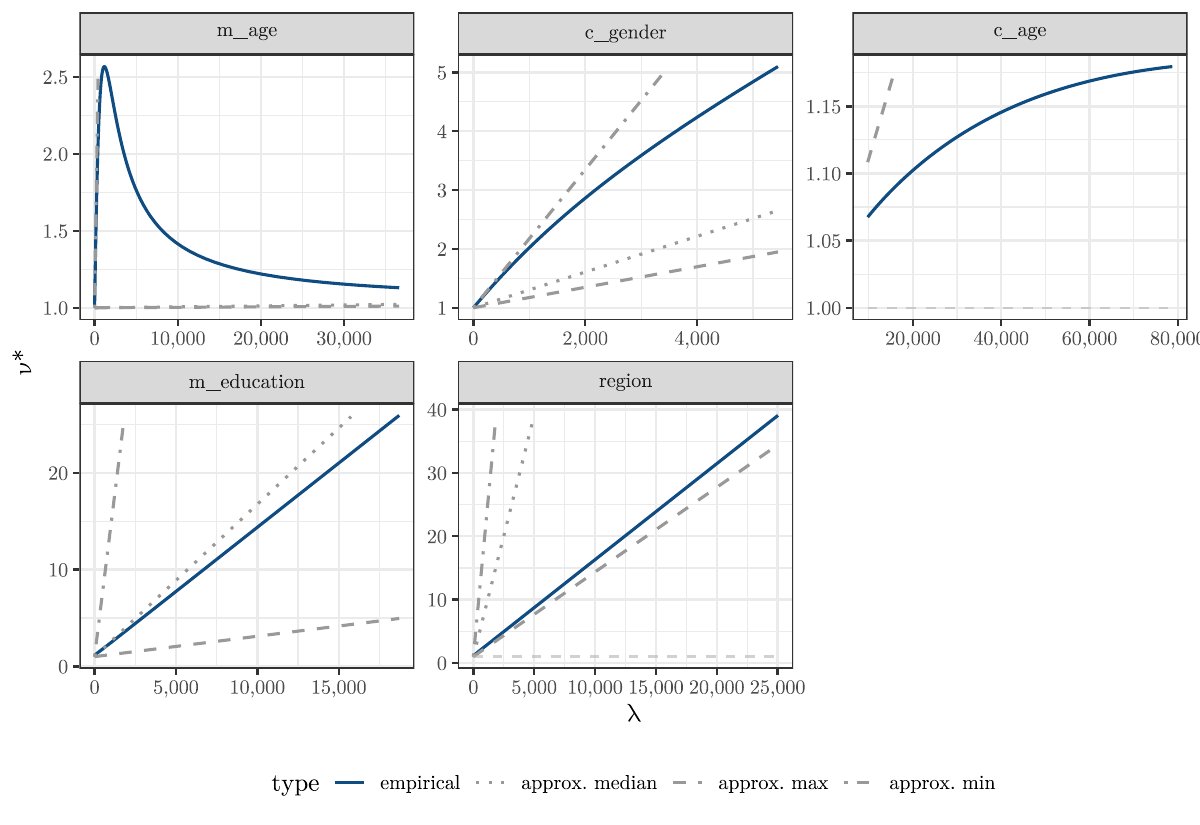}
    \caption{Optimal step lengths averaged over the first five iterations of a boosting run  (blue solid line) fitting the Zambia malnutrition data with varying penalty parameter $\lambda$ and different covariate effects (facets). The gray dashed, dotted and dashed-dotted lines represent the approximate optimal step lengths as specified in \cref{daub:eq_opt_sl-lambda_approx,daub:eq_opt_sl-lambda_approx_minmax} with $\gamma$ or $\gamma_k$ defined as the (finite) maximal, median and minimal generalized eigenvalue, respectively.}
    \label{daub:fig_data_sl_start}
\end{figure}

\begin{figure}[!ht]
    \centering
    \setlength{\abovecaptionskip}{4pt}
    \includegraphics[width=\textwidth]{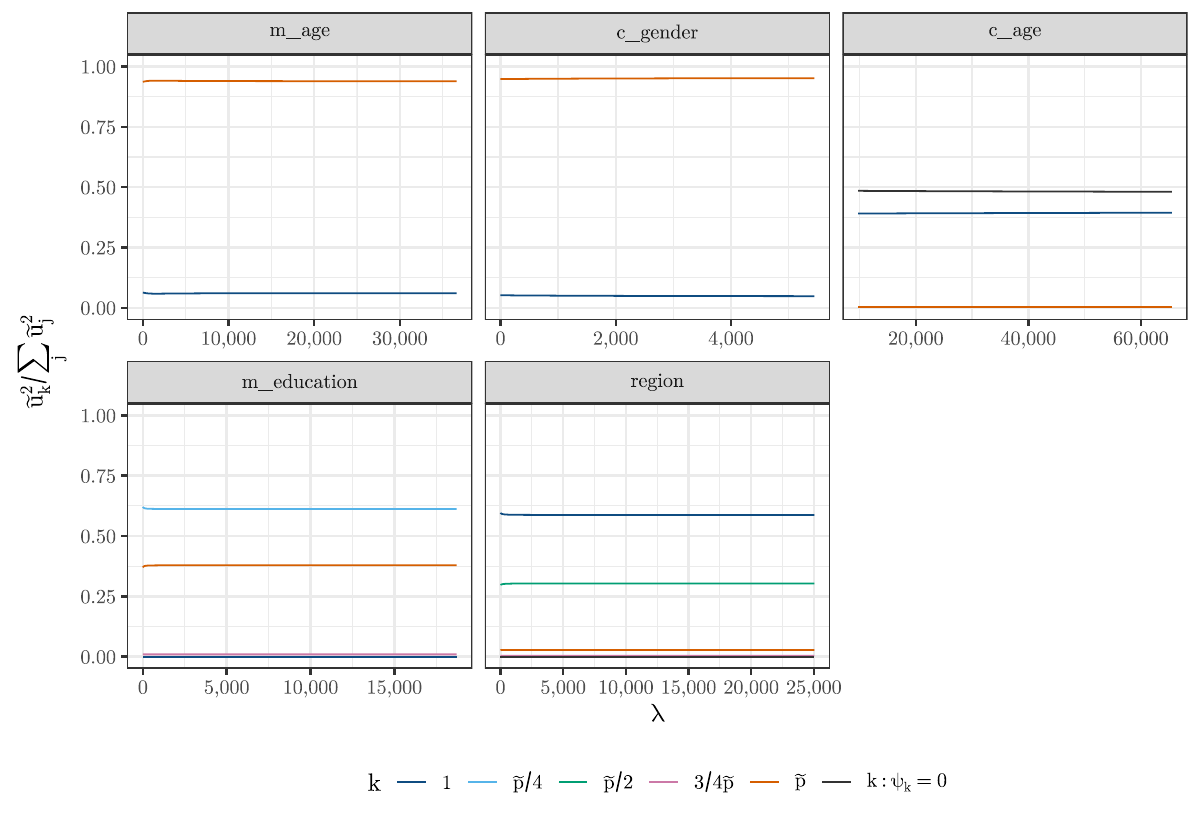}
    \caption{Weights $\tilde{u}_k^2$ from \cref{daub:eq_opt_sl-lambda} normalized by their total sum and averaged over the first five iterations of a boosting run fitting the Zambia malnutrition data with varying penalty parameter $\lambda$, different covariate effects (facets) and varying spectral directions $k$ (colors).
    $\tilde{p}$ denotes the number of penalized directions; additional directions besides $k = 1$ and $k = \tilde{p}$ are only included if they exist.}
    \label{daub:fig_data_u2share_at_start_opt}
\end{figure}

\begin{figure}[!ht]
    \centering
    \setlength{\abovecaptionskip}{4pt}
    \includegraphics[width=\textwidth]{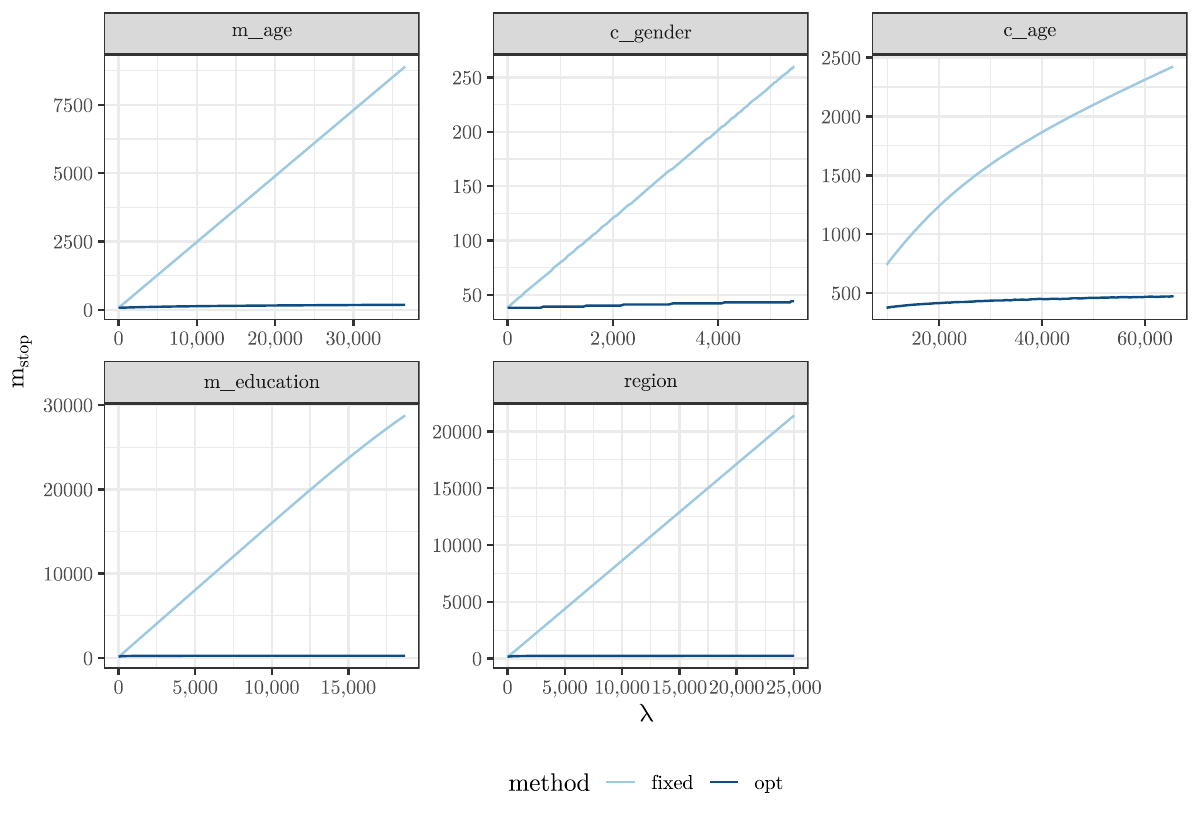}
    \caption{Stopping iterations obtained via robust 10-fold cross-validation of boosting runs fitting the Zambia malnutrition data with varying penalty parameter $\lambda$ and different covariate effects (facets).}
    \label{daub:fig_data_mstop}
\end{figure}

\begin{figure}[!ht]
    \centering
    \includegraphics[width=\textwidth]{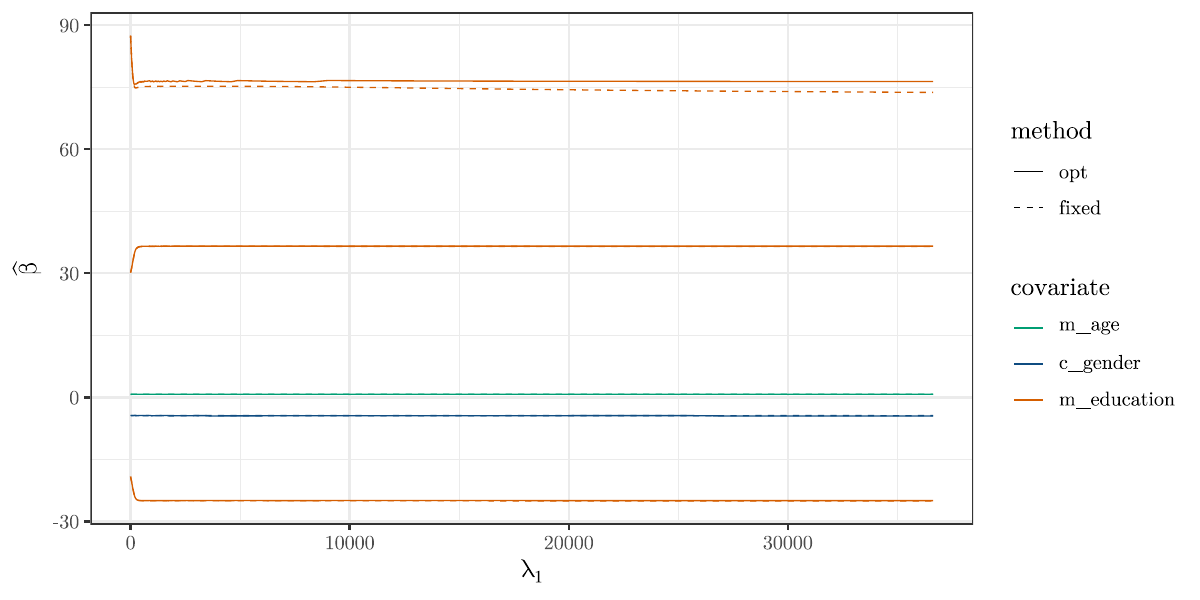}
    \caption{Coefficient estimates corresponding to different covariates (colors) from fitting the Zambia malnutrition data for a varying penalty parameter $\lambda$ and the two step length methods (line type). The different $\lambda$ ranges are standardized to the range of \textit{m\_age}, i.e., of $\lambda_1$, for better interpretability. For approximately equal coefficient estimates, the solid and dashed lines overlap.}
    \label{daub:fig_data_beta_mstop}
\end{figure}

\begin{figure}[!ht]
    \centering
    \includegraphics[width=\textwidth]{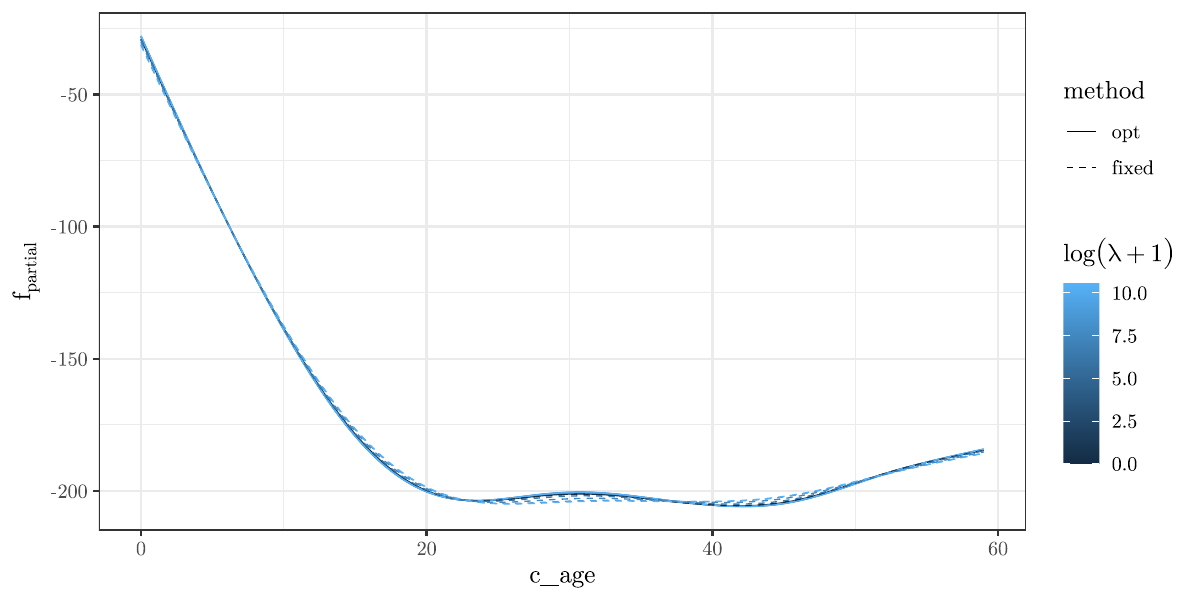}
    \caption{Estimated non-linear effect for \textit{c\_age} from the Zambia malnutrition data for a varying penalty parameter $\lambda$ (color) and the two step length methods (line type). For approximately equal effect estimates, the solid and dashed lines overlap.}
    \label{daub:fig_data_fpartial}
\end{figure}

\begin{figure}[!ht]
    \centering
    \includegraphics[width=\textwidth]{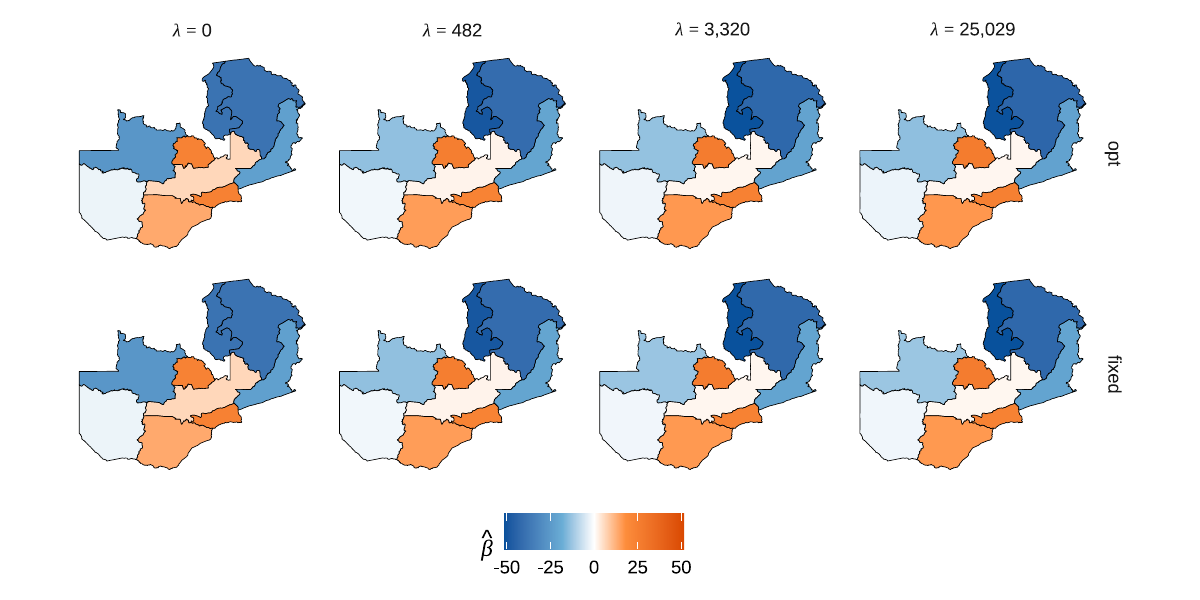}
    \caption{Estimated spatial effect for \textit{region} from the Zambia malnutrition data for a varying penalty parameter $\lambda$ (columns) and the two step length methods (rows).}
    \label{daub:fig_data_spatial_effect}
\end{figure}

\begin{figure}[!ht]
    \centering
    \includegraphics[width=\textwidth]{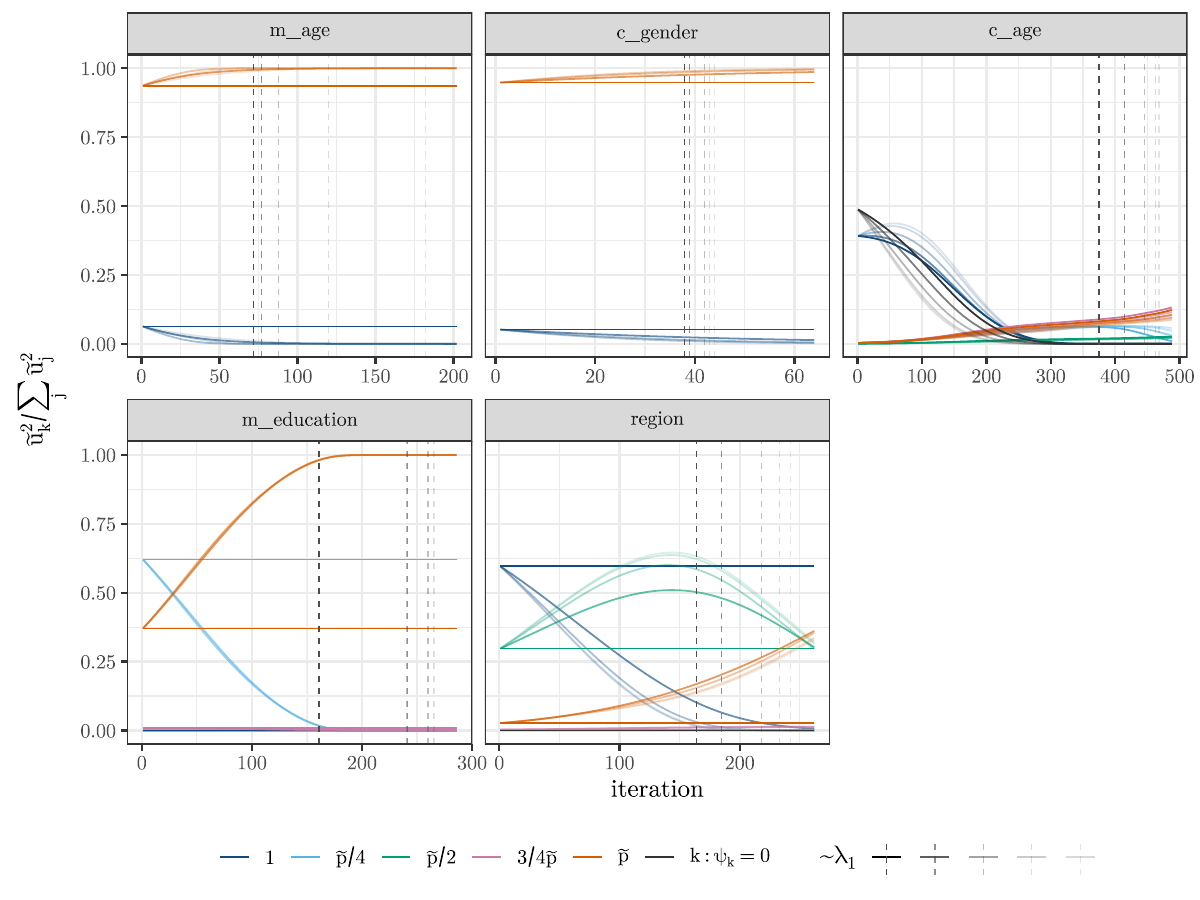}
    \caption{Weights $\tilde{u}_k^2$ from \cref{daub:eq_opt_sl-lambda} normalized by their total sum over a whole boosting run fitting the Zambia malnutrition data for selected penalty parameter values $\lambda$ (opacity), different covariate effects (facets) and varying spectral directions $k$ (colors). $\tilde{p}$ denotes the number of penalized directions; additional directions besides $k = 1$ and $k = \tilde{p}$ are only included if they exist. The dashed vertical lines represent the stopping iterations obtained via robust 10-fold cross-validation and the different $\lambda$ ranges are standardized to the range of \textit{m\_age}, i.e., of $\lambda_1$, for better interpretability.}
    \label{daub:fig_data_u2share_selcted_runs_opt}
\end{figure}

\begin{figure}[!ht]
    \centering
    \includegraphics[width=\textwidth]{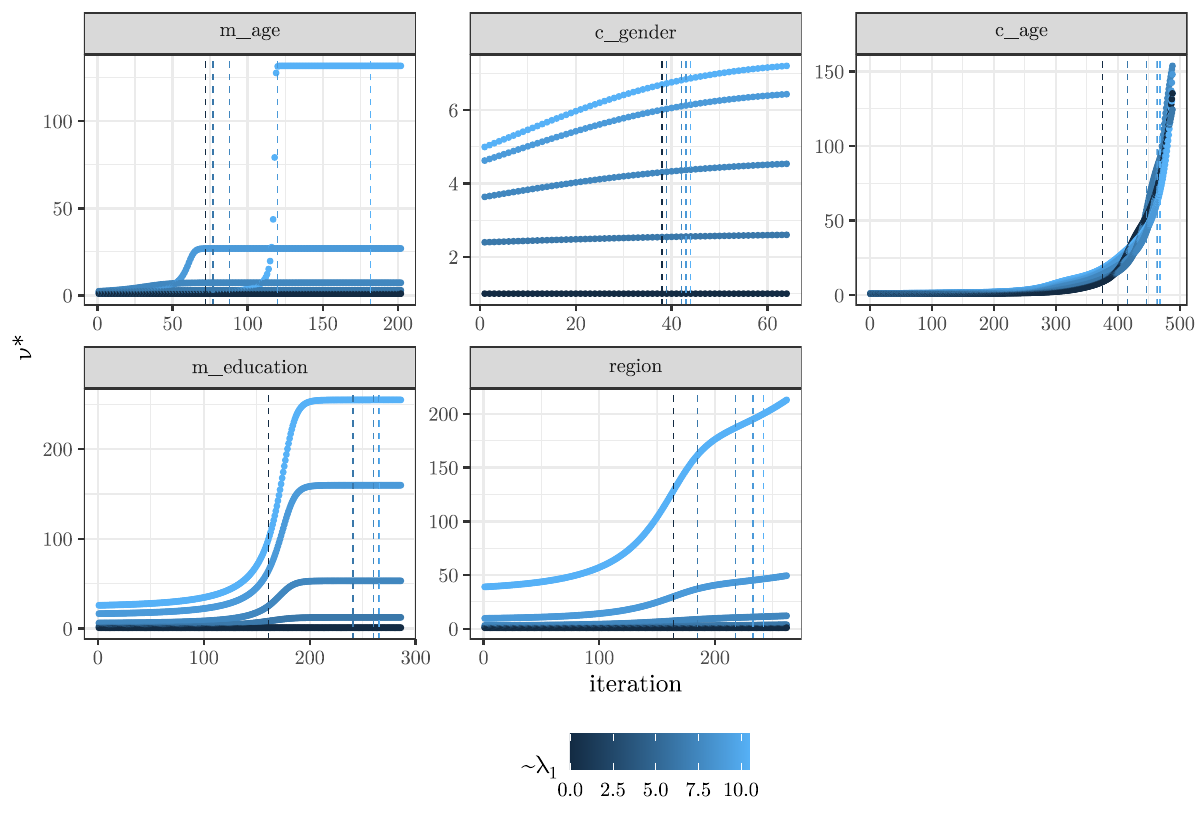}
    \caption{Optimal step lengths over a whole boosting run fitting the Zambia malnutrition data for selected penalty parameter values $\lambda$ (color) and different covariate effects (facets). The dashed vertical lines represent the stopping iterations obtained via robust 10-fold cross-validation and the different $\lambda$ ranges are standardized to the range of \textit{m\_age}, i.e., of $\lambda_1$, for better interpretability.}
    \label{daub:fig_data_sl_selcted_runs}
\end{figure}

\end{document}